\documentclass[11pt,letterpaper]{article}

\usepackage[style=alphabetic, backend=biber, backref=true]{biblatex}
\usepackage{graphicx} 
\usepackage{tikz}
\usetikzlibrary{arrows.meta, positioning, calc}
\usepackage{quantikz}
\usepackage{booktabs}
\usepackage{xcolor}
\usepackage{makecell}

\usepackage{amsmath}
\usepackage{amsthm}
\usepackage{amssymb}
\usepackage{braket}

\usepackage[margin=1in]{geometry}
\definecolor{darkblue}{rgb}{0.0, 0.0, 0.55}
\usepackage{xurl}
\usepackage{hyperref}
\hypersetup{
  colorlinks=true,
  allcolors=darkblue,
  pdftitle={QMA-Completeness of Unweighted Two-Local Hamiltonians with a Fixed Interaction},
  pdfauthor={Elad Hecker}
}

\usepackage{aliascnt} 

\theoremstyle{plain}
\newtheorem{thm}{Theorem} 

\newaliascnt{lemma}{thm}       
\newtheorem{lemma}[lemma]{Lemma} 
\aliascntresetthe{lemma}

\newaliascnt{cor}{thm}
\newtheorem{cor}[cor]{Corollary}
\aliascntresetthe{cor}

\theoremstyle{definition}
\newaliascnt{defn}{thm}       
\newtheorem{defn}[defn]{Definition} 
\aliascntresetthe{defn}

\theoremstyle{remark} 

\newtheorem{rem}{Remark}

\usepackage{cleveref}

\crefname{defn}{Definition}{Definitions}  
\Crefname{defn}{Definition}{Definitions}

\crefname{thm}{Theorem}{Theorems}
\Crefname{thm}{Theorem}{Theorems}

\crefname{lemma}{Lemma}{Lemmas}
\Crefname{lemma}{Lemma}{Lemmas}

\crefname{cor}{Corollary}{Corollaries}
\Crefname{cor}{Corollary}{Corollaries}

\crefname{rem}{Remark}{Remarks}
\Crefname{rem}{Remark}{Remarks}

\begin{document}
\title{QMA-Completeness of Unweighted Two-Local Hamiltonians with a Fixed Interaction}
\author{Elad Hecker\\
The Rachel and Selim Benin School of Engineering and Computer Science\\
The Hebrew University of Jerusalem\\
\texttt{elad.hecker@mail.huji.ac.il}}
\date{}
\maketitle

\begin{abstract}
We study the complexity of the Local Hamiltonian problem when every local term is an occurrence of the same fixed interaction with unit coupling strength.
We establish QMA-completeness for the fixed two-qubit interaction $h=Z\otimes Z+X\otimes Y-Y\otimes X$ on simple directed graphs, without restrictions on the state space.
To our knowledge, our November 2026 manuscript provided the first publicly reported result of this kind.

Our construction adapts the strong-from-weak perturbative gadget approach of Cao and Nagaj to the single-interaction setting, exploiting swap asymmetry to generate excitation penalties and effective interactions using the same local matrix.
As a consequence, we establish QMA-completeness for a fixed rank-three two-qubit projector.

We further obtain a complete complexity classification of the interaction family $h^{\alpha,\beta}=\alpha Z\otimes Z+\beta(X\otimes Y-Y\otimes X)$.
In particular, adding an arbitrarily weak but fixed antisymmetric exchange component to the antiferromagnetic Ising interaction yields a QMA-complete problem.

For size-dependent interactions approaching the classical limit, we show that the strength of the nonclassical perturbation sets the transition scale between NP-completeness at coarser inverse-polynomial relative energy resolutions and QMA-completeness at finer ones.
Near the frustration-free boundary, we establish an analogous transition between polynomial-time solvability and QMA-completeness governed by the rate of approach to the boundary at a prescribed relative energy resolution.
Remarkably, QMA-completeness can persist even when the full Hamiltonian converges in operator norm to its classical counterpart or when its total frustration tends uniformly to zero.
\end{abstract}

\section{Introduction}
\label{sec:introduction}

The Local Hamiltonian problem is a cornerstone of quantum complexity theory.
Given a Hamiltonian $H=\sum_i H_i$ whose terms act on a constant number of qubits, the task is to distinguish whether its ground-state energy is at most $a$ or at least $b$, under the promise of an inverse-polynomial gap $b-a$.
Kitaev proved QMA-completeness of the 5-Local Hamiltonian problem~\cite{Kitaev2002}, and subsequent work extended this result to locality two~\cite{Kempe2004}.

A central question in Hamiltonian complexity is how restrictions on local interactions affect computational complexity.
Cubitt and Montanaro~\cite{Cubitt2013} established a complexity classification of two-local Hamiltonians whose local terms are drawn from a fixed set of interactions with independently tunable coupling strengths.
Piddock and Montanaro~\cite{Piddock2015} subsequently investigated the restriction to nonnegative coupling strengths, establishing QMA-completeness for several fixed two-qubit interactions, including the antiferromagnetic Heisenberg and XY interactions.

In the single-interaction case, these Hamiltonians take the form
\[
H=\sum_e \alpha_e h_e,
\]
where $h$ is a fixed two-qubit interaction and the coefficients $\alpha_e$ may vary between occurrences. Piddock and Montanaro~\cite{Piddock2015} identified the large coupling strengths required by their hardness constructions as a remaining limitation.
Cade et al.~\cite{CadeEtAl2023} subsequently raised the question of whether QMA-hardness can be established with unit-weight interactions.

We investigate the stronger restriction that every local term is an occurrence of the same fixed interaction with unit coupling strength.
Repeated occurrences on the same ordered pair of qubits are forbidden, preventing weights from being encoded directly through multiplicities.
Thus, once the interaction is fixed, the Hamiltonian is specified entirely by its directed interaction graph.

We therefore ask:
\begin{quote}
\emph{Does there exist a fixed two-qubit interaction for which the Local Hamiltonian problem remains QMA-complete under these restrictions?}
\end{quote}

We study this question within the Single-Interaction Hamiltonian (SIH) framework introduced in~\cite{Hecker2026Compiler}. Fix a two-qubit Hermitian interaction $h$, independent of both the input instance and the system size. Given a simple directed graph $G=(V,E)$, with one qubit associated with each vertex, define the Hamiltonian
\[
H_G=\sum_{(u,v)\in E} h_{u,v},
\]
where $h_{u,v}$ denotes the application of $h$ with its first tensor factor acting on qubit $u$ and its second tensor factor acting on qubit $v$.

We allow both directed edges $(u,v)$ and $(v,u)$ to belong to $E$, but each ordered pair may occur at most once, and self-loops are forbidden. For a swap-asymmetric interaction, the two orientations may induce different operators despite being applications of the same local matrix.

The corresponding Single-Interaction Two-Local Hamiltonian problem, denoted $\mathrm{SIH}_2(h)$, asks whether the ground-state energy of $H_G$ is at most $a$ or at least $b$, under an inverse-polynomial promise gap.
The minimization is over the entire Hilbert space.
When the interaction is clear from context, or when referring to the framework in general, we omit the argument and write $\mathrm{SIH}_2$.
A formal definition is given in \cref{def: SIH}.

Fixing the interaction also fixes the local energy scale independently of the system size.
Writing $W(H)=\lambda_{\max}(H)-\lambda_{\min}(H)$ for the spectral width of a Hamiltonian, every SIH Hamiltonian with $m>0$ interactions satisfies
\[
W(H_G)\leq mW(h).
\]
Thus, the spectral width per interaction is bounded independently of the system size.
In weighted Hamiltonians, polynomially large coupling strengths can lead to a spectral width per interaction that grows with the system size.

A positive global rescaling of a Hamiltonian and its promise thresholds preserves the YES and NO cases.
Such a rescaling can change the absolute promise gap $g=b-a$ while preserving the inverse-polynomial promise-gap convention.
The relative promise gap $g/W(H_G)$, whenever $W(H_G)>0$, remains invariant under this rescaling.
This motivates studying computational complexity at different relative energy resolutions while keeping the local interaction scale fixed.

Beyond establishing QMA-completeness for a particular interaction, the SIH framework provides a natural setting for studying how computational complexity depends on the algebraic structure of the interaction.
For a parameterized family, one may therefore seek a complexity classification across its parameter space.

A related question is how computational complexity behaves when the interaction approaches a limiting value as the system size increases.
The size-dependent Single-Interaction Hamiltonian (DSIH) framework permits the common interaction to depend only on the total number of qubits.
Within this framework, we investigate whether QMA-completeness can persist as the interaction approaches a classical or a frustration-free limit, and how this depends on the relative energy resolution and the system size.

\subsection{Main Results}
\label{subsec:results}

Our principal result, \cref{thm:sih2-qma-complete}, establishes QMA-completeness of $\mathrm{SIH}_2(h)$ for the fixed interaction
\[
h=Z\otimes Z+X\otimes Y-Y\otimes X.
\]
An earlier version of this result appeared in our November 2026 manuscript submitted to STOC 2027~\cite{Hecker2026STOC}, which was publicly available through the temporary conference submission repository, as documented by Grinko~\cite[Ref.~10]{Grinko2026QMC}.
To our knowledge, it provided the first publicly reported QMA-completeness result for unweighted two-local qubit Hamiltonians generated by a single fixed interaction on simple directed graphs, without externally imposed restrictions on the state space.

As a consequence, \cref{cor:sih2-rank-three-qcsp} establishes QMA-completeness of $\mathrm{SIH}_2(\Pi)$ for the fixed rank-three projector
\[
\Pi=I-\Ket{\psi}\Bra{\psi}, \qquad \Ket{\psi}=\frac{\Ket{01}+i\Ket{10}}{\sqrt{2}}.
\]

\begin{figure}[htbp]
\centering
\begin{tikzpicture}[scale=1.15, >=Latex]

\fill[blue!19] (-3,-3) rectangle (3,3);

\fill[teal!25] (-3,-3) -- (-3,3) -- (0,0) -- cycle;
\draw[teal!65!black, line width=1pt] (-3,3) -- (0,0) -- (-3,-3);

\draw[black!18, thin] (-3,-3) rectangle (3,3);

\draw[-{Latex[length=2.3mm]}, black!75, line width=.8pt] (-3.25,0) -- (3.35,0) node[right] {$\alpha$};
\draw[-{Latex[length=2.3mm]}, black!75, line width=.8pt] (0,-3.2) -- (0,3.35) node[above] {$\beta$};

\draw[orange!85!black, line width=2.2pt] (.06,0) -- (3,0);

\fill[teal!65!black] (0,0) circle (2pt);
\node[font=\scriptsize, anchor=north west] at (.05,-.06) {$0$};

\node[align=center, font=\small, fill=blue!19, inner sep=2pt] at (.35,2.25) {\textbf{QMA-complete}};
\node[align=center, font=\small, fill=blue!19, inner sep=2pt] at (.35,-2.25) {\textbf{QMA-complete}};
\node[align=center, font=\small] at (-2.12,0) {\textbf{P}\\[3pt]$|\beta|\leq|\alpha|$};
\node[font=\scriptsize, fill=white, inner sep=2pt] at (1.7,.32) {\textbf{NP-complete}};

\end{tikzpicture}
\caption{Complete complexity phase diagram of $\mathrm{SIH}_2(h^{\alpha,\beta})$ for the fixed-interaction family $h^{\alpha,\beta}=\alpha Z\otimes Z+\beta(X\otimes Y-Y\otimes X)$. The lavender regions, including the nonzero $\beta$-axis, are QMA-complete.
The orange positive $\alpha$-axis is NP-complete, and the teal wedge, including its boundaries and the origin, is in P.}
\label{fig:sih2-parameter-regions}
\end{figure}
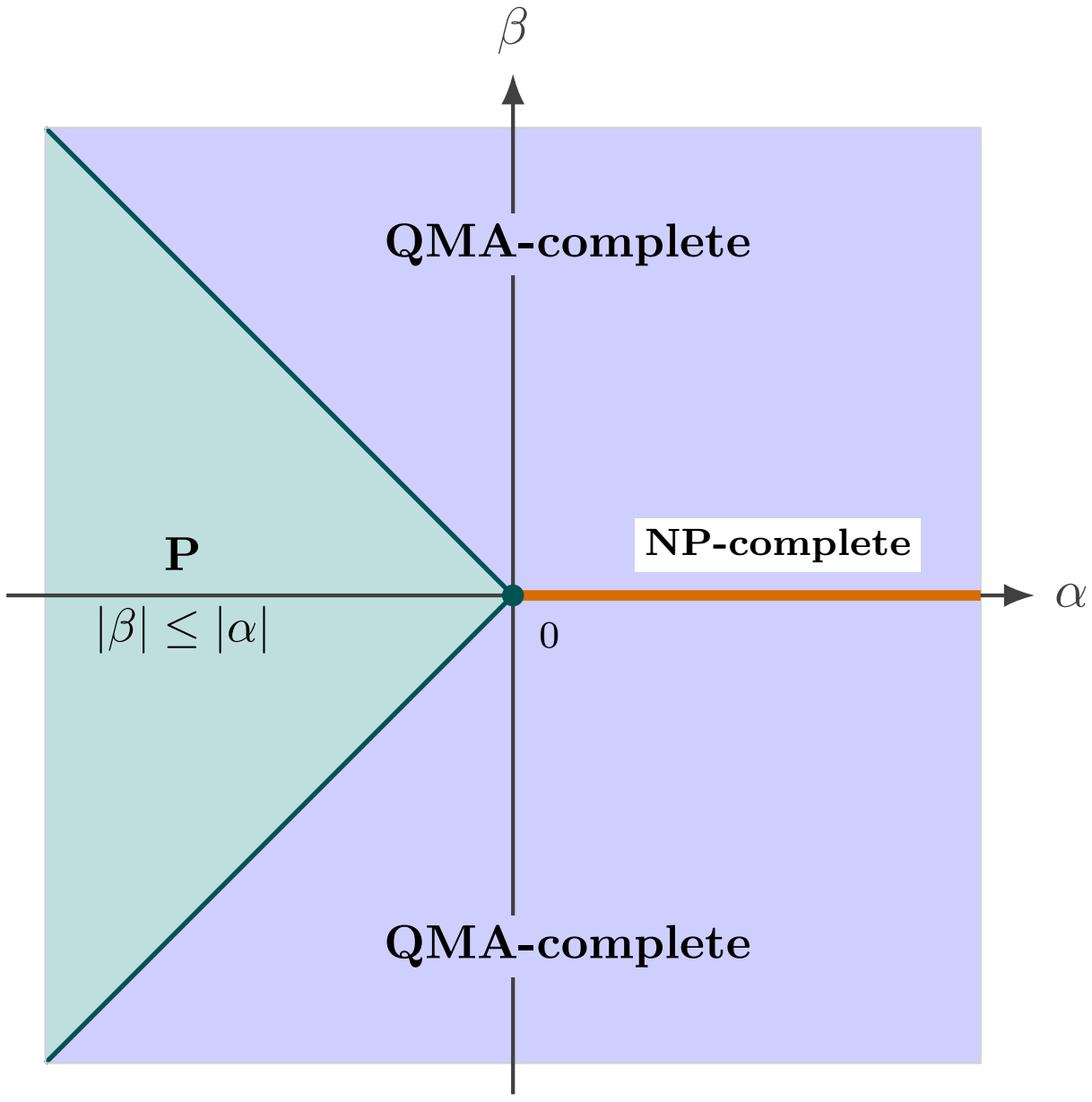

We further obtain a complete complexity classification of the two-parameter interaction family
\[
h^{\alpha,\beta}
=\alpha Z\otimes Z+\beta(X\otimes Y-Y\otimes X).
\]
For fixed, polynomial-time computable real parameters $\alpha$ and $\beta$, \cref{thm:sih2-parameter-family} establishes that $\mathrm{SIH}_2(h^{\alpha,\beta})$ is:
\begin{itemize}
    \item QMA-complete if $\alpha>0$ and $\beta\neq0$, or if $\alpha\leq0$ and $|\beta|>|\alpha|$.
    \item NP-complete if $\alpha>0$ and $\beta=0$.
    \item In P if $\alpha\leq0$ and $|\beta|\leq|\alpha|$.
\end{itemize}
The resulting complexity phase diagram is illustrated in \cref{fig:sih2-parameter-regions}.

For every fixed $\alpha>0$, the purely Ising interaction yields an NP-complete problem, whereas adding an arbitrarily weak but fixed nonzero antisymmetric exchange component yields a QMA-complete problem.
For $\alpha<0$, the problem is in P for $|\beta|\leq|\alpha|$ and is QMA-complete for $|\beta|>|\alpha|$.
Pure nonzero antisymmetric exchange ($\alpha=0$, $\beta\neq0$) is also QMA-complete.

\paragraph{Complexity near limiting interactions.}
The classification of fixed interactions does not immediately determine the complexity of interactions that approach a limiting value as the system size increases.
Within the DSIH framework, we investigate two such limits of the interaction family.

For both limits, the spectral width of the Hamiltonian is $\Theta(m)$, where $m>0$ denotes the number of interactions.
Writing $g=b-a$ for the promise gap, we fix a function $\gamma(N)>0$, bounded below by an inverse polynomial, and restrict the problem to instances satisfying
\[
\frac{g}{m}\geq\gamma(N).
\]
Thus, $\gamma(N)$ specifies the finest permitted relative energy resolution up to constant factors.

\paragraph{The classical limit.}
We first consider the interaction family
\[
h^{(N)}=\alpha Z\otimes Z+\beta(N)(X\otimes Y-Y\otimes X),
\]
where $\alpha>0$ is fixed and $\beta(N)\to0$.
At the level of polynomial exponents, \cref{cor:sih2-vanishing-exchange} identifies the exchange strength as the relevant scale of energy resolution.
In particular, for $|\beta(N)|=\Theta(N^{-k})$ and $\gamma(N)=\Theta(N^{-p})$, with $k,p>0$, the problem is
\begin{itemize}
    \item QMA-complete if $p>k$;
    \item NP-complete if $p<k$.
\end{itemize}
The critical case $p=k$ is only partially classified.
In particular, if $k>2$ and $p>k$, then the problem is QMA-complete even though
\[
\|H^{(N)}-H_{\mathrm{Ising}}^{(N)}\|
\leq 2N(N-1)|\beta(N)|
=O(N^{2-k})\to0
\]
uniformly over all permitted interaction graphs, where $H_{\mathrm{Ising}}^{(N)}$ is obtained by removing the exchange term.

\paragraph{The frustration-free limit.}
We next consider the interaction family
\[
h^{(N)}=-AZ\otimes Z+(A+\varepsilon(N))(X\otimes Y-Y\otimes X),
\]
where $A>0$ is fixed and $\varepsilon(N)>0$ tends to zero.
In this case, the complexity depends not only on the relative energy resolution but also on the system-size-dependent parameter
\[
\rho(N)=N^3\frac{\varepsilon(N)}{A}.
\]
If $\rho(N)$ decays polynomially, the problem belongs to P at any inverse-polynomial promise gap.
For $\varepsilon(N)=\Theta(AN^{-k})$ and $\gamma(N)=\Theta(AN^{-p})$, with $k,p>0$, \cref{thm:sih2-near-ff} establishes that the problem is
\begin{itemize}
    \item QMA-complete if $k<3$ and $p>5k/3$;
    \item in P if $k>3$ or $p<k$.
\end{itemize}
In particular, at relative energy resolution $\gamma(N)=\Theta(AN^{-5})$, we obtain a sharp transition at the level of polynomial exponents, depending on whether $\rho(N)$ grows or decays polynomially.
The critical case $k=3$ at this resolution is not classified, and the two-parameter classification away from this slice remains partial.
Furthermore, \cref{cor:sih2-vanishing-frustration} shows that QMA-completeness can persist even when the total frustration of the Hamiltonian tends uniformly to zero.

Our hardness results concern unrestricted directed interaction graphs. The constructions rely on vertices whose degree grows with the system size and therefore do not establish QMA-completeness under bounded-degree or geometric locality restrictions.

\subsection{Proof Strategy}
\label{subsubsec:overview-sih2}

For the principal fixed-interaction result, we reduce from the QMA-complete positive-weight antiferromagnetic XY Hamiltonian problem~\cite{Piddock2015}.
By rescaling and rounding the coupling strengths, we obtain a target Hamiltonian of the form
\[
K=\sum_{e=1}^{M}(X_{u_e}X_{v_e}+Y_{u_e}Y_{v_e}),
\]
where integer weights are represented by repeated occurrences on the same pair of qubits.
Our goal is to reproduce the ground energy of $K$, up to a known scaling, an energy shift, and a controllable approximation error, using only the fixed interaction $h$ on a simple directed graph, with no repeated occurrences.

Our construction adapts the strong-from-weak perturbative gadget approach of Cao and Nagaj~\cite{Cao2014}, in which large excitation penalties are generated through connectivity rather than large coupling strengths.
The main challenge is to realize both the penalty Hamiltonian and the perturbative interactions using the same local matrix.
To this end, we exploit the swap asymmetry of $h$:
\[
h_{u,v}+h_{v,u}=2Z_uZ_v.
\]
Pairs of oppositely directed edges therefore generate pure Ising interactions.
We use this identity to construct a shared auxiliary core consisting of two registers of $L$ qubits connected through a complete bipartite graph.

For each occurrence in $K$, we introduce two mediator qubits, each coupled to all $L$ qubits of a different core register.
In either ground-state configuration of the core, the two mediators favor opposite computational-basis states, each with an excitation energy of $4L$.
We connect each mediator to the two corresponding work qubits through singly directed edges.
The opposite preferred states ensure that the diagonal contributions cancel, while the exchange terms have vanishing matrix elements within the unperturbed ground space.
Thus, the first-order contribution vanishes.
At second order, the contributions of the two mediators to unwanted single-qubit terms cancel, while their contributions to the desired XY interaction add, yielding
\[
H_{\mathrm{eff}}^{(2)}=\frac{1}{L}(K-2MI).
\]

We write the shifted Hamiltonian as $H_0+V$, where $H_0$ contains the core and mediator penalties and $V$ contains the interactions between the mediators and the work qubits.
The unperturbed spectral gap is $\Delta=4L$, while $\|V\|\leq12M$.
For $L>3M$, the ground energy is attained in one of the two valid core sectors, which have identical spectra.
Increasing $L$ also makes the ratio $\|V\|/\Delta$ arbitrarily small.
Using an exact Schur-complement argument and operator inequalities, we establish the ground-energy estimate
\[
\left|
\lambda_{\min}(H_0+V)
-\frac{\lambda_{\min}(K)-2M}{L}
\right|
\leq\frac{24M^2}{L^2}
\]
for $L\geq6M$.

The approximation error is $O(M^2/L^2)$, whereas the target promise gap is rescaled by $1/L$.
Since the number of occurrences and the inverse target promise gap are polynomially bounded, we can choose $L$ polynomially large so that the approximation error is sufficiently small relative to the rescaled promise gap.
This establishes QMA-hardness using only unit-weight interactions.

The same construction extends to the positive-Ising region of the two-parameter interaction family, with an effective interaction strength proportional to $\beta^2/(\alpha L)$.
To obtain hardness at an energy resolution linear in the vanishing exchange coefficient, \cref{lem:sih2-first-order} introduces a first-order construction.
It encodes a constrained hopping Hamiltonian in the classical ground space, using the Ising component to impose compatibility constraints and the exchange component to induce transitions.
Combining the first- and second-order constructions gives the hardness condition in \cref{cor:sih2-vanishing-exchange} for arbitrary vanishing exchange satisfying the stated bound.

For $\alpha\leq0$ and $|\beta|>|\alpha|$, the same antiferromagnetic penalty mechanism is unavailable.
In \cref{subsec:sih2-exchange-dominated}, we instead construct a collective-spin core whose low-energy structure yields effective interactions between work qubits.
The effective interactions contain both transverse and longitudinal components.
Encoding each work qubit in the ground doublet of a three-qubit path produces a positive-weight interaction known to be QMA-hard.
The analysis controls all total-magnetization sectors, so the resulting reduction requires no externally imposed restriction on the state space.

Near the frustration-free boundary, we use a different encoding.
A dense bipartite core connected to a path provides a two-dimensional low-energy subspace spanned by the vacuum and a one-particle state, with a controlled amplitude at the terminal of the path.
High-energy mediator qubits then generate effective XY interactions between the encoded work qubits.
On the tractable side, we exploit the structure of the limiting frustration-free Hamiltonian and obtain a polynomial-size compression into its low-spin-deficit sectors.

\subsection{Relation to Previous Work}
\label{subsec:related}

\paragraph{Complexity classification of restricted interactions.}
Cubitt and Montanaro~\cite{Cubitt2013} and Piddock and Montanaro~\cite{Piddock2015} classified two-local Hamiltonian problems with restricted interaction types and independently tunable coupling strengths.
Our complete classification of the family $h^{\alpha,\beta}$ addresses the analogous question when all coupling strengths are one and repeated ordered pairs are forbidden.

\paragraph{Unweighted Hamiltonians and sector restrictions.}
Childs, Gosset, and Webb~\cite{Childs2015} established QMA-completeness of the antiferromagnetic XY model on simple unweighted graphs when energy minimization is restricted to a prescribed magnetization sector.
They also identified the unrestricted ground-energy problems for the unweighted antiferromagnetic Heisenberg and XY models as open problems.
As discussed in~\cite{Cubitt2013}, the fixed-magnetization and weighted hardness results exploit restrictions on the state space and independently tunable coupling strengths, respectively.
Our construction requires neither, although it uses a different, swap-asymmetric interaction.

For another prominent unweighted model, Quantum Max-Cut, Piddock~\cite{Piddock2025} established NP-hardness of constant-factor approximation, even on bounded-degree graphs.
Recent work establishes QMA-completeness of the unweighted problem, including on triangle-free graphs~\cite{Grinko2026QMC} and on induced subgraphs of the triangular lattice of maximum degree three~\cite{GharibianEtAl2026QMC}.
These results demonstrate that QMA-completeness with unit coupling strengths can also be achieved using swap-symmetric interactions.

\paragraph{Perturbative gadgets without strong interactions.}
Cao and Nagaj~\cite{Cao2014} developed perturbative gadgets that replace large coupling strengths with increased connectivity and additional auxiliary qubits.
Piddock and Montanaro~\cite{Piddock2015} suggested combining such techniques with their hardness constructions to overcome the need for large interaction weights.
We follow this direction by exploiting swap asymmetry to realize both the excitation penalties and the perturbative interactions using a single fixed local matrix.

\paragraph{Almost-commuting Hamiltonians.}
Arad~\cite{Arad2011} investigated the relationship between the degree of noncommutativity and the promise gap at which quantum computational hardness can persist.
More recently, Faisal, Natarajan, and Poremba~\cite{Faisal2026} established a locality-preserving rounding procedure for almost-commuting two-local qubit Hamiltonians, yielding containment in NP at sufficiently coarse energy resolution.
Complementing these general sufficient conditions for NP containment, our classical-limit classification identifies the exchange strength as the transition scale at the level of polynomial exponents, establishing both NP-completeness at coarser relative resolutions and QMA-completeness at finer relative resolutions.
Furthermore, QMA-completeness can persist even when all pairwise local commutators tend to zero and the full Hamiltonian converges in operator norm to its classical counterpart.

\paragraph{Almost-frustration-free Hamiltonians.}
Deciding exact frustration-freeness of two-local qubit Hamiltonians is tractable through Quantum 2-SAT~\cite{Bravyi2006b}.
De Beaudrap, Osborne, and Eisert~\cite[Sec.~VIII]{deBeaudrapOsborneEisert2010} proposed approximating mildly frustrated spin Hamiltonians by restricting to the efficiently represented ground space of a nearby frustration-free Hamiltonian, obtaining a variational upper bound on the ground energy.
In contrast, for the size-dependent interaction family considered here, we establish certified inverse-polynomial energy approximation in a regime of sufficiently rapid convergence to the frustration-free boundary, and QMA-completeness in another regime.

\paragraph{Energy resolution and Hamiltonian complexity.}
The role of energy resolution in Hamiltonian complexity is central to the quantum PCP conjecture, which asks whether the Local Hamiltonian problem remains QMA-hard at a constant relative promise gap~\cite{AharonovAradVidick2013}.
Deshpande, Gorshkov, and Fefferman~\cite{Deshpande2022} studied the joint dependence of ground-energy estimation on the required precision and the spectral gap, establishing PP-completeness in the regime of inverse-exponential precision and an inverse-polynomial spectral gap.
Our size-dependent framework addresses a different scaling question: how computational complexity depends jointly on the relative energy resolution and the rate at which the local interaction approaches a limiting interaction.
In particular, the complexity transitions established in this work occur within the inverse-polynomial relative promise-gap regime.

\paragraph{Other forms of interaction uniformity.}
Translationally invariant Hamiltonians impose uniformity on the interaction pattern itself~\cite{Kay2007,Kay2008,Vollbrecht2008,Gottesman2009}.
The SIH framework instead fixes the local matrix while allowing the graph to encode the instance.
The general single-interaction compilation framework developed in~\cite{Hecker2026Compiler} establishes hardness at higher locality, whereas the present work achieves QMA-completeness at locality two through a distinct perturbative construction.

\subsection{Organization}

We introduce the SIH and DSIH frameworks, the source problem, and the perturbative tools in \cref{sec:preliminaries}.
In \cref{subsec:sih2-construction}, we establish QMA-completeness for a fixed two-qubit interaction and derive the projector corollary.
In \cref{subsec:sih2-parameter-family}, we establish a complete complexity classification of a fixed two-parameter interaction family.
In \cref{sec:sih2-size-dependent}, we investigate the complexity of size-dependent interactions approaching the classical and frustration-free limits, identifying the roles of relative energy resolution and system size.
We conclude with a discussion of open questions in \cref{sec:discussion}.

\section{Preliminaries}
\label{sec:preliminaries}

\subsection{Notation}

We denote the Pauli matrices by $X,Y,Z$ and the identity operator by $I$, with its dimension determined by context. Subscripts indicate the qubits on which an operator acts, and we omit tensor-product symbols when the supports are unambiguous.

We write $\|A\|$ for the operator norm of $A$ and $\lambda_{\min}(A)$ and $\lambda_{\max}(A)$ for the smallest and largest eigenvalues of a Hermitian operator $A$, respectively.
The spectral width of $A$ is denoted by
\[
W(A)=\lambda_{\max}(A)-\lambda_{\min}(A).
\]
For Hermitian operators $A$ and $B$, we write $A\preceq B$ if $B-A$ is positive semidefinite.
The relations $A\succeq 0$ and $A\succ 0$ denote positive semidefiniteness and positive definiteness, respectively.

\paragraph{Ordered interactions and swap symmetry.}
For a two-qubit interaction $h$, we write $h_{u,v}$ for its application to the ordered pair $(u,v)$, acting as the identity on all remaining qubits.
The first tensor factor of $h$ acts on qubit $u$ and the second on qubit $v$.

Let $\mathsf{SWAP}$ denote the two-qubit swap operator, defined by $\mathsf{SWAP}(\Ket{x}\otimes\Ket{y})=\Ket{y}\otimes\Ket{x}$. Reversing the order of the interacting qubits gives
\[
h_{v,u}=(\mathsf{SWAP}\,h\,\mathsf{SWAP})_{u,v}.
\]
An interaction $h$ is \emph{swap-symmetric} if $\mathsf{SWAP}\,h\,\mathsf{SWAP}=h$, and \emph{swap-asymmetric} otherwise.
It is \emph{swap-antisymmetric} if $\mathsf{SWAP}\,h\,\mathsf{SWAP}=-h$.

Every two-qubit interaction admits a decomposition into its swap-symmetric and swap-antisymmetric components:
\[
h=h_{\mathrm{sym}}+h_{\mathrm{anti}},
\qquad
h_{\mathrm{sym}}=\frac{h+\mathsf{SWAP}\,h\,\mathsf{SWAP}}{2},
\qquad
h_{\mathrm{anti}}=\frac{h-\mathsf{SWAP}\,h\,\mathsf{SWAP}}{2}.
\]
Consequently, applying the same interaction to both orientations of a pair of qubits cancels its swap-antisymmetric component:
\[
h_{u,v}+h_{v,u}=2(h_{\mathrm{sym}})_{u,v}.
\]
This identity will play a central role in our construction.

\subsection{Local Hamiltonian and the Single-Interaction Framework}

The complexity class QMA consists of promise problems for which YES instances admit polynomial-size quantum witnesses that are accepted by a polynomial-time quantum verifier with probability at least $2/3$, whereas for NO instances every quantum witness is accepted with probability at most $1/3$.
When discussing promise problems, we use P and NP to denote their corresponding promise versions.
Unless stated otherwise, we use the absolute promise-gap convention, requiring $b-a\geq 1/p(n)$ for a fixed positive polynomial $p$.
Completeness under this convention means containment for every such fixed polynomial and hardness for a suitable one.

A central QMA-complete problem is the Local Hamiltonian problem, introduced by Kitaev~\cite{Kitaev2002}.

\begin{defn}[$k$-Local Hamiltonian Problem, adapted from~\cite{Kitaev2002,Kempe2004}]\mbox{}\\
\noindent\textbf{Problem Input:} The system size $n$, encoded in unary, and a collection of $m\leq\operatorname{poly}(n)$ Hermitian matrices $H_1,\dots,H_m$ acting on the system. Each term $H_i$ acts nontrivially on at most $k$ qubits, satisfies the operator norm bound $\|H_i\|\leq\operatorname{poly}(n)$, and its local matrix entries are specified with $\operatorname{poly}(n)$ bits. The total Hamiltonian is given by
\[
H=\sum_{i=1}^{m}H_i.
\]
Additionally, the input includes rational thresholds $a<b$, specified with $\operatorname{poly}(n)$ bits, such that $b-a\geq 1/\operatorname{poly}(n)$.

\noindent\textbf{Promise:} One of the following holds:
\begin{itemize}
    \item There exists a quantum state $\Ket{\phi}$ such that its energy with respect to $H$ is at most $a$, i.e., $\Bra{\phi}H\Ket{\phi}\leq a$.
    \item For every quantum state $\Ket{\phi}$, its energy with respect to $H$ is at least $b$, i.e., $\Bra{\phi}H\Ket{\phi}\geq b$.
\end{itemize}

\noindent\textbf{Output:} Determine which of these two possibilities is the case.
\end{defn}

For every constant $k$, the $k$-Local Hamiltonian problem belongs to QMA, and it is QMA-complete for every fixed $k\geq 2$~\cite{Kitaev2002,Kempe2004}.

We specialize the Single-Interaction Hamiltonian framework introduced in~\cite{Hecker2026Compiler} to locality two.
We consider both the fixed-interaction setting (SIH) and the size-dependent setting (DSIH).
In the former, the interaction is independent of the input instance and system size, whereas in the latter, it may depend only on the total number of qubits.

\begin{defn}[Single-Interaction Two-Local Hamiltonian Problem]
\label{def: SIH}
Fix a two-qubit Hermitian matrix $h$, independent of both the input instance and the system size. We require its entries to be polynomial-time computable: given a precision parameter $q$, rational approximations to the real and imaginary parts of all entries of $h$ with additive error at most $2^{-q}$ can be computed in time polynomial in $q$.

\medskip
\noindent\textbf{Problem Input:} The system size $n$, encoded in unary, a simple directed graph $G=(V,E)$ with $V=[n]$, and rational thresholds $a<b$, specified with $\operatorname{poly}(n)$ bits, such that $b-a\geq 1/\operatorname{poly}(n)$.

\noindent\textbf{Promise:} Define the Hamiltonian
\[
H_G=\sum_{(u,v)\in E}h_{u,v}.
\]
One of the following holds:
\begin{itemize}
    \item $\lambda_{\min}(H_G)\leq a$.
    \item $\lambda_{\min}(H_G)\geq b$.
\end{itemize}

\noindent\textbf{Output:} Determine which of these two possibilities is the case.
\end{defn}

We denote this problem by $\mathrm{SIH}_2(h)$, omitting the argument when the interaction is clear from context or when referring to the framework in general.

Throughout this work, a simple directed graph may contain both directed edges $(u,v)$ and $(v,u)$, but contains neither repeated directed edges nor self-loops. The energy minimization is performed over the entire Hilbert space.

\begin{defn}[Size-Dependent Single-Interaction Two-Local Hamiltonian Problem]
\label{def:dsih2}
The problem is defined as in \cref{def: SIH}, except that the fixed interaction $h$ is replaced by a family of two-qubit Hermitian matrices
\[
\mathcal F=\{h^{(n)}\}_{n\geq1}.
\]
The family $\mathcal F$ is fixed as part of the definition of the promise problem.
For an instance on $n$ qubits with simple directed graph $G=(V,E)$, the associated Hamiltonian is
\[
H_G^{(n)}=\sum_{(u,v)\in E}h^{(n)}_{u,v}.
\]
The interaction $h^{(n)}$ depends only on $n$ and not on any other instance-specific parameter.

We require the family to be uniformly polynomial-time computable: given $1^n$ and a precision parameter $q$, rational approximations to the real and imaginary parts of all entries of $h^{(n)}$ with additive error at most $2^{-q}$ can be computed in time polynomial in $n$ and $q$.
We additionally require
\[
\|h^{(n)}\|\leq\operatorname{poly}(n).
\]
All remaining input and promise conditions are unchanged.
\end{defn}

We denote this problem by $\mathrm{DSIH}_2(\mathcal F)$, omitting the argument when the family is clear from context or when referring to the framework in general.

\begin{lemma}[QMA containment]
\label{lem:sih2-containment}
For any fixed polynomial-time computable two-qubit interaction $h$, the problem $\mathrm{SIH}_2(h)$ belongs to QMA.
Similarly, for any family $\mathcal F$ satisfying \cref{def:dsih2}, the problem $\mathrm{DSIH}_2(\mathcal F)$ belongs to QMA.
\end{lemma}

\begin{proof}
Let $(n,G,a,b)$ be an instance of $\mathrm{SIH}_2(h)$, with $m=|E|\leq n(n-1)$ and promise gap $g=b-a$.
By the polynomial-time computability of $h$, we can efficiently construct a Hermitian approximation $\widetilde h$ with rational real and imaginary parts satisfying
\[
\|h-\widetilde h\|
\leq
\min\left\{1,\frac{g}{4\max\{1,m\}}\right\}.
\]
Define
\[
\widetilde H_G=\sum_{(u,v)\in E}\widetilde h_{u,v}.
\]
By the triangle inequality,
\[
\|H_G-\widetilde H_G\|\leq\frac{g}{4}.
\]
The variational principle therefore gives
\[
|\lambda_{\min}(H_G)-\lambda_{\min}(\widetilde H_G)|\leq\frac{g}{4}.
\]
Setting
\[
\widetilde a=a+\frac{g}{4},
\qquad
\widetilde b=b-\frac{g}{4}
\]
preserves the YES and NO cases, with promise gap $\widetilde b-\widetilde a=g/2$.

Since $h$ is fixed and $g$ is inverse-polynomially bounded below, the approximation can be computed in polynomial time.
The resulting instance satisfies the requirements of 2-Local Hamiltonian, which belongs to QMA.

The same argument applies to $\mathrm{DSIH}_2(\mathcal F)$.
Uniform polynomial-time computability ensures that $h^{(n)}$ can be approximated efficiently, while the bound on $\|h^{(n)}\|$ ensures that the local norm requirement is satisfied.

\end{proof}

\subsection{Positive-Weight XY Hamiltonians}
\label{subsec:xy-source}

We reduce from the positive-weight antiferromagnetic XY Hamiltonian problem.
We denote the XY interaction acting on qubits $u$ and $v$ by
\[
K_{uv}=X_uX_v+Y_uY_v.
\]
The interaction has operator norm $\|K_{uv}\|=2$.

\begin{defn}[Positive-Weight XY Hamiltonian Problem, adapted from~\cite{Piddock2015}]\mbox{}\\
\noindent\textbf{Problem Input:} The system size $n$, encoded in unary, and a Hamiltonian of the form
\[
H_{XY}^{\mathrm{wt}}=\sum_{j=1}^{r}\alpha_j K_{u_jv_j},
\qquad \alpha_j\geq 0,
\]
where $r\leq\operatorname{poly}(n)$, each interaction acts on two distinct qubits, and the coefficients $\alpha_j$ are polynomially bounded rational numbers specified with $\operatorname{poly}(n)$ bits. Additionally, the input includes rational thresholds $a<b$, specified with $\operatorname{poly}(n)$ bits, such that $b-a\geq 1/\operatorname{poly}(n)$.

\noindent\textbf{Promise:} One of the following holds:
\begin{itemize}
    \item $\lambda_{\min}(H_{XY}^{\mathrm{wt}})\leq a$.
    \item $\lambda_{\min}(H_{XY}^{\mathrm{wt}})\geq b$.
\end{itemize}

\noindent\textbf{Output:} Determine which of these two possibilities is the case.
\end{defn}

Piddock and Montanaro established the following result.

\begin{thm}[Piddock and Montanaro~\cite{Piddock2015}]
\label{thm:weighted-xy-hardness}
The positive-weight antiferromagnetic XY Hamiltonian problem is QMA-complete.
\end{thm}

Although the XY Hamiltonian preserves total magnetization, the energy minimization in this problem is performed over the entire Hilbert space. This distinguishes it from the unweighted XY Hamiltonian problem at fixed magnetization studied by Childs, Gosset, and Webb~\cite{Childs2015}.

\paragraph{Reduction to integer multiplicities.}
To represent the weighted source Hamiltonian as a list of unit-weight interaction occurrences, we specialize the normalization technique developed in~\cite{Hecker2026Compiler}.

\begin{lemma}[Positive-integer-weight XY Hamiltonians]
\label{lem:sih2-xy-occurrences}
The positive-weight XY Hamiltonian problem remains QMA-complete when all nonzero coupling strengths are positive integers of polynomial magnitude.
Hardness holds even for instances with a promise gap of at least two.

Equivalently, the Hamiltonian may be specified as a polynomial-length list of interaction occurrences,
\[
K=\sum_{e=1}^{M}K_{u_ev_e},
\]
where repeated occurrences on the same pair of qubits are permitted.
\end{lemma}

\begin{proof}
Consider an instance of the positive-weight XY Hamiltonian problem,
\[
H_{XY}^{\mathrm{wt}}=\sum_{j=1}^{r}\alpha_j K_{u_jv_j},
\]
with promise thresholds $a_0<b_0$ and promise gap $g_0=b_0-a_0$.

Choose the integer scaling factor
\[
T=\max\left\{1,\left\lceil\frac{4r}{g_0}\right\rceil\right\},
\]
and define $z_j=\operatorname{round}(T\alpha_j)\geq 0$. Replacing the $j$-th weighted interaction by $z_j$ unit-weight occurrences gives the Hamiltonian
\[
K=\sum_{e=1}^{M}K_{u_ev_e},
\]
where $M=\sum_{j=1}^{r}z_j$. Since $T$ and the coefficients $\alpha_j$ are polynomially bounded, so are the integers $z_j$ and the total number of occurrences $M$.

Using $|\alpha_j-z_j/T|\leq 1/(2T)$ and $\|K_{uv}\|=2$, we obtain
\[
\left\|H_{XY}^{\mathrm{wt}}-\frac{1}{T}K\right\|
\leq\sum_{j=1}^{r}\left|\alpha_j-\frac{z_j}{T}\right|\|K_{u_jv_j}\|
\leq\frac{r}{T}
\leq\frac{g_0}{4}.
\]
Consequently,
\[
\left|\lambda_{\min}(K)-T\lambda_{\min}(H_{XY}^{\mathrm{wt}})\right|\leq r.
\]

We therefore set the new promise thresholds to
\[
a=Ta_0+r,
\qquad
b=Tb_0-r.
\]
These thresholds preserve the YES and NO cases, and the resulting promise gap satisfies
\[
g=b-a=Tg_0-2r
\geq\frac{Tg_0}{2}
\geq\max\left\{\frac{g_0}{2},2r\right\}.
\]
Thus, whenever $r\geq1$, the resulting promise gap is at least two.
The case $r=0$ is trivially decidable and can be mapped directly to fixed YES or NO instances with promise gap at least two.
Since $T$ and $M$ are polynomially bounded and the output thresholds have polynomial-bit descriptions, the reduction takes polynomial time.

Membership in QMA follows from that of 2-Local Hamiltonian.
\end{proof}

We refer to the problem in its occurrence-list formulation as the XY occurrence Hamiltonian problem.

If $M=0$, then $K=0$, and the resulting promise problem is trivially decidable in polynomial time.
Since $\|K\|\leq2M$, promised instances with thresholds outside $[-2M,2M]$ can also be decided directly.
Such instances can be mapped to fixed YES or NO instances of the target problem.
Hence, in subsequent hardness reductions, we may assume without loss of generality that $M\geq1$, $g\geq2$, and $a,b\in[-2M,2M]$.

Although the occurrence list may contain repeated interactions on the same pair of qubits, our construction introduces separate mediators for each occurrence to ensure that the resulting SIH instance contains no repeated ordered pairs.

\subsection{Perturbative Framework}
\label{subsec:operator-inequalities}

We recall the operator inequalities and perturbative tools used in our construction.

\paragraph{Stability of the ground energy.}
For Hermitian operators $A$ and $B$ acting on the same Hilbert space, the variational principle implies
\[
|\lambda_{\min}(A)-\lambda_{\min}(B)|\leq\|A-B\|.
\]

\paragraph{Order reversal under inversion.}
For positive-definite operators $A$ and $B$ satisfying $0\prec A\preceq B$, their inverses satisfy
\[
B^{-1}\preceq A^{-1}.
\]

\paragraph{Schur complement.}
Consider a Hermitian block operator
\[
H=
\begin{pmatrix}
A & B\\
B^\dagger & D
\end{pmatrix},
\]
where $D\succ 0$. The Schur complement of $D$ in $H$ is
\[
A-BD^{-1}B^\dagger.
\]
The operator $H$ is positive semidefinite if and only if its Schur complement is positive semidefinite:
\[
H\succeq 0
\quad\Longleftrightarrow\quad
A-BD^{-1}B^\dagger\succeq 0.
\]
Moreover,
\[
\dim\ker H=\dim\ker(A-BD^{-1}B^\dagger).
\]

\paragraph{Energy-dependent effective Hamiltonian.}
Consider a Hamiltonian $H=H_0+V$, where $H_0\succeq 0$ has a zero-energy ground space and a spectral gap $\Delta>0$.
Let $P$ denote the orthogonal projector onto the ground space of $H_0$, and let $Q=I-P$.

Since $H_0P=PH_0=0$, the Hamiltonian admits the block representation
\[
H=
\begin{pmatrix}
PVP & PVQ\\
QVP & QH_0Q+QVQ
\end{pmatrix}
\]
with respect to the decomposition into the ranges of $P$ and $Q$.

For any real energy parameter $z<\lambda_{\min}(QHQ|_Q)$, define the energy-dependent effective Hamiltonian
\[
F(z)=PVP-PVQ(QHQ-zI_Q)^{-1}QVP.
\]
Here, $I_P$ and $I_Q$ denote the identity operators on the ranges of $P$ and $Q$, respectively.
Throughout the perturbative analysis, inverses of operators restricted to the range of $Q$ are taken on that subspace.
The effective Hamiltonians are regarded as operators on the range of $P$.

By the Schur-complement identities above,
\[
H-zI\succeq 0
\quad\Longleftrightarrow\quad
F(z)-zI_P\succeq 0,
\]
and
\[
\dim\ker(H-zI)=\dim\ker(F(z)-zI_P).
\]

Suppose that $E=\lambda_{\min}(H)$ satisfies $E<\lambda_{\min}(QHQ|_Q)$.
Then $H-EI$ is positive semidefinite and singular.
By the Schur-complement identities above, the same holds for $F(E)-EI_P$, yielding the exact identity
\[
E=\lambda_{\min}(F(E)).
\]
Although this identity is exact, it is implicit because $F(E)$ depends on the unknown ground energy $E$.
This motivates approximating $F(E)$ by an energy-independent effective Hamiltonian.

\paragraph{Second-order approximation.}
The perturbative gadget approach uses virtual transitions between the ground and excited subspaces of $H_0$ to generate effective interactions within its ground space~\cite{Cao2014}.

Writing
\[
QHQ-zI_Q=QH_0Q+QVQ-zI_Q,
\]
the inverse appearing in $F(z)$ admits a convergent Neumann series whenever
\[
\|QVQ-zI_Q\|<\Delta.
\]
Under this condition,
\[
\begin{aligned}
(QHQ-zI_Q)^{-1}
={}&(QH_0Q)^{-1}\\
&-(QH_0Q)^{-1}(QVQ-zI_Q)(QH_0Q)^{-1}\\
&+\cdots.
\end{aligned}
\]

Retaining the leading term of the inverse in $F(z)$ yields the second-order approximation
\[
H_{\mathrm{eff}}^{(\leq 2)}
=PVP-PVQ(QH_0Q)^{-1}QVP.
\]

The first-order contribution $PVP$ describes the direct action of the perturbation within the ground space, whereas the second-order contribution
\[
H_{\mathrm{eff}}^{(2)}
=-PVQ(QH_0Q)^{-1}QVP
\]
arises from virtual transitions to the excited subspace and back, weighted by the inverse excitation energies.

In the construction of \cref{subsec:sih2-construction}, the first-order contribution vanishes, and the desired interaction is generated at second order.
The Neumann expansion motivates this approximation, but we control its error directly by comparing the exact energy-dependent effective Hamiltonian with its second-order approximation through order reversal under inversion.
The resulting bound depends on the perturbation norm relative to the unperturbed spectral gap.

\section{QMA-Completeness of a Fixed Two-Local Interaction}
\label{subsec:sih2-construction}

We establish QMA-completeness of $\mathrm{SIH}_2$ by adapting the strong-from-weak perturbative construction of Cao and Nagaj~\cite{Cao2014}.
The main challenge is to generate both the excitation penalties and the perturbative interactions using a single fixed interaction.
We achieve this through pairs of oppositely oriented edges and balanced mediator pairs.

\begin{thm}
\label{thm:sih2-qma-complete}
The Single-Interaction Two-Local Hamiltonian problem $\mathrm{SIH}_2(h)$ is QMA-complete for the fixed interaction
\begin{align}
\label{eq:sih2-interaction}
h=Z\otimes Z+X\otimes Y-Y\otimes X.
\end{align}
\end{thm}

By \cref{lem:sih2-xy-occurrences}, it suffices to reduce from the XY occurrence Hamiltonian
\[
K=\sum_{e=1}^{M}K_{u_ev_e},
\]
The Hamiltonian $K$ acts on $n$ qubits, which we collectively refer to as the work register, and has promise thresholds $a<b$ with gap $g=b-a$.
As discussed in the preliminaries, we may assume without loss of generality that $M\geq 1$.

We first construct the interaction graph and analyze the ground space of the associated unperturbed Hamiltonian.
We then derive the second-order effective Hamiltonian and bound the ground-energy approximation error.
Finally, we choose polynomially bounded parameters and complete the QMA-completeness proof.

\subsection{Interaction Graph and Hamiltonian}

Our goal is to reproduce the ground energy of $K$, up to a known scaling, an energy shift, and a controllable approximation error.
The source Hamiltonian may contain repeated interactions on the same pair of work qubits, whereas the SIH instance must use each ordered pair at most once.
We overcome this restriction by introducing a separate pair of mediator qubits for each occurrence and coupling them to a shared core.

The core consists of two disjoint auxiliary registers $\mathcal A$ and $\mathcal B$, each containing $L$ qubits, where $L$ is a positive integer to be chosen later.
We connect every qubit in $\mathcal A$ to every qubit in $\mathcal B$ using both orientations of the fixed interaction.
Define
\[
D_{i,j}=X_iY_j-Y_iX_j.
\]
The two orientations satisfy
\[
h_{i,j}=Z_iZ_j+D_{i,j},
\qquad
h_{j,i}=Z_iZ_j-D_{i,j},
\]
and therefore
\[
h_{i,j}+h_{j,i}=2Z_iZ_j.
\]
Pairs of opposite orientations generate pure Ising interactions.

The resulting core Hamiltonian is
\[
H_{\mathrm{core}}
=\sum_{x\in\mathcal A}\sum_{y\in\mathcal B}
(h_{x,y}+h_{y,x})
=2\sum_{x\in\mathcal A}\sum_{y\in\mathcal B}Z_xZ_y.
\]

For each target occurrence indexed by $e$, with endpoints $u_e$ and $v_e$, we introduce two fresh mediator qubits, $c_{e,\mathcal A}$ and $c_{e,\mathcal B}$, anchored to the core registers $\mathcal A$ and $\mathcal B$, respectively.
We denote the set of all mediators by
\[
\mathcal C
=\bigcup_{e=1}^{M}
\{c_{e,\mathcal A},c_{e,\mathcal B}\}.
\]

Each mediator is connected to every qubit in its assigned core register using both orientations of the fixed interaction.
The resulting anchor Hamiltonian is
\[
H_{\mathrm{anchor}}
=2\sum_{e=1}^{M}
\left(
\sum_{x\in\mathcal A}Z_{c_{e,\mathcal A}}Z_x
+
\sum_{y\in\mathcal B}Z_{c_{e,\mathcal B}}Z_y
\right).
\]

The anchor interactions generate excitation penalties whose strength is controlled by $L$.
In either ground-state configuration of the core, the two mediators associated with each occurrence favor opposite computational-basis states.
As we show below, this ensures that their contributions to unwanted single-qubit terms cancel, while their contributions to the desired XY interaction add.

\begin{figure}[htbp]
\centering
\begin{tikzpicture}[
    >=Latex,
    font=\small,
    register/.style={draw, rounded corners=2pt, fill=blue!7, minimum width=2.35cm, minimum height=.95cm, align=center},
    qubit/.style={circle, draw, minimum size=7mm, inner sep=2pt},
    mediator/.style={qubit, fill=blue!7},
    paired/.style={<->, thick, black!70},
    active/.style={->, semithick, darkblue}
]
\node[register] (a) at (-2.35,2.35) {$\mathcal A$\\$L$ qubits};
\node[register] (b) at (2.35,2.35) {$\mathcal B$\\$L$ qubits};
\node[mediator] (ca) at (-2.35,.45) {$c_{e,\mathcal A}$};
\node[mediator] (cb) at (2.35,.45) {$c_{e,\mathcal B}$};
\node[qubit] (u) at (0,1.0) {$u_e$};
\node[qubit] (v) at (0,-.75) {$v_e$};
\draw[paired] (a) -- node[above] {all pairs} (b);
\draw[paired] (a) -- (ca);
\draw[paired] (b) -- (cb);
\draw[active] (u) -- (ca);
\draw[active] (u) -- (cb);
\draw[active] (ca) -- (v);
\draw[active] (cb) -- (v);
\end{tikzpicture}
\caption{Interaction graph for one occurrence $e$ in the positive-Ising construction. The core registers $\mathcal A$ and $\mathcal B$ are connected by both directed edges for every cross-register pair. Each mediator is similarly connected to every qubit of its assigned register by both orientations. The four singly directed active edges (blue) form two directed paths from $u_e$ to $v_e$. All occurrences share the same core, but each has its own fresh mediator pair.}
\label{fig:sih2-balanced-mediator-graph}
\end{figure}
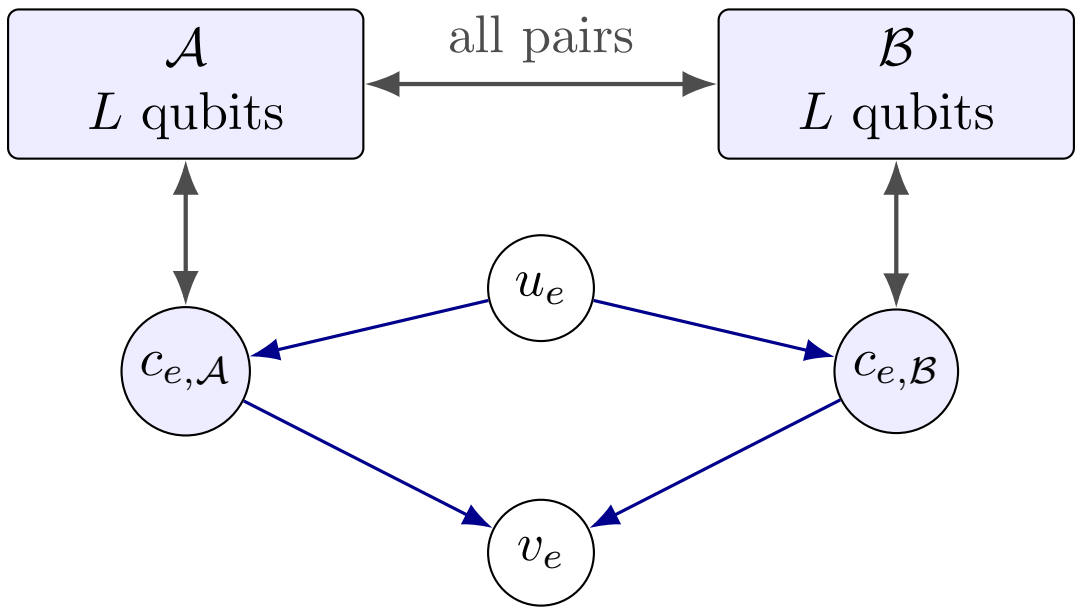

Finally, we connect the mediators to the work register.
For every mediator $c$ associated with occurrence $e$, we add the directed edges
\[
(u_e,c),\qquad(c,v_e).
\]
We refer to these edges as active edges.
Unlike the core and anchor connections, these edges are not paired with their reverse orientations.
Their exchange components therefore couple the preferred and excited states of the mediator, generating an effective interaction between $u_e$ and $v_e$ at second order.
The interaction graph for one occurrence is illustrated in \cref{fig:sih2-balanced-mediator-graph}.

For each mediator $c$, let $u(c)$ and $v(c)$ denote the endpoints of its associated target occurrence.
The contribution of all active edges is
\[
\begin{aligned}
V
&=\sum_{c\in\mathcal C}
\left(h_{u(c),c}+h_{c,v(c)}\right)\\
&=\sum_{c\in\mathcal C}
\left[
Z_c(Z_{u(c)}+Z_{v(c)})
+D_{u(c),c}+D_{c,v(c)}
\right].
\end{aligned}
\]

Combining the three components, the physical Hamiltonian is
\begin{align}
\label{eq:sih2-physical}
\widehat H=H_{\mathrm{core}}+H_{\mathrm{anchor}}+V.
\end{align}

The construction contains $2M$ mediator qubits, and the work, core, and mediator registers are pairwise disjoint.
Since each target occurrence uses fresh mediators and acts on two distinct work qubits, no repeated directed edges or self-loops are introduced.
Thus, $\widehat H$ is an unweighted sum of applications of the fixed interaction $h$ on a simple directed graph, as required.

\subsection{Core Sectors and the Unperturbed Gap}

The core Hamiltonian has minimum energy $-2L^2$, attained by exactly two computational-basis configurations:
\[
\Ket{0}_{\mathcal A}^{\otimes L}\Ket{1}_{\mathcal B}^{\otimes L},
\qquad
\Ket{1}_{\mathcal A}^{\otimes L}\Ket{0}_{\mathcal B}^{\otimes L}.
\]
We refer to these two configurations as valid core configurations.
For either configuration, every anchor interaction can simultaneously attain its minimum energy by placing each mediator in the computational-basis state opposite to the qubits of its assigned core register.
Since there are $2M$ mediators, each connected to $L$ core qubits, the minimum anchor energy is $-4ML$.
Thus, the minimum energy of the combined core and anchor Hamiltonian is
\[
E_{\mathrm{base}}=-2L^2-4ML.
\]

For the spectral analysis, we define the shifted Hamiltonians
\[
H_0=H_{\mathrm{core}}+H_{\mathrm{anchor}}-E_{\mathrm{base}}I,
\qquad
H_{\mathrm{sim}}=\widehat H-E_{\mathrm{base}}I=H_0+V.
\]
The shift is used only for the analysis; the Hamiltonian defining the SIH instance remains $\widehat H$.

By construction, $H_0\succeq0$.
Its ground space is spanned by states in which the core is in a valid configuration, all mediators occupy their preferred computational-basis states, and the work register is unrestricted.

Since both $H_{\mathrm{core}}$ and $H_{\mathrm{anchor}}$ consist exclusively of $ZZ$ interactions, $H_0$ is diagonal in the computational basis of the core and mediator registers.
In a valid core configuration, flipping a single mediator from its preferred state increases its anchor energy by $4L$.
Any incorrect core configuration contains at least $L$ pairs of equal computational-basis values across the two core registers.
Indeed, if either register contains both computational-basis values, every qubit in the opposite register has at least one equal-valued neighbor.
Otherwise, both registers are uniform, and an incorrect configuration has $L^2$ such pairs.
Since each such pair increases the core energy by $4$ relative to its minimum contribution, every incorrect core configuration has core energy at least $4L$ above its minimum.
Since the anchor Hamiltonian is bounded below by $-4ML$, such configurations have unperturbed energy at least $4L$ above $E_{\mathrm{base}}$.
The lower bound of $4L$ is attained by flipping a single mediator in a valid core configuration.
The spectral gap of $H_0$ is therefore exactly
\[
\Delta=4L.
\]

For every core qubit $x\in\mathcal A\cup\mathcal B$, the operator $Z_x$ commutes with $\widehat H$, since the core and anchor Hamiltonians contain only $ZZ$ interactions and $V$ acts exclusively on the work and mediator registers.
Thus, the Hamiltonian decomposes into invariant sectors labeled by the computational-basis configurations of the core.

The two valid core sectors have identical spectra.
Exchanging the core configurations reverses the preferred states of all mediators.
Since the two mediators associated with each occurrence have identical active connections, the restricted Hamiltonians are equivalent under the relabeling $c_{e,\mathcal A}\leftrightarrow c_{e,\mathcal B}$ for every occurrence $e$.

To analyze the valid core sectors, we fix the configuration
\[
\Ket{0}_{\mathcal A}^{\otimes L}\Ket{1}_{\mathcal B}^{\otimes L}.
\]
For each mediator $c\in\mathcal C$, let $b_c\in\{0,1\}$ denote its preferred computational-basis value.
In the chosen core sector,
\[
b_{c_{e,\mathcal A}}=1,
\qquad
b_{c_{e,\mathcal B}}=0.
\]
Within this sector, every mediator excitation contributes an energy of $4L$.
The restriction of the unperturbed Hamiltonian, which we continue to denote by $H_0$, is therefore
\[
H_0=4L\sum_{c\in\mathcal C}
\Ket{1-b_c}\Bra{1-b_c}_c.
\]

Let $\Ket{\Omega}$ denote the product state in which all mediators occupy their preferred states, and define
\[
P=I_{\mathrm{work}}\otimes\Ket{\Omega}\Bra{\Omega},
\qquad
Q=I-P.
\]
Here $P$ projects onto the unperturbed ground space within the chosen core sector, while $Q$ projects onto states with at least one excited mediator.
Consequently,
\begin{align}
\label{eq:sih2-gap}
PH_0P=0,
\qquad
QH_0Q\succeq4LQ.
\end{align}

The two mediators associated with each occurrence have opposite preferred computational-basis values, so their diagonal contributions to $V$ cancel within the range of $P$.
The exchange terms have vanishing matrix elements within this subspace, giving
\[
PVP=0.
\]
By the variational principle, the ground energy of $H_{\mathrm{sim}}$ in the chosen valid core sector is at most zero.

It remains to exclude the incorrect core sectors.
Since each of the $2M$ mediator participates in two active interactions and $\|h\|=3$, the perturbation satisfies
\[
\|V\|\leq12M.
\]
In any incorrect core sector, the unperturbed energy is at least $4L$.
Hence,
\begin{align}
\label{eq:sih2-invalid-core}
\lambda_{\min}(H_{\mathrm{sim}}|_{\mathrm{incorrect}})
\geq4L-12M.
\end{align}
For $L>3M$, this lower bound is strictly positive, whereas the ground energy in either valid core sector is at most zero.
Since the two valid sectors have identical spectra, the ground energy of the full Hamiltonian $H_{\mathrm{sim}}$ equals that of its restriction to the chosen valid sector.

Under this condition, we restrict the subsequent analysis to the work and mediator registers, with $P$ and $Q$ defined as above.

Although $PVP=0$, the perturbation $V$ couples the unperturbed ground space to excited mediator states.
These virtual transitions induce a nontrivial effective interaction on the work register, which we compute next.

\subsection{Second-Order Interaction}

Write $V=V_{\mathrm{diag}}+\sum_{c\in\mathcal C}T_c$, with
\[
V_{\mathrm{diag}}=\sum_{c\in\mathcal C}Z_c(Z_{u(c)}+Z_{v(c)}),
\qquad
T_c=D_{u(c),c}+D_{c,v(c)}.
\]
We now evaluate the second-order contribution to the effective Hamiltonian,
\[
H_{\mathrm{eff}}^{(2)}
=-PVQ(QH_0Q)^{-1}QVP,
\]
where the inverse is taken on the range of $Q$.

The diagonal operator $V_{\mathrm{diag}}$ preserves the range of $P$, and the contributions from each mediator pair cancel within this subspace.
Thus, $V_{\mathrm{diag}}P=0$, so only the exchange operators $T_c$ contribute to the second-order effective Hamiltonian.
Each $T_c$ flips mediator $c$ in the computational basis, mapping the range of $P$ into the subspace containing exactly one excited mediator.
Hence,
\[
QT_cP=T_cP,
\qquad
H_0T_cP=4LT_cP.
\]
Therefore,
\[
(QH_0Q)^{-1}T_cP=\frac{1}{4L}T_cP.
\]
Substituting into the second-order expression gives
\[
H_{\mathrm{eff}}^{(2)}
=-\frac{1}{4L}\sum_{c,d\in\mathcal C}PT_cT_dP.
\]

For distinct mediators $c\neq d$, the operator $T_cT_d$ flips both mediators, mapping the range of $P$ into its orthogonal complement.
Hence,
\[
PT_cT_dP=0
\qquad(c\neq d),
\]
and the second-order contribution reduces to
\[
H_{\mathrm{eff}}^{(2)}
=-\frac{1}{4L}\sum_{c\in\mathcal C}PT_c^2P.
\]

For a mediator $c$ associated with a target occurrence with endpoints $u$ and $v$, write
\[
R_x=X_u-X_v,\qquad R_y=Y_v-Y_u,
\qquad T_c=R_xY_c+R_yX_c.
\]
Using $X^2=Y^2=I$, $XY=iZ$, and $YX=-iZ$, we obtain
\[
\begin{aligned}
T_c^2
&=R_x^2+R_y^2-i[R_x,R_y]Z_c\\
&=4I-2K_{uv}-2Z_c(Z_u+Z_v),
\end{aligned}
\]
where $[R_x,R_y]=-2i(Z_u+Z_v)$.
Since $P$ projects onto the preferred mediator configuration, $Z_cP=(-1)^{b_c}P$.
Therefore,
\[
PT_c^2P=
\begin{cases}
[4I-2K_{uv}-2(Z_u+Z_v)]P, & b_c=0,\\
[4I-2K_{uv}+2(Z_u+Z_v)]P, & b_c=1.
\end{cases}
\]

For each occurrence $e$, the mediators $c_{e,\mathcal A}$ and $c_{e,\mathcal B}$ have preferred computational-basis states $\Ket{1}$ and $\Ket{0}$, respectively.
Their contributions to the single-qubit terms $Z_{u_e}+Z_{v_e}$ cancel, while their contributions to the XY interaction add:
\[
P(T_{c_{e,\mathcal A}}^2+T_{c_{e,\mathcal B}}^2)P
=(8I-4K_{u_ev_e})P.
\]
Summing over all $M$ target occurrences gives
\[
\sum_{c\in\mathcal C}PT_c^2P=(8MI-4K)P.
\]

Identifying the unperturbed ground space within the chosen core sector with the work-register Hilbert space, we obtain
\begin{align}
\label{eq:sih2-effective}
H_{\mathrm{eff}}^{(2)}
=-PVQ(QH_0Q)^{-1}QVP
=\frac{1}{L}(K-2MI).
\end{align}

\subsection{Ground-Energy Error}

Working within the chosen valid core sector, we bound the ground-energy error of the second-order approximation.
We define the following operators on the excited subspace:
\[
H_{0,Q}=QH_0Q|_Q,
\qquad
H_Q=QH_{\mathrm{sim}}Q|_Q,
\]
and define $B=PVQ$.

Recall that $H_{0,Q}\succeq4LI_Q$ and $\|V\|\leq12M$.
Defining
\[
\eta=\frac{3M}{L},
\]
we obtain
\[
-\eta H_{0,Q}
\preceq QVQ|_Q
\preceq\eta H_{0,Q},
\]
and hence
\[
(1-\eta)H_{0,Q}
\preceq H_Q
\preceq(1+\eta)H_{0,Q}.
\]
We assume $L\geq6M$ throughout this analysis, ensuring that $\eta\leq1/2$ and $H_Q\succ0$.

Let $E=\lambda_{\min}(H_{\mathrm{sim}})$.
Since $PVP=0$, the variational principle gives $E\leq0$.
Using $\lambda_{\min}(H_0)=0$ and the ground-energy stability inequality, we obtain
\[
|E|\leq\|V\|\leq12M.
\]
Consequently,
\[
0\preceq-EI_Q\preceq\eta H_{0,Q},
\]
and therefore
\[
(1-\eta)H_{0,Q}
\preceq H_Q-EI_Q
\preceq(1+2\eta)H_{0,Q}.
\]
By order reversal under inversion,
\[
\frac{1}{1+2\eta}H_{0,Q}^{-1}
\preceq(H_Q-EI_Q)^{-1}
\preceq\frac{1}{1-\eta}H_{0,Q}^{-1}.
\]

Since $E\leq0$ and $H_Q\succ0$, the Schur-complement identities give
\[
E=\lambda_{\min}(F(E)),
\qquad
F(E)=-B(H_Q-EI_Q)^{-1}B^\dagger.
\]
Recall that the second-order effective Hamiltonian satisfies
\[
H_{\mathrm{eff}}^{(2)}
=-BH_{0,Q}^{-1}B^\dagger
=\frac{1}{L}(K-2MI_P).
\]
Applying the order-preserving map $A\mapsto BAB^\dagger$ to the inverse inequality and multiplying by $-1$ gives
\[
\frac{1}{1-\eta}H_{\mathrm{eff}}^{(2)}
\preceq F(E)
\preceq\frac{1}{1+2\eta}H_{\mathrm{eff}}^{(2)}.
\]

Subtracting $H_{\mathrm{eff}}^{(2)}$ from the preceding inequalities and using $H_{\mathrm{eff}}^{(2)}\preceq0$ and $\eta\leq1/2$, we obtain
\[
\begin{aligned}
\|F(E)-H_{\mathrm{eff}}^{(2)}\|
&\leq
\max\left\{
\frac{\eta}{1-\eta},
\frac{2\eta}{1+2\eta}
\right\}
\|H_{\mathrm{eff}}^{(2)}\|\\
&\leq2\eta\|H_{\mathrm{eff}}^{(2)}\|.
\end{aligned}
\]
Using $\|K\|\leq2M$, we have $\|H_{\mathrm{eff}}^{(2)}\|\leq4M/L$, and hence
\[
\|F(E)-H_{\mathrm{eff}}^{(2)}\|
\leq\frac{24M^2}{L^2}.
\]

Finally, since $E=\lambda_{\min}(F(E))$, the ground-energy stability inequality yields
\begin{align}
\label{eq:sih2-energy-error}
\left|
E-\frac{\lambda_{\min}(K)-2M}{L}
\right|
\leq\frac{24M^2}{L^2}.
\end{align}

\subsection{Polynomial Parameters and QMA-Completeness}

\begin{proof}[Proof of \cref{thm:sih2-qma-complete}]
By \cref{lem:sih2-xy-occurrences}, it suffices to reduce from the XY occurrence Hamiltonian $K$, with promise thresholds $a<b$ and gap $g=b-a$.
For $L\geq6M$, the ground-energy estimate in \cref{eq:sih2-energy-error} gives
\[
\left|
E-\frac{\lambda_{\min}(K)-2M}{L}
\right|
\leq\frac{24M^2}{L^2}.
\]
The scaling of the simulated ground energy reduces the source promise gap by a factor of $1/L$.
To preserve the promised cases, we require the approximation error to be at most $g/(4L)$.

Choose
\begin{align}
\label{eq:sih2-parameters}
L=\left\lceil
\max\left\{
6M,\frac{96M^2}{g}
\right\}
\right\rceil.
\end{align}
By construction, $L\geq6M$ and $L\geq96M^2/g$.
The former ensures that the ground-energy error bound applies, while the latter gives
\[
\frac{24M^2}{L^2}\leq\frac{g}{4L}.
\]

Since $L\geq6M>3M$, the incorrect core sectors are excluded by the argument following \cref{eq:sih2-invalid-core}.
The ground-energy estimate therefore applies to the full shifted Hamiltonian $H_{\mathrm{sim}}$.

Restoring the energy shift $E_{\mathrm{base}}=-2L^2-4ML$, we obtain
\[
\left|
\lambda_{\min}(\widehat H)
-\left(
E_{\mathrm{base}}+
\frac{\lambda_{\min}(K)-2M}{L}
\right)
\right|
\leq\frac{g}{4L}.
\]

If $\lambda_{\min}(K)\leq a$, then
\[
\lambda_{\min}(\widehat H)
\leq E_{\mathrm{base}}+\frac{a-2M}{L}
+\frac{g}{4L}.
\]
Conversely, if $\lambda_{\min}(K)\geq b$, then
\[
\lambda_{\min}(\widehat H)
\geq E_{\mathrm{base}}+\frac{b-2M}{L}
-\frac{g}{4L}.
\]
Accordingly, we set
\[
a'=E_{\mathrm{base}}+\frac{a-2M}{L}
+\frac{g}{4L},
\qquad
b'=E_{\mathrm{base}}+\frac{b-2M}{L}
-\frac{g}{4L}.
\]
These thresholds preserve the YES and NO cases, with promise gap
\[
b'-a'=\frac{b-a}{L}-\frac{g}{2L}
=\frac{g}{2L}.
\]

For a source Hamiltonian on $n$ work qubits, the constructed instance contains
\[
n_{\mathrm{phys}}=n+2L+2M
\]
qubits and
\[
m_{\mathrm{phys}}=2L^2+4ML+4M
\]
ordered interaction terms.

By \cref{lem:sih2-xy-occurrences}, we may assume that $g\geq2$.
For $M\geq1$, the choice in \cref{eq:sih2-parameters} therefore gives $L\leq48M^2$, and hence
\[
n_{\mathrm{phys}}=n+O(M^2),
\qquad
m_{\mathrm{phys}}=O(M^4).
\]
Since $M$ is polynomially bounded in the source size $n$, the constructed instance has polynomial size, and the rational thresholds $a'$ and $b'$ can be computed in polynomial time with polynomial-bit descriptions.
Moreover, the output promise gap satisfies
\[
b'-a'=\frac{g}{2L}\geq\frac{1}{L}\geq\frac{2}{n_{\mathrm{phys}}},
\]
where the last inequality follows from $n_{\mathrm{phys}}\geq2L$.
Thus, the reduction establishes QMA-hardness.

Membership in QMA follows from \cref{lem:sih2-containment}.
\end{proof}

\begin{cor}
\label{cor:sih2-rank-three-qcsp}
The problem $\mathrm{SIH}_2(\Pi)$ is QMA-complete for the fixed rank-three two-qubit projector
\[
\Pi=I-\Ket{\psi}\Bra{\psi},
\qquad
\Ket{\psi}
=\frac{\Ket{01}+i\Ket{10}}{\sqrt{2}}.
\]
\end{cor}

\begin{proof}
The interaction $h$ from \cref{eq:sih2-interaction} satisfies
\[
h=4\Pi-3I.
\]
For a simple directed graph $G=(V,\mathcal E)$ with $m=|\mathcal E|$, define
\[
H_h=\sum_{(u,v)\in\mathcal E}h_{u,v},
\qquad
H_\Pi=\sum_{(u,v)\in\mathcal E}\Pi_{u,v}.
\]
Then
\[
H_h=4H_\Pi-3mI.
\]
Consequently, an instance of $\mathrm{SIH}_2(h)$ with promise thresholds $a,b$ maps to an instance of $\mathrm{SIH}_2(\Pi)$ on the same interaction graph with promise thresholds
\[
a'=\frac{a+3m}{4},
\qquad
b'=\frac{b+3m}{4}.
\]
This preserves the YES and NO cases while dividing the promise gap by four.
QMA-hardness follows from \cref{thm:sih2-qma-complete}, and membership in QMA follows from \cref{lem:sih2-containment}.
\end{proof}

\begin{rem}
The corollary concerns the ground-energy problem, not the frustration-free satisfiability problem of quantum $2$-SAT.
\end{rem}

\section{Complexity Classification of a Two-Parameter Family}
\label{subsec:sih2-parameter-family}

We now classify the following two-parameter family of fixed interactions,
\begin{align}
\label{eq:sih2-parameter-family}
h^{\alpha,\beta}
=\alpha Z\otimes Z
+\beta(X\otimes Y-Y\otimes X),
\end{align}
where $\alpha,\beta\in\mathbb R$ are fixed, polynomial-time computable constants.

We obtain the following complete complexity classification.

\begin{thm}
\label{thm:sih2-parameter-family}
For the interaction $h^{\alpha,\beta}$ defined in \cref{eq:sih2-parameter-family}, the problem $\mathrm{SIH}_2(h^{\alpha,\beta})$ is:
\begin{enumerate}
    \item QMA-complete if $\alpha>0$ and $\beta\neq0$, or if $\alpha\leq0$ and $|\beta|>|\alpha|$;
    \item NP-complete if $\alpha>0$ and $\beta=0$;
    \item in P if $\alpha\leq0$ and $|\beta|\leq|\alpha|$.
\end{enumerate}
\end{thm}

The resulting complexity regions are illustrated in \cref{fig:sih2-parameter-regions}.

We first extend the construction of \cref{subsec:sih2-construction} to $\alpha>0$ and $\beta\neq0$, deriving the corresponding effective Hamiltonian, ground-energy error bound and polynomial parameters.
We then establish QMA-completeness for $\alpha\leq0$ and $|\beta|>|\alpha|$ using a separate construction.
We next establish the NP-complete and polynomial-time regions, completing the proof of \cref{thm:sih2-parameter-family}.

\subsection{QMA-Completeness in the Positive-Ising Region}
\label{subsec:sih2-positive-region}

Fix $\alpha>0$ and $\beta\neq0$.
We use the interaction graph constructed in \cref{subsec:sih2-construction} and illustrated in \cref{fig:sih2-balanced-mediator-graph}, replacing each occurrence of $h$ with $h^{\alpha,\beta}$.

The identity
\[
h^{\alpha,\beta}_{u,v}
+h^{\alpha,\beta}_{v,u}
=2\alpha Z_uZ_v
\]
shows that oppositely oriented edges still generate the required antiferromagnetic Ising penalties.

Consequently, the unperturbed Hamiltonian is scaled by $\alpha$ relative to the construction of \cref{subsec:sih2-construction}.
Since $\alpha>0$, its ground space and valid core sectors are unchanged, and the unperturbed spectral gap is now $4\alpha L$.

Let
\[
K=\sum_{e=1}^{M}K_{u_ev_e}
\]
be an XY occurrence Hamiltonian with promise thresholds $a<b$ and gap $g=b-a$.
As in the preceding construction, we may assume without loss of generality that $M\geq1$.

Fix one of the two valid core sectors.
The shifted unperturbed Hamiltonian and perturbation become
\[
H_0=4\alpha L
\sum_{c\in\mathcal C}
\Ket{1-b_c}\Bra{1-b_c}_c,
\qquad
V=\alpha V_{\mathrm{diag}}+\beta\sum_{c\in\mathcal C}T_c,
\]
where $V_{\mathrm{diag}}$, $T_c$, and the projectors $P,Q$ are defined as in the preceding construction.

As in the preceding construction, the balanced mediator pairs ensure that $V_{\mathrm{diag}}P=0$, while the exchange terms have vanishing matrix elements within the unperturbed ground space.
Thus, $PVP=0$, and only the exchange terms contribute at second order, giving
\begin{equation}
\label{eq:sih2-family-effective}
H_{\mathrm{eff}}^{(2)}
=
-\frac{\beta^2}{4\alpha L}
\sum_{c\in\mathcal C}PT_c^2P
=
\frac{\beta^2}{\alpha L}(K-2MI_P).
\end{equation}

To bound the perturbation relative to the unperturbed spectral gap, choose a fixed positive integer $t$ satisfying
\[
t\geq\max\left\{1,\frac{|\beta|}{\alpha}\right\}.
\]
Since $\alpha$ and $\beta$ are fixed, $t$ is independent of the input size.

Each active interaction has norm at most $\alpha+2|\beta|$, and therefore
\[
\|V\|
\leq4M(\alpha+2|\beta|)
\leq12\alpha tM.
\]
Since $H_{0,Q}\succeq4\alpha LI_Q$, defining
\begin{equation}
\label{eq:sih2-family-eta}
\eta_{\alpha,\beta}=\frac{3tM}{L}
\end{equation}
gives
\[
-\eta_{\alpha,\beta}H_{0,Q}
\preceq QVQ|_Q
\preceq\eta_{\alpha,\beta}H_{0,Q}.
\]

Assume $L\geq6tM$, so that $\eta_{\alpha,\beta}\leq1/2$.
Let $E$ denote the ground energy of the shifted Hamiltonian within the chosen valid core sector.
Since $PVP=0$ and $\lambda_{\min}(H_0)=0$, the variational principle and ground-energy stability inequality give
\[
E\leq0,
\qquad
|E|\leq\|V\|\leq12\alpha tM.
\]
Since $H_Q\succeq(1-\eta_{\alpha,\beta})H_{0,Q}\succ0$ and $E\leq0$, the identity $E=\lambda_{\min}(F(E))$ applies.

The Schur-complement and inverse comparison argument leading to \cref{eq:sih2-energy-error} applies with $\eta$ replaced by $\eta_{\alpha,\beta}$ and gives
\[
\|F(E)-H_{\mathrm{eff}}^{(2)}\|
\leq2\eta_{\alpha,\beta}
\|H_{\mathrm{eff}}^{(2)}\|.
\]
Using $\|K\|\leq2M$ and
\cref{eq:sih2-family-effective}, we obtain
\[
\|H_{\mathrm{eff}}^{(2)}\|
\leq\frac{4M\beta^2}{\alpha L}.
\]
Consequently, the ground-energy stability inequality yields
\begin{equation}
\label{eq:sih2-family-error}
\left|
E-\frac{\beta^2}{\alpha L}
\bigl(\lambda_{\min}(K)-2M\bigr)
\right|
\leq\frac{24tM^2\beta^2}{\alpha L^2}.
\end{equation}

\subsection{Polynomial Parameters and Promise Gap}
\label{subsec:sih2-positive-parameters}
The second-order effective Hamiltonian scales the source promise gap by $\beta^2/(\alpha L)$.
To preserve the promised cases, we require the approximation error to be at most $\beta^2g/(4\alpha L)$.

Choose
\begin{align}
\label{eq:sih2-family-parameters}
L=\left\lceil
\max\left\{
6tM,\frac{96tM^2}{g}
\right\}
\right\rceil.
\end{align}
By construction, $L\geq6tM$ and $L\geq96tM^2/g$.
The former ensures that the ground-energy error bound applies, while the latter gives
\[
\frac{24tM^2\beta^2}{\alpha L^2}
\leq\frac{\beta^2g}{4\alpha L}.
\]

In every incorrect core sector, the unperturbed energy is at least $4\alpha L$, while $\|V\|\leq12\alpha tM$.
Since
\[
4\alpha L-12\alpha tM
\geq12\alpha tM>0,
\]
and the ground energy in either valid core sector is at most zero, no incorrect core sector can contain a global ground state.
The two valid sectors remain spectrally equivalent under the mediator relabeling, so the ground-energy estimate applies to the full shifted Hamiltonian.

Let $\widehat H_{\alpha,\beta}$ denote the Hamiltonian defining the constructed SIH instance.
Restoring the energy shift $E_{\mathrm{base}}=-2\alpha L^2-4\alpha ML$, we obtain
\[
\left|
\lambda_{\min}(\widehat H_{\alpha,\beta})
-
\left[
E_{\mathrm{base}}
+\frac{\beta^2}{\alpha L}
\bigl(\lambda_{\min}(K)-2M\bigr)
\right]
\right|
\leq
\frac{\beta^2g}{4\alpha L}.
\]

Accordingly, we set
\[
\begin{aligned}
a'&=E_{\mathrm{base}}
+\frac{\beta^2}{\alpha L}
\left(a-2M+\frac g4\right),\\
b'&=E_{\mathrm{base}}
+\frac{\beta^2}{\alpha L}
\left(b-2M-\frac g4\right).
\end{aligned}
\]
These thresholds preserve the YES and NO cases, with promise gap
\[
b'-a'=\frac{\beta^2g}{2\alpha L}.
\]

The construction uses the same numbers of qubits and ordered interaction terms as in the fixed-interaction construction:
\[
n_{\mathrm{phys}}=n+2L+2M,
\qquad
m_{\mathrm{phys}}=2L^2+4ML+4M.
\]
By \cref{lem:sih2-xy-occurrences}, we may assume that $g\geq2$.
For $M\geq1$, the choice in \cref{eq:sih2-family-parameters} therefore gives $L\leq48tM^2$.
Since $t$ is fixed, we have $n_{\mathrm{phys}}=n+O(M^2)$ and $m_{\mathrm{phys}}=O(M^4)$, both polynomially bounded in the source size $n$.
Moreover, the unrounded promise gap satisfies
\[
b'-a'=\frac{\beta^2g}{2\alpha L}
\geq\frac{2\beta^2}{\alpha n_{\mathrm{phys}}},
\]
which is inverse-polynomially bounded below because $\alpha>0$ and $\beta\neq0$ are fixed constants.

To satisfy the rational input requirements of $\mathrm{SIH}_2$, we compute rational thresholds $\widetilde a,\widetilde b$ satisfying
\[
a'\leq\widetilde a
\leq a'+\frac{b'-a'}4,
\qquad
b'-\frac{b'-a'}4
\leq\widetilde b\leq b'.
\]
Since $\alpha$ and $\beta$ are polynomial-time computable constants and the promise gap is inverse-polynomially bounded below, such approximations can be computed in polynomial time.
This preserves the YES and NO cases, with promise gap
\[
\widetilde b-\widetilde a
\geq\frac{\beta^2g}{4\alpha L}
\geq\frac{\beta^2}{\alpha n_{\mathrm{phys}}},
\]
which is inverse-polynomially bounded below in $n_{\mathrm{phys}}$.
Thus, the reduction establishes QMA-hardness.
Membership in QMA follows from \cref{lem:sih2-containment}.

\subsection{QMA-Completeness in the Exchange-Dominated Region}
\label{subsec:sih2-exchange-dominated}

We now fix $\alpha\leq0$ and $|\beta|>|\alpha|$.
In this region, opposite edge orientations do not generate the antiferromagnetic Ising penalty used in the preceding construction.
Instead, we use a collective-spin core and encode each source qubit in the ground space of a three-qubit path.
The construction includes the purely antisymmetric interaction $\alpha=0$.

After establishing the encoding and identifying the relevant core sectors, the spectral analysis proceeds through three projections.
First, a perturbative projection onto the fast center-spin ground state produces an effective work Hamiltonian and a positive penalty for nonzero core magnetization.
Second, we absorb the charge-dependent approximation error into this penalty and reduce to the zero-core-magnetization compression.
Finally, projecting onto the ground doublets of the work paths recovers a known QMA-complete interaction.
All three projections are used only in the spectral analysis; the physical instance has no externally imposed restrictions on its state space.

Define
\[
 b_\beta=|\beta|,\qquad
 r=\frac{|\alpha|}{b_\beta}\in[0,1),\qquad
 \kappa=1-r^2>0.
\]
Reversing all directed edges changes the sign of $\beta$, so we may assume $\beta>0$.
For each qubit, write $s_i^\pm=(X_i\pm iY_i)/2$ and $z_i=Z_i/2$, and define
\[
 T_{ij}=s_i^+s_j^-+s_i^-s_j^+
       =\frac{X_iX_j+Y_iY_j}{2}.
\]
On a bipartite graph, conjugating by a quarter-turn about the $Z$ axis on one bipartition and dividing by $2b_\beta$ maps the two possible orientations of an edge to
\begin{equation}
 \label{eq:exchange-normalized-edge}
 \pm T_{ij}-2r z_i z_j.
\end{equation}
We therefore specify the interaction graph by assigning a hopping sign to each occupied unordered pair.
Each pair corresponds to one directed occurrence of $h^{\alpha,\beta}$, while the longitudinal term is independent of the orientation.
The conjugation and normalization are used only to analyze the spectrum.

Throughout this subsection, $O_r(\cdot)$ denotes bounds whose constants may depend on the fixed parameter $r$, but are independent of the instance and all construction parameters.

\paragraph{Three-qubit encoding and source problem.}
The three-qubit encoding is closely related to the three-site ground-space projection used in real-space renormalization of XXZ spin chains~\cite{Langari1998,KargarianJafariLangari2008}.
We derive the relevant compression formulas below in our hopping-sign convention.
Consider the normalized Hamiltonian on a three-qubit path with negative hopping signs,
\[
 H_3=-T_{12}-T_{23}-\frac r2(Z_1Z_2+Z_2Z_3).
\]
Its fully polarized states have energy $-r$.
In the ordered one-excitation basis $\Ket{100},\Ket{010},\Ket{001}$, its restriction is
\[
 \begin{pmatrix}
 0&-1&0\\
 -1&r&-1\\
 0&-1&0
 \end{pmatrix}.
\]
This matrix has eigenvalues $-e,0,r+e$, where
\[
 e=\frac{\sqrt{r^2+8}-r}{2},\qquad e^2+re=2.
\]
By global spin flip, the two-excitation sector has the same spectrum.
Since $e>1$ for $r<1$, the ground space is a doublet separated from the rest of the spectrum by a gap $g_3=e-r>0$.
Define the encoding isometry $\mathcal J_3$ by
\[
 \mathcal J_3\Ket{0}=
 \frac{\Ket{100}+e\Ket{010}+\Ket{001}}{\sqrt{2+e^2}},
 \qquad
 \mathcal J_3\Ket{1}=X^{\otimes3}\mathcal J_3\Ket{0}.
\]
A direct calculation gives the endpoint Pauli compressions
\begin{equation}
 \label{eq:exchange-path-compression}
 \begin{aligned}
 \mathcal J_3^\dagger X_1\mathcal J_3&=tX,&
 \mathcal J_3^\dagger Y_1\mathcal J_3&=tY,&
 \mathcal J_3^\dagger Z_1\mathcal J_3&=z_*Z,\\
 t&=\frac{2e}{2+e^2},&&&
 z_*&=\frac{e^2}{2+e^2}.
 \end{aligned}
\end{equation}
The two codewords have total $Z/2$ magnetizations $1/2$ and $-1/2$, respectively.

We reduce from the positive-weight Hamiltonian problem for the interaction
\[
 K^\rho_{ij}=X_iX_j+Y_iY_j-\rho Z_iZ_j,
 \qquad
 \rho=2r^2\left(\frac{z_*}{t}\right)^2
      =\frac{(re)^2}{2}.
\]
Since $re=2-e^2<1$, we have $0\leq\rho<1/2$.
The positive-weight classification of Piddock and Montanaro~\cite{Piddock2015} establishes QMA-completeness for $K^\rho$, because the three pairwise sums of its Pauli coefficients are strictly positive.

As in \cref{lem:sih2-xy-occurrences}, we convert a weighted instance into a polynomial-length occurrence Hamiltonian
\begin{equation}
 \label{eq:exchange-source}
 K_{\mathrm{enc}}=\sum_{e'=1}^{M}K^\rho_{u_{e'}v_{e'}}.
\end{equation}
For a weighted instance with $m$ terms, weights $w_j$, thresholds $a<b$ and gap $g_0=b-a$, take $T_0=\max\{1,\lceil6m/g_0\rceil\}$ and multiplicities $\operatorname{round}(T_0w_j)$.
Since $\|K^\rho_{ij}\|\leq3$, the rescaled rounding error is at most $3m/2$.
The new thresholds $a_0=T_0a+3m/2$ and $b_0=T_0b-3m/2$ preserve the YES and NO cases and have gap $g=b_0-a_0\geq3m$.
We may handle instances with $M=0$ directly, and similarly handle thresholds strictly outside $[-3M,3M]$, using $\|K_{\mathrm{enc}}\|\leq3M$.
Thus, after discarding isolated source vertices, we may assume
\[
 M\geq1,\qquad n\leq2M,\qquad 1\leq g\leq6M,
\]
where $n$ is the number of remaining source vertices.

\paragraph{Interaction graph.}
The simulator consists of a complete bipartite core with $2s$ center qubits and $2\ell$ leaf qubits, all core hopping signs negative, and $n$ disjoint three-qubit paths encoding the source qubits.
The positive integers $s$ and $\ell$ will be chosen below, and we write $L=\ell+1/2$ and $n_W=3n$.
Place the center register and the middle qubit of each path on one bipartition, and the leaf register and the two endpoints of each path on the other.

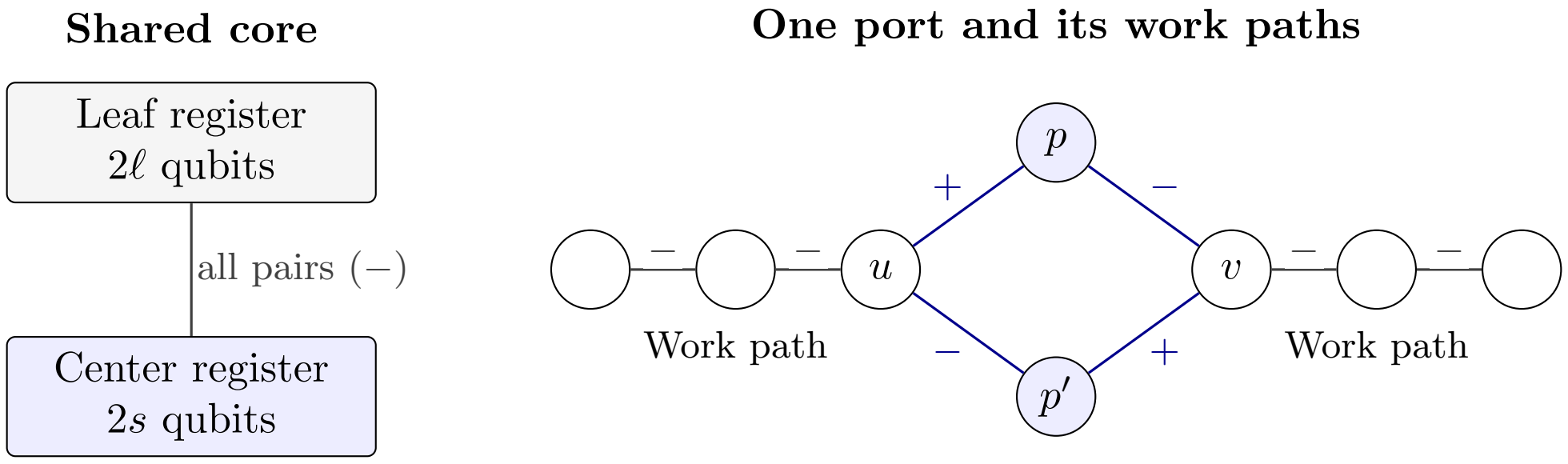
\begin{figure}[htbp]
\centering
\begin{tikzpicture}[
    font=\small,
    register/.style={draw, rounded corners=2pt, minimum width=3.05cm, minimum height=.95cm, align=center},
    qubit/.style={circle, draw, minimum size=6.5mm, inner sep=1.5pt},
    centerqubit/.style={qubit, fill=blue!7},
    bond/.style={semithick, black!75},
    port/.style={semithick, darkblue},
    sign/.style={fill=white, inner sep=1pt, font=\footnotesize}
]
\node[font=\small\bfseries] at (-5.25,2.0) {Shared core};
\node[register,fill=black!4] (leaf) at (-5.25,1.05) {Leaf register\\$2\ell$ qubits};
\node[register,fill=blue!7] (center) at (-5.25,-1.05) {Center register\\$2s$ qubits};
\draw[bond] (leaf) -- node[right,sign] {all pairs ($-$)} (center);
\node[font=\small\bfseries] at (1.9,2.0) {One port and its work paths};
\node[centerqubit] (p) at (1.9,1.05) {$p$};
\node[centerqubit] (pp) at (1.9,-1.05) {$p'$};
\node[qubit] (u) at (.45,0) {$u$};
\node[qubit] (v) at (3.35,0) {$v$};
\node[qubit] (um) at (-.75,0) {};
\node[qubit] (uo) at (-1.95,0) {};
\node[qubit] (vm) at (4.55,0) {};
\node[qubit] (vo) at (5.75,0) {};
\draw[port] (p) -- node[sign,above left] {$+$} (u);
\draw[port] (p) -- node[sign,above right] {$-$} (v);
\draw[port] (pp) -- node[sign,below left] {$-$} (u);
\draw[port] (pp) -- node[sign,below right] {$+$} (v);
\draw[bond] (u) -- node[sign,above] {$-$} (um);
\draw[bond] (um) -- node[sign,above] {$-$} (uo);
\draw[bond] (v) -- node[sign,above] {$-$} (vm);
\draw[bond] (vm) -- node[sign,above] {$-$} (vo);
\node[font=\footnotesize] at (-.75,-.65) {Work path};
\node[font=\footnotesize] at (4.55,-.65) {Work path};
\end{tikzpicture}
\caption{The exchange-dominated construction in the normalized hopping-sign representation of \cref{eq:exchange-normalized-edge}. Left: every center qubit is connected to every leaf qubit with negative hopping sign. Right: one port $e'$, using center qubits $p=p_{e'}$, $p'=p'_{e'}$ from the shared core and endpoints $u=u_{e'}$, $v=v_{e'}$ of two three-qubit work paths. The signs label only the hopping terms; every edge also carries the same longitudinal term. Distinct ports use disjoint center pairs, while work paths may participate in multiple ports.}
\label{fig:sih2-exchange-graph}
\end{figure}

Let $\mathbf S$ and $\mathbf J$ be the collective spins of the center and leaf registers, respectively, with $S_z=\sum_{i\in C}z_i$, $S^\pm=\sum_{i\in C}s_i^\pm$, and analogous definitions for the leaf register.
The core Hamiltonian is
\[
 H_C=-(S^+J^-+S^-J^+)-2rS_zJ_z.
\]
Complete bipartite collective-spin Hamiltonians have also been used in hardness constructions through the Lieb--Mattis model~\cite{Cubitt2013}.
Here the anisotropic interaction and unequal register sizes are used to generate effective interactions and excitation penalties using only unit-weight edges, in the spirit of strong-from-weak gadgets~\cite{Cao2014}.
For each occurrence $e'$ in \cref{eq:exchange-source}, choose a distinct pair of center qubits $p_{e'},p'_{e'}$ and connect each of them to the first qubit of each of the corresponding work paths.
We henceforth use $u_{e'},v_{e'}$ to denote these physical endpoints.
The core and the four-edge connection for one occurrence (a port) are illustrated in \cref{fig:sih2-exchange-graph}.
Choose the four hopping signs so that the resulting perturbation is
\begin{equation}
 \label{eq:exchange-port-hamiltonian}
 \begin{aligned}
 V&=\sum_{e'=1}^M
       (D_{e'}^+A_{e'}^-+D_{e'}^-A_{e'}^+)
       -2r\sum_{e'=1}^M(z_{p_{e'}}+z_{p'_{e'}})B_{e'},\\
 D_{e'}^\pm&=s_{p_{e'}}^\pm-s_{p'_{e'}}^\pm,\qquad
 A_{e'}^\pm=s_{u_{e'}}^\pm-s_{v_{e'}}^\pm,\qquad
 B_{e'}=z_{u_{e'}}+z_{v_{e'}}.
 \end{aligned}
\end{equation}
In particular, $\|V\|\leq6M$.
The disjoint center pairs require $s\geq M$.

Define the shifted work Hamiltonian
\[
 H_W=\sum_{v=1}^n(H_{3,v}+eI).
\]
It is positive semidefinite, its ground space is the product of the path doublets, its spectral gap is $g_3$, and $\|H_W\|<4n\leq8M$.
We analyze the normalized, shifted Hamiltonian $H=H_C+V+H_W$.
We will restore the scalar shift $ne$ and the normalization $2b_\beta$ at the end.

In the analysis below, assume
\begin{equation}
 \label{eq:exchange-size-s}
 s\geq\max\{2,6M,24M/\kappa\},
 \qquad L\geq C_r' s^2,
\end{equation}
for a sufficiently large constant $C_r'$.
In particular, $n_W\leq s$.

\paragraph{Core sectors and charge cutoff.}
Since the perturbation acts trivially on the leaf register, the leaf-spin length is conserved.
In a core spin-$s'$, spin-$\ell'$ irrep, we write
\[
 H_C=-2r\mathbf S\cdot\mathbf J
      -(1-r)(S^+J^-+S^-J^+).
\]
By angular-momentum addition, the isotropic contribution $-2\mathbf S\cdot\mathbf J$ is bounded below by $-2s'\ell'$.
Define the transverse operator
\[
H_{\mathrm{tr}}=-(S^+J^-+S^-J^+).
\]
In a core charge sector $q=S_z+J_z$, its off-diagonal entries in the center magnetic basis are
\begin{equation}
 \label{eq:exchange-core-tridiagonal}
 -\sqrt{(s'-m)(s'+m+1)}
  \sqrt{(\ell'+1/2)^2-(q-m-1/2)^2}.
\end{equation}
The magnetic basis is restricted to $|m|\leq s'$ and $|q-m|\leq\ell'$.
For any normalized vector $\psi$, let $|\psi|$ denote the vector of componentwise absolute values, padded by zeros outside the restricted magnetic basis.
Since the magnitudes of the off-diagonal entries are bounded by the corresponding entries of $2(\ell'+1/2)S_x$, we obtain
\[
\begin{aligned}
 \langle\psi,H_{\mathrm{tr}}\psi\rangle
 &\geq -2(\ell'+1/2)\langle|\psi|,S_x|\psi|\rangle\\
 &\geq -2s'(\ell'+1/2).
\end{aligned}
\]
Combining the two bounds yields
\begin{equation}
 \label{eq:exchange-reduced-spin}
 H_C\succeq[-2s'(\ell'+1/2)+rs']I.
\end{equation}
The right-hand side is minimized over $s'\leq s$ at $s'=s$.
Consequently, a sector with reduced leaf spin $\ell'\leq\ell-1$ has energy at least $-2sL+rs+2s-6M$ after including $V$ and $H_W$.

The total magnetization $Q=S_z+J_z+W_z$, where $W_z$ denotes the total work magnetization, is also conserved.
We define the charge cutoff
\begin{equation}
 \label{eq:exchange-sector-parameters}
 Q_0=2s+c_r\sqrt L,
 \qquad c_r=\frac{2}{\sqrt{1-r}}.
\end{equation}
In a sector of maximal leaf spin, put $d_q=(|q|-s-1)_+$, where $(x)_+=\max\{x,0\}$.
For every nonempty core charge block, $d_q\leq L$, and the leaf-spin factors in \cref{eq:exchange-core-tridiagonal} are at most $\sqrt{L^2-d_q^2}$.
The same comparison therefore bounds the transverse contribution below by
\[
 -2s\sqrt{L^2-d_q^2}\geq-2sL+\frac{s d_q^2}{L}.
\]
Interpolating with the isotropic bound gives
\[
 H_C\succeq
 \left[-2sL+rs+(1-r)\frac{s d_q^2}{L}\right]I.
\]
Since $|W_z|\leq n_W/2\leq s/2$, a sector with $|Q|>Q_0$ has $d_q\geq c_r\sqrt L$.
Its energy is therefore at least $-2sL+rs+4s-6M$.
By \cref{eq:exchange-size-s}, both the reduced leaf-spin sectors and the large-charge sectors have energy strictly above $-2sL+rs+1$.
We will exhibit a trial energy below this value, so it suffices to analyze the maximal leaf-spin sectors with $|Q|\leq Q_0$.

\paragraph{Fast center-spin projection.}
Fix a sector of maximal leaf spin and total magnetization $Q$ with $|Q|\leq Q_0$.
A center/work basis state determines the leaf magnetic number through $J_z=Q-W_z-S_z$.
Writing $q=Q-W_z$ as an operator on the work register, this identifies the sector with the center/work Hilbert space, restricted to $|q-S_z|\leq\ell$.
In fact, this restriction is vacuous for our charge window when $L\geq C_r's^2$ with $C_r'$ sufficiently large.
Indeed, $|q-S_z|\leq Q_0+n_W/2+s=O_r(s+\sqrt L)$.
The operators $V$ and $H_W$ retain their matrices in this representation because they conserve $S_z+W_z$ and $W_z$, respectively.
The operator $q$ has integer eigenvalues, since the core contains an even number of qubits.

Put
\[
 K_Q=|Q|+n_W/2,\qquad R_Q=1+s+K_Q.
\]
In particular, $\|q\|\leq K_Q$ and $L\geq C sR_Q$ for any fixed constant $C$ by choosing $C_r'$ sufficiently large.
Expanding the leaf-spin factor in \cref{eq:exchange-core-tridiagonal}, we write
\[
 H_Q=H_f+U+F+R,
 \qquad H_f=-2LS_x,\qquad
 U=2rS_z^2-2rqS_z+V+H_W.
\]
For a center spin flip from $m$ to $m+1$, the corresponding hopping coefficient is
\[
 -\sqrt{L^2-(q-m-1/2)^2},
\]
and its quadratic approximation is $-L+(q-m-1/2)^2/(2L)$.
The operator $F$ collects the quadratic corrections to the leading coefficient $-L$, and $R$ collects the Taylor remainders.
The decreasing matrix elements are the adjoints of the increasing ones.
Each computational-basis row contains at most $2s$ center flips.
Using the scalar bound $0\leq1-y/2-\sqrt{1-y}\leq y^2/2$ for $0\leq y\leq1$, together with $\|V\|\leq6M$ and $\|H_W\|\leq8M$, gives
\begin{equation}
 \label{eq:exchange-fast-norms}
 \|U\|=O(sR_Q),\qquad
 \|F\|=O\left(\frac{sR_Q^2}{L}\right),\qquad
 \|R\|=O\left(\frac{sR_Q^4}{L^3}\right).
\end{equation}

Let $\Ket{x}=\Ket{+}^{\otimes2s}$, $P=\Ket{x}\Bra{x}\otimes I$, and $P^\perp=I-P$.
The ground energy of $H_f$ is $-2sL$ and the complementary gap is $2L$.
Define
\[
 w=\|U+F+R\|,\qquad u=\|P^\perp UP\|,
 \qquad f=\|F+R\|.
\]
By \cref{eq:exchange-fast-norms}, $w=O(sR_Q)$ and $f=O(sR_Q^2/L)$.
Since $R_Q=O_r(s+\sqrt L)$, we have $w\leq L/4$ by increasing $C_r'$ in \cref{eq:exchange-size-s} if necessary.
Let $E_Q=\lambda_{\min}(H_Q)$ and define
\[
D_0=P^\perp(H_f+2sLI)P^\perp,
\qquad
D_E=P^\perp(H_Q-E_QI)P^\perp
\]
on the range of $P^\perp$.
The ground-energy stability inequality gives $|E_Q+2sL|\leq w$, so
$\|D_E-D_0\|\leq 2w$ and
\[
D_E\succeq(2L-2w)I_{P^\perp}\succeq LI_{P^\perp}.
\]
Since $D_0\succeq 2LI_{P^\perp}$, the resolvent identity yields
\[
\|D_E^{-1}-D_0^{-1}\|
\leq \|D_E^{-1}\|\|D_E-D_0\|\|D_0^{-1}\|
\leq \frac{w}{L^2}.
\]

The Schur-complement identity of \cref{subsec:operator-inequalities} therefore approximates the sector ground energy by the minimum eigenvalue on the range of $P$ of
\begin{equation}
 \label{eq:exchange-fast-effective-raw}
 -2sLP+P(U+F)P
 -PU P^\perp[P^\perp(H_f+2sLI)P^\perp]^{-1}
 P^\perp UP,
\end{equation}
with an error bounded by
\[
 O\left(\frac{u^2w}{L^2}+\frac{2uf+f^2}{L}+\|R\|\right).
\]
The three terms bound the resolvent replacement, the replacement of the off-diagonal blocks by those of $U$, and the omitted diagonal remainder, respectively.

To estimate $u$ and evaluate the effective operator, we use the center $X$ basis.
The ground-to-excited matrix of $U$ has only one- and two-flip components.
The one-flip amplitude is $-rq$ at each center, with additional bounded work operators on the $2M$ used centers.
The two-flip components come only from $2rS_z^2$ and have amplitude $r$ for each distinct pair of centers.
Since different center excitations are orthogonal, the squared norm of $P^\perp UP$ is bounded by the sum of the squared norms of these amplitudes.
Thus
\[
 u^2=O(sK_Q^2+s^2).
\]
Using $2uR_Q\leq u^2+R_Q^2$ and $L\geq C sR_Q$, the error bound above is $O(sR_Q(u^2+R_Q^2)/L^2)$.
Substituting $R_Q=1+s+K_Q$ yields the sector-energy error bound
\begin{equation}
 \label{eq:exchange-fast-error}
 \varepsilon_Q=C\frac{s^4+s^3K_Q^2+s^2K_Q^3}{L^2},
\end{equation}
where $C>0$ is a sufficiently large constant independent of the construction parameters.

\paragraph{Effective Hamiltonian.}
The first-order contribution of $U$ is $rsI+H_W$, since $\langle S_z\rangle_x=0$, $\langle S_z^2\rangle_x=s/2$, and the port contributions have zero expectation on the center state $\Ket{x}$.
In the symmetric center magnetic basis, the coefficients of $\Ket{x}$ satisfy $x_m=2^{-s}\sqrt{\binom{2s}{s+m}}$.
For $-s\leq m\leq s-1$, the upward-bond weights in the expectation of $F$ satisfy
\[
 \sqrt{(s-m)(s+m+1)}\,x_m x_{m+1}
 =(s-m)x_m^2
 =s\,2^{-(2s-1)}\binom{2s-1}{s+m}.
\]
Thus the weights sum to $s$, and after normalization, $s+m$ is distributed as $\operatorname{Bin}(2s-1,1/2)$.
It follows that $m+1/2$ has mean zero and variance $(2s-1)/4$.
Writing $C_s=s(2s-1)/4$, we obtain
\[
 PFP=\frac{sq^2+C_s I}{L}
\]
on the range of $P$.

The two-flip amplitudes of $U$ have denominator $4L$ and contribute $-r^2C_s/L$ in second order.
The one-flip amplitudes have denominator $2L$.
At an unused center the amplitude is $-rq$; at the two centers of port $e'$ the amplitudes are
\[
 -r(q+B_{e'})\pm\frac{A_{e'}^- - A_{e'}^+}{2}.
\]
Writing these amplitudes as $G_\pm=-r(q+B_{e'})\pm C_{e'}$, with
$C_{e'}=(A_{e'}^- - A_{e'}^+)/2$, their adjoint products satisfy
\[
G_+^\dagger G_++G_-^\dagger G_-
=2r^2(q+B_{e'})^2+\frac12(Y_{u_{e'}}-Y_{v_{e'}})^2.
\]
Thus the opposite transverse signs cancel all mixed longitudinal-transverse terms, even though the work operators need not commute.
Distinct ports have disjoint center-flip support, even if they share work qubits.
Summing these contributions, \cref{eq:exchange-fast-effective-raw} becomes, after identifying the range of $P$ with the work space,
\begin{equation}
 \label{eq:exchange-fast-effective}
 A_Q=C_* I+H_W+\frac{D_Q}{L},
 \qquad C_*=-2sL+rs+\frac{\kappa C_s}{L},
\end{equation}
where
\begin{equation}
 \label{eq:exchange-DQ}
 \begin{aligned}
 D_Q&=\kappa s q^2-2r^2q\sum_{e'=1}^M B_{e'}+F_W,\\
 F_W&=-r^2\sum_{e'=1}^M B_{e'}^2
      -\frac14\sum_{e'=1}^M(Y_{u_{e'}}-Y_{v_{e'}})^2.
 \end{aligned}
\end{equation}
In particular, $\|F_W\|\leq2M$.
The sector ground energy $E_Q$ satisfies
\[
 |E_Q-\lambda_{\min}(A_Q)|\leq\varepsilon_Q.
\]

\paragraph{Charge projection.}
We now absorb the charge dependence of the approximation error into the positive term $\kappa s q^2/L$.
On every work-charge eigenspace,
\[
 K_Q\leq |q|+n_W\leq |q|+6M.
\]
Moreover, for $|Q|\leq Q_0$ we have $|q|=O_r(\sqrt L)$.
It follows from \cref{eq:exchange-fast-error}, using $M\leq s$, that
\[
 \varepsilon_Q I\preceq
 \varepsilon_0 I+C_1(r)
 \frac{s^3+s^2\sqrt L}{L^2}q^2,
 \qquad
 \varepsilon_0=C'\frac{s^4+s^3M^2}{L^2},
\]
for sufficiently large constants $C'>0$ and $C_1(r)>0$.
Indeed, substituting $K_Q\leq |q|+6M$ into the quadratic and cubic terms bounds the charge-independent terms by $O(s^3M^2)$, and the remaining terms by $O_r((s^3+s^2\sqrt L)q^2)$.
Since $L\geq C_r's^2$, the coefficient of $q^2$ can be made at most $\kappa s/(2L)$.
Combining this operator inequality with the sector-energy estimate gives
\[
 \lambda_{\min}(A_Q^-)-\varepsilon_0
 \leq E_Q\leq
 \lambda_{\min}(A_Q^+)+\varepsilon_0,
 \qquad
 A_Q^\pm=A_Q\pm\frac{\kappa s}{2L}q^2.
\]

Choose a product of path codewords of definite work magnetization and take $Q$ equal to that magnetization.
This gives a trial state for $A_Q^+$ with $q=0$ and $H_W=0$, so the ground energy of $H$ is at most
\begin{equation}
 \label{eq:exchange-low-trial}
 C_*+\frac{2M}{L}+\varepsilon_0.
\end{equation}
For the parameter choice $L\geq D_r s^4$, with sufficiently large constant $D_r$, this is strictly less than $-2sL+rs+1$.
The coarse bounds in the core-sector analysis therefore exclude all reduced leaf-spin sectors and sectors with $|Q|>Q_0$.

Consider the direct sums of $A_Q^-$ and $A_Q^+$ over the remaining charges.
Their common compression to the $q=0$ subspace is denoted by $A_0$.
Since $Q_0\geq n_W/2$, every work-magnetization sector occurs exactly once in this subspace, which we may therefore identify with the entire work Hilbert space.

For $q\neq0$, the integer spectrum of $q$, the commutation of $q$ with each $B_{e'}$, and $\kappa s\geq24M$ imply
\[
 \frac{\kappa s}{2}q^2-2r^2q\sum_{e'=1}^M B_{e'}+F_W
 \succeq\left(\frac{\kappa s}{2}-4M\right)I.
\]
The complementary diagonal block of the lower operator thus has minimum eigenvalue at least $C_*+(\kappa s/2-4M)/L$, because $H_W\succeq0$.
The desired diagonal block has minimum eigenvalue at most $C_*+2M/L$, by the same path-code trial state.
The difference between these two minima is at least $\kappa s/(4L)$.
Only $F_W/L$ connects the two subspaces, and its off-diagonal block has norm at most $2M/L$.

For a Hermitian block operator whose two diagonal-block minima are $a$ and at least $a+\Delta$, respectively, with off-diagonal norm at most $u$ and $\Delta>0$, the variational principle and completing the square give a ground energy in $[a-u^2/\Delta,a]$.
Applying this inequality to the lower operator, and using the common compression as a trial subspace for the upper operator, yields
\begin{equation}
 \label{eq:exchange-charge-error}
 \left|\lambda_{\min}(H)-\lambda_{\min}(A_0)\right|
 \leq\varepsilon_0+\frac{16M^2}{\kappa sL}.
\end{equation}
Thus the charge-dependent approximation error merely reduces the charge penalty, rather than requiring a separate analysis of intermediate charges.

Within each fixed work-magnetization sector, the compression of $Y_uY_v$ is $T_{uv}$, since its terms changing magnetization by two are removed.
Using also $B_{e'}^2=(I+Z_{u_{e'}}Z_{v_{e'}})/2$, we obtain
\begin{equation}
 \label{eq:exchange-endpoint-effective}
 A_0=\left(C_*-\frac{(1+r^2)M}{2L}\right)I
     +H_W+\frac{K_{\mathrm{end}}}{4L},
\end{equation}
where
\[
 K_{\mathrm{end}}=\sum_{e'=1}^M
 (X_{u_{e'}}X_{v_{e'}}+Y_{u_{e'}}Y_{v_{e'}}
       -2r^2Z_{u_{e'}}Z_{v_{e'}}).
\]
All work magnetizations remain available for minimization.

\paragraph{Work-code projection and promise gap.}
The ground space of $H_W$ is the product of the path doublets, with spectral gap $g_3>0$.
Since $\|K_{\mathrm{end}}\|/(4L)\leq M/L$, the same block inequality gives a final code-projection error at most $(M/L)^2/(g_3-2M/L)=O_r(M^2/L^2)$ for $L\geq4M/g_3$.
By \cref{eq:exchange-path-compression},
\[
 (\mathcal J_3^{\otimes n})^\dagger K_{\mathrm{end}}
 \mathcal J_3^{\otimes n}=t^2K_{\mathrm{enc}}.
\]
Let $\widehat H_{\alpha,\beta}$ denote the physical SIH Hamiltonian of the constructed graph.
Restoring the shift $ne$ and the normalization $2b_\beta$, the ground-energy approximation is
\begin{equation}
 \label{eq:exchange-final-estimate}
 \left|\frac{\lambda_{\min}(\widehat H_{\alpha,\beta})}
 {2b_\beta}
 -\left(A+\frac{t^2}{4L}\lambda_{\min}(K_{\mathrm{enc}})\right)
 \right|
 \leq
 O_r\left(\frac{s^4+s^3M^2}{L^2}+\frac{M^2}{sL}\right),
\end{equation}
where
\[
 A=C_*-ne-\frac{(1+r^2)M}{2L}.
\]

We choose
\[
 s=\left\lceil C_r\frac{M^2}{g}\right\rceil,
 \qquad
 L=\left\lceil D_rs^4\right\rceil+\frac12,
\]
where $C_r,D_r>0$ are sufficiently large constants depending only on the fixed interaction.
Since $1\leq g\leq6M$, choosing $C_r$ first and then $D_r$ sufficiently large ensures \cref{eq:exchange-size-s}, the trial-energy comparison, and $L\geq4M/g_3$.
Moreover,
\[
 \frac{M^2}{sL}\leq\frac{g}{C_rL},
 \qquad
 \frac{s^4+s^3M^2}{L^2}
 \leq\left(1+\frac1{C_r}\right)\frac{g}{D_rL}.
\]
Thus the error in \cref{eq:exchange-final-estimate} can be made at most $\eta=t^2g/(32L)$.
The choices can be made using fixed rational bounds on the computable interaction parameters.

Define $f(x)=A+t^2x/(4L)$ and intermediate promise thresholds
\[
 a'=2b_\beta[f(a_0)+\eta],\qquad
 b'=2b_\beta[f(b_0)-\eta].
\]
They preserve the YES and NO cases by \cref{eq:exchange-final-estimate}.
Rounding $a'$ upward and $b'$ downward to rational thresholds $\widetilde a,\widetilde b$ with errors at most $2b_\beta\eta$ each preserves the promise.
The constructed graph has
\[
n_{\mathrm{phys}}=2s+2\ell+3n,
\qquad
m_{\mathrm{phys}}=4s\ell+4M+2n
\]
vertices and occupied unordered pairs, respectively.
Since $g\geq1$ and $n_{\mathrm{phys}}\geq2L$, the rounded promise gap satisfies
\[
\widetilde b-\widetilde a
\geq\frac{2b_\beta t^2g}{8L}
\geq\frac{b_\beta t^2}{2n_{\mathrm{phys}}}.
\]
The offsets and scales are polynomial-time computable, and the construction size and inverse output promise gap are polynomially bounded in the original source instance size.
Each occupied pair receives exactly one orientation, and distinct source occurrences use distinct center pairs.
The reduction therefore produces a simple directed graph with unit coupling strengths, without auxiliary fields, externally imposed pins or restrictions on total magnetization.
Membership in QMA follows from \cref{lem:sih2-containment}.
This establishes QMA-completeness of $\mathrm{SIH}_2(h^{\alpha,\beta})$ for $\alpha\leq0$ and $|\beta|>|\alpha|$.

\subsection{The Classical and Polynomial-Time Regions}
\label{subsec:sih2-classical-regions}

\begin{proof}[Proof of \cref{thm:sih2-parameter-family}]
The preceding three subsections establish QMA-completeness for all parameters in item (1) of \cref{thm:sih2-parameter-family}.
It remains to establish the NP-complete and polynomial-time regions.

Suppose $\alpha>0$ and $\beta=0$.
The interaction reduces to $\alpha Z\otimes Z$, and the Hamiltonian is diagonal in the computational basis.
We reduce from MaxCut on simple unweighted graphs, which is NP-complete~\cite{GareyJohnsonStockmeyer1976}.
Given a graph $G$ with $m$ edges and an integer threshold $k$, we construct an SIH instance by assigning an arbitrary orientation to each edge.
For a computational-basis assignment $x$, each edge crossing the corresponding cut contributes $-\alpha$ to the energy, while each remaining edge contributes $\alpha$.
The ground energy of the resulting Hamiltonian is therefore
\[
\lambda_{\min}(H)
=\alpha\bigl(m-2\operatorname{MaxCut}(G)\bigr),
\]
where $\operatorname{MaxCut}(G)$ denotes the maximum number of edges crossing a cut of $G$.

If $\operatorname{MaxCut}(G)\geq k$, then
\[
\lambda_{\min}(H)\leq\alpha(m-2k).
\]
Otherwise, $\operatorname{MaxCut}(G)\leq k-1$, giving
\[
\lambda_{\min}(H)\geq\alpha(m-2k+2).
\]
We therefore choose the intermediate promise thresholds
\[
a'=\alpha(m-2k),
\qquad
b'=\alpha(m-2k+2).
\]
Their difference is $2\alpha>0$.
Rational approximations preserving the YES and NO cases and at least half of the promise gap can be computed in polynomial time, as in the preceding construction.
This establishes NP-hardness.
For membership in NP, a computational-basis assignment serves as a classical witness.
Given promise thresholds $a<b$, the verifier computes the energy of the assignment to additive error at most $(b-a)/4$ and accepts if the resulting estimate is at most $(a+b)/2$.
Since $\alpha$ is polynomial-time computable and the promise gap is inverse-polynomial, this verification takes polynomial time.

Finally, suppose $\alpha\leq0$ and $|\beta|\leq|\alpha|$.
The eigenvalues of the local interaction are
\[
\alpha,\quad\alpha,\quad
-\alpha+2\beta,\quad-\alpha-2\beta.
\]
Since $-\alpha-2|\beta|\geq\alpha$, the minimum eigenvalue is $\alpha$, attained by both $\Ket{00}$ and $\Ket{11}$.
For any instance with $m$ interactions, the fully polarized product state $\Ket{0}^{\otimes n}$ therefore minimizes every term simultaneously, giving
\[
\lambda_{\min}(H)=\alpha m.
\]
Since $\alpha$ is polynomial-time computable, the ground energy can be approximated to the required precision in polynomial time, placing the problem in P.

\end{proof}

\section{Complexity of Size-Dependent Interactions}
\label{sec:sih2-size-dependent}

Having established the complexity classification of the fixed interaction family, we now investigate two paths approaching its limiting interactions: the classical Ising limit in the positive-Ising region and the frustration-free limit in the ferromagnetic region.
The corresponding limiting problems are NP-complete and in P, respectively.
Our objective is to understand how the complexity depends on the rate of approach to these limits and on the promised energy resolution.

Throughout this section, we consider Hamiltonians on $N$ qubits with $m>0$ directed interactions.
For both interaction families studied below, the local interaction norm remains bounded independently of $N$, and the fully polarized states have energy of magnitude $\Theta(m)$.
Since the Hamiltonians are traceless, their spectral width satisfies
\[
W(H^{(N)})=\Theta(m)
\]
uniformly over all permitted interaction graphs.

We therefore study the DSIH problem under the normalized promise
\[
\frac{g}{m}\geq\gamma(N),
\]
where $g=b-a$ and $\gamma(N)>0$ is a fixed function bounded below by an inverse polynomial.
Smaller values of $\gamma(N)$ permit finer energy resolution, whereas larger values restrict the problem to coarser resolutions.

\begin{figure}[htbp]
\centering
\begin{tikzpicture}[x=1.24cm,y=.66cm,>=Latex]
\begin{scope}
\fill[blue!19] (0,0) rectangle (4.25,6.35);
\fill[orange!23] (0,0) -- (4.25,0) -- (4.25,4.25) -- cycle;
\draw[black!18,thin] (0,0) rectangle (4.25,6.35);
\draw[black!60,densely dashed] (0,0) -- (4.25,4.25);
\draw[black!75,->] (0,0) -- (4.55,0) node[right] {$k$};
\draw[black!75,->] (0,0) -- (0,6.7) node[left] {$p$};
\node[font=\small] at (2.13,7.15) {\textbf{Classical limit}};
\node[font=\small] at (1.66,4.8) {\textbf{QMA-complete}};
\node[font=\small] at (2.93,1.18) {\textbf{NP-complete}};
\node[font=\scriptsize,rotate=28,anchor=south] at (2.30,2.30) {$p=k$};
\end{scope}
\begin{scope}[xshift=6.7cm]
\fill[black!7] (0,0) rectangle (4.25,6.35);
\fill[teal!25] (0,0) -- (3,0) -- (3,3) -- cycle;
\fill[teal!25] (3,0) rectangle (4.25,6.35);
\fill[blue!19] (0,0) -- (3,5) -- (3,6.35) -- (0,6.35) -- cycle;
\draw[black!18,thin] (0,0) rectangle (4.25,6.35);
\draw[black!60,densely dashed] (0,0) -- (3,5);
\draw[black!60,densely dashed] (0,0) -- (3,3);
\draw[black!60,densely dashed] (3,3) -- (3,6.35);
\draw[black!70,dotted,thick] (0,5) -- (4.25,5);
\draw[black!75,->] (0,0) -- (4.55,0) node[right] {$k$};
\draw[black!75,->] (0,0) -- (0,6.7) node[left] {$p$};
\draw (3,.09) -- (3,-.09) node[below] {$3$};
\draw (.06,5) -- (-.06,5) node[left] {$5$};
\node[font=\small] at (2.13,7.15) {\textbf{Frustration-free limit}};
\node[font=\scriptsize,anchor=west,fill=white,inner sep=1.5pt] at (3.07,5.12) {$p=5$};
\node[font=\small] at (1.30,5.75) {\textbf{QMA-complete}};
\node[font=\scriptsize,rotate=42,anchor=south] at (1.50,2.50) {$p=5k/3$};
\node[font=\scriptsize] at (2.55,3.4) {Open};
\node[font=\scriptsize,rotate=28,anchor=north] at (1.68,1.68) {$p=k$};
\node[font=\small] at (2.0,.65) {\textbf{P}};
\node[font=\small] at (3.65,3.7) {\textbf{P}};
\end{scope}
\end{tikzpicture}
\caption{Sufficient complexity regimes near the two limits of the interaction family. The exponent $k$ specifies the rate of approach to the limit, with $|\beta(N)|=\Theta(N^{-k})$ on the left and $\varepsilon(N)=\Theta(AN^{-k})$ on the right; $p$ specifies the lower bound $\gamma(N)=\Theta(N^{-p})$ on the relative promise gap in both panels. Lavender denotes QMA-completeness, orange NP-completeness, and teal polynomial-time solvability. Dashed boundaries and the gray region are not fully classified, except where another sufficient condition applies. The dotted line $p=5$ highlights the sharp exponent boundary at $k=3$ near the frustration-free limit.}
\label{fig:sih2-near-ff-regions}
\end{figure}
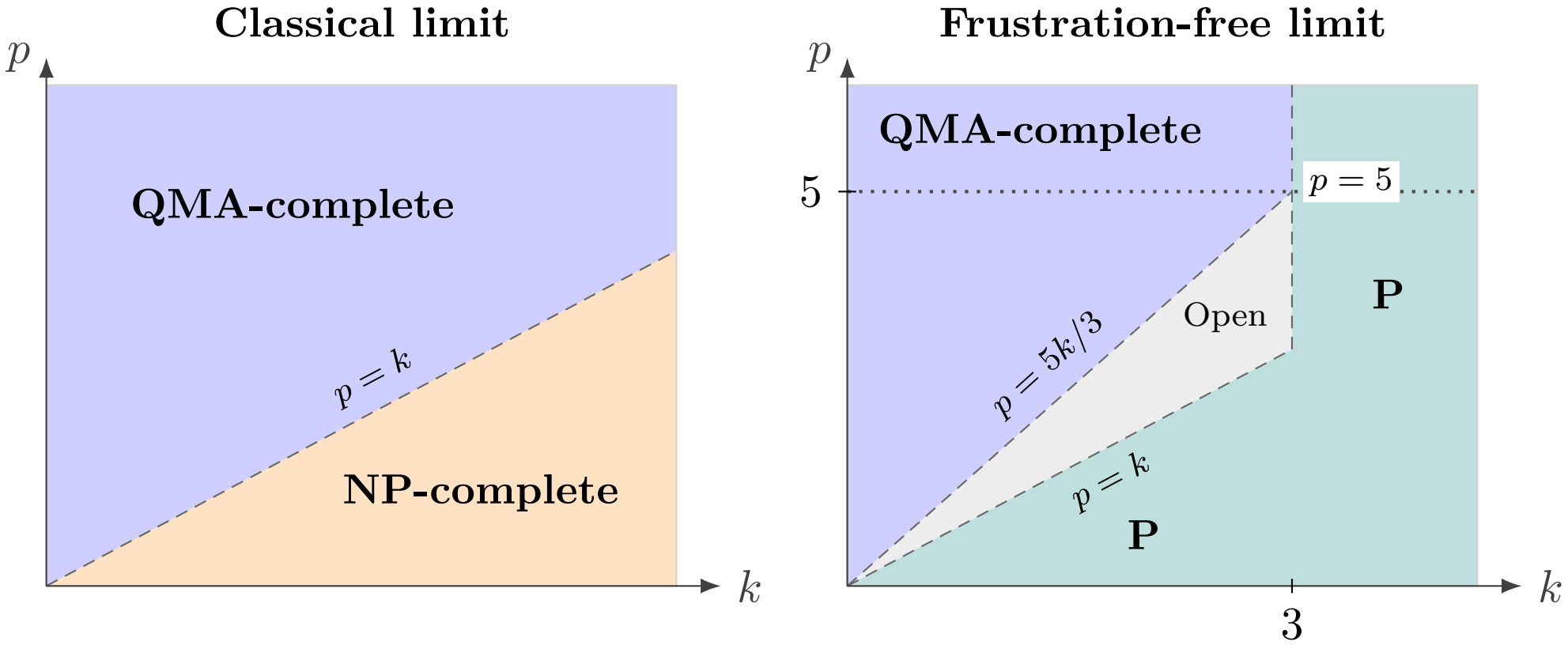

The complexity regimes obtained for the two limits are compared in \cref{fig:sih2-near-ff-regions}.

\subsection{Vanishing Exchange and Energy Resolution}

The positive-Ising part of \cref{thm:sih2-parameter-family} shows that adding an arbitrarily weak but fixed antisymmetric exchange component to the antiferromagnetic Ising interaction yields a QMA-complete problem.
We now ask whether QMA-completeness can persist when the exchange component vanishes with the system size, and how this depends on the promised energy resolution.

Consider the size-dependent interaction family
\[
h^{(N)}
=\alpha Z\otimes Z
+\beta(N)(X\otimes Y-Y\otimes X),
\]
where $\alpha>0$ is a fixed, polynomial-time computable constant and $\beta(N)$ is uniformly polynomial-time computable and satisfies $\beta(N)\to0$.
Let $\mathcal F=\{h^{(N)}\}_{N\geq1}$ denote the resulting interaction family.

For an instance on $N$ qubits with ordered interaction set $\mathcal E$, define
\[
H^{(N)}
=\sum_{(u,v)\in\mathcal E}h^{(N)}_{u,v},
\qquad
H_{\mathrm{Ising}}^{(N)}
=\alpha\sum_{(u,v)\in\mathcal E}Z_uZ_v.
\]
Writing $m=|\mathcal E|$ and using
$\|X\otimes Y-Y\otimes X\|=2$, we obtain
\[
\|H^{(N)}-H_{\mathrm{Ising}}^{(N)}\|
\leq 2m|\beta(N)|
\leq 2N(N-1)|\beta(N)|.
\]

The exchange term has zero diagonal in the computational basis.
Using a computational-basis ground state of the Ising Hamiltonian as a trial state, together with ground-energy stability, gives
\[
\lambda_{\min}(H^{(N)})
\leq\lambda_{\min}(H_{\mathrm{Ising}}^{(N)})
\leq\lambda_{\min}(H^{(N)})+2m|\beta(N)|.
\]
Thus, classical verification is sufficient when $\gamma(N)$ is large relative to $|\beta(N)|$.

\begin{thm}[Complexity near the classical limit]
\label{cor:sih2-vanishing-exchange}
For every inverse-polynomially bounded below function $\gamma(N)>0$, the problem $\mathrm{DSIH}_2(\mathcal F)$ restricted to instances with $m>0$ and promise gaps satisfying $g/m\geq\gamma(N)$ satisfies the following:
\begin{enumerate}
    \item If
    \[
    \gamma(N)\leq\frac{|\beta(N)|}{N^c}
    \]
    for some fixed $c>0$ and all sufficiently large $N$, then the problem is QMA-complete.
    \item If 
    \[\gamma(N)\geq(2+\eta)|\beta(N)|\]
    for some fixed $\eta>0$ and all sufficiently large $N$, then the problem belongs to NP.\\
    If, additionally, $\gamma(N)\leq N^{-s}$ for some fixed $s>0$ and all sufficiently large $N$, then the problem is NP-complete.
\end{enumerate}
\end{thm}

For power-law exchange coefficients and relative promise gaps, the theorem identifies a sharp transition at the level of exponents.
If $|\beta(N)|=\Theta(N^{-k})$ and $\gamma(N)=\Theta(N^{-p})$ for fixed $k,p>0$, then the problem is QMA-complete for $p>k$ and NP-complete for $p<k$.
The case $p=k$ is only partially classified, as are regimes in which $|\beta(N)|/\gamma(N)$ diverges subpolynomially.

\subsubsection{First-Order Construction}
To establish hardness at finer resolution, we introduce a construction whose effective interactions arise at first order in the exchange coefficient, rather than at second order as in \cref{subsec:sih2-positive-region}.

\begin{lemma}[First-order simulation of XY occurrence Hamiltonians]
\label{lem:sih2-first-order}
Let $K=\sum_{e=1}^{M}K_{u_ev_e}$ be an XY occurrence Hamiltonian with $M\geq1$, thresholds $a_K,b_K\in[-2M,2M]$, and promise gap $g_K\geq2$.
For a fixed, polynomial-time computable $\alpha>0$, one can construct a simple directed graph $G_1$ with polynomially many vertices and $m_1$ directed edges, independently of $\beta$, and a positive rational $\delta$ bounded below by an inverse polynomial in the source size.
For the interaction $h^{\alpha,\beta}$, whenever
\[
0<|\beta|\leq\frac{\alpha\delta}{32m_1^2},
\]
the resulting Hamiltonian admits YES and NO thresholds preserving the source promise, with separation at least $|\beta|\delta$.
The thresholds can be computed in polynomial time given polynomial-time access to $\beta$ and an inverse-polynomial lower bound on $|\beta|$.
\end{lemma}

\begin{proof}
We first construct a classical ground space on which the exchange term induces a prescribed hopping Hamiltonian, and then use this mechanism to simulate $K$.

\noindent\textbf{Encoding constrained hopping.}
Consider a collection of variables with finite value domains and binary compatibility constraints.
Each value is represented by a qubit, and an assignment by a computational-basis state with exactly one occupied qubit per domain.
Here, occupation is represented by $n_i=(I-Z_i)/2$.
Within each domain, specify a bipartite graph of allowed value changes, with a hopping sign $\pm1$ on each edge.
Our objective is to realize, within the classical ground space, these signed hops between satisfying assignments.
The classical encoding uses quadratic one-hot and incompatibility penalties of the kind appearing in Ising formulations of graph coloring~\cite[Sec.~6.1]{Lucas2014}.
Related occupancy constraints have been used in hardness constructions for the Bose--Hubbard model~\cite[Sec.~5.4]{ChildsGossetWebb2015BH}.
Here we realize both the penalties and the allowed signed hops using only directed occurrences of the same unweighted interaction.

Assign Ising weight $w_{ij}=1$ to each allowed hopping pair within a domain, weight $w_{ij}=2$ to every other pair within that domain, and weight $w_{ij}=2$ to each incompatible pair of values in distinct domains.
All other pairs have weight zero.
Define $f_i=1-\sum_j w_{ij}$.
The resulting Ising expression satisfies
\[
\begin{aligned}
\sum_{i<j}w_{ij}Z_iZ_j+\sum_i f_i Z_i
={}&C_0+\sum_{\mathcal V}\left(-2\sum_{i\in\mathcal V}n_i
+4\sum_{\substack{i<j\\i,j\in\mathcal V}}w_{ij}n_i n_j\right)\\
&+8\sum_{\{i,j\}\,\mathrm{incompatible}}n_i n_j,
\end{aligned}
\]
where $C_0=\sum_{i<j}w_{ij}+\sum_i f_i$, and the sum over $\mathcal V$ runs over the value domains.
For a domain with $k$ occupied values, its contribution is minimized at $k=1$, where it equals $-2$; for $k\neq1$ it is at least $-2k+2k(k-1)\geq0$.
The compatibility terms are nonnegative and, in the one-value-per-domain subspace, vanish precisely on compatible assignments.
Assuming that a satisfying assignment exists, the expression therefore has minimum $C_0-2n_{\mathrm{var}}$, where $n_{\mathrm{var}}$ is the number of variables, and a gap of at least two above the space of satisfying assignments.

To realize the fields $f_i$ using only the prescribed two-qubit interaction, introduce two reference registers of size $r=1+\sum_i|f_i|$, with both orientations of every cross-register edge.
Their Ising energy is minimized in the two oppositely polarized configurations, with energy $-2r^2$ and a gap of at least $4r$.
In the reference configuration with the first register polarized along $+Z$ and the second along $-Z$, attach value qubit $i$ to the first register if $f_i>0$ and to the second if $f_i<0$.
Use $\lfloor |f_i|/2\rfloor$ bidirected pairs and, if necessary, one additional directed edge, with distinct reference sites for these contacts.
These attachments generate precisely $f_i Z_i$ in the chosen reference configuration.
An invalid reference configuration cannot minimize the classical energy: replacing it by a valid configuration lowers the reference energy by at least $4r$, while changing the attachment energy by at most $2\sum_i|f_i|$.
Consequently, the full dimensionless Ising Hamiltonian $H_I$ has ground energy
\[
E_{\mathrm{cl}}=-2r^2+C_0-2n_{\mathrm{var}}
\]
and a gap of at least two.
Its ground space consists of the satisfying assignments in the chosen reference configuration and their global spin flips in the other reference configuration.

Realize each weight-two pair by both edge orientations and each weight-one pair by a single directed edge.
This requires no repeated directed edges.
Write $H_1(\beta)=\alpha H_I+\beta D$, where $D$ is the sum of the antisymmetric exchange terms, and let $P$ project onto the classical ground space.
The exchange terms cancel on bidirected pairs, while the singly directed reference attachments have zero compression to this ground space because they modify a reference spin.
A singly directed edge within a value domain induces an imaginary hopping of magnitude two between satisfying assignments differing by the corresponding value change.
Such single-excitation hopping representations are standard in one-hot Hamiltonian embeddings~\cite[Appendix~B.3]{LengEtAl2025}.
Multiplying the basis vectors on one side of each bipartite value graph by $i$ transforms these amplitudes into real hoppings, whose signs can be selected independently by the edge orientations.
This phase transformation acts on the value encoding of each variable.
The two reference sectors do not couple under $PDP$ and have identical spectra: global spin flip negates $D$, and complex conjugation negates its purely imaginary matrix in the computational basis.
For the same reason, the spectrum is invariant under changing the sign of $\beta$.
If $H_{\mathrm{hop}}$ denotes the prescribed signed unit-hopping Hamiltonian on satisfying assignments, we thus obtain
\[
\lambda_{\min}(PH_1(\beta)P|_P)
=\alpha E_{\mathrm{cl}}+2|\beta|\lambda_{\min}(H_{\mathrm{hop}}).
\]
The graph size is polynomial in the total number of values and constraints.

\noindent\textbf{Simulating the XY occurrence Hamiltonian.}
Write $B=K/2$, so that $\|B\|\leq M$ and $B$ has unit hopping per occurrence between the states $\Ket{01}$ and $\Ket{10}$.
For each source work qubit, introduce a data variable with values $0,1,2$, represented by three physical qubits using the one-hot encoding
\[
0\mapsto\Ket{100},\qquad
1\mapsto\Ket{010},\qquad
2\mapsto\Ket{001}.
\]
The allowed value changes form the path $0$--$2$--$1$, with negative hopping signs.
The auxiliary value $2$ enables controlled transitions between the logical values $0$ and $1$.
Introduce one additional variable, the selector.
Its idle values form two sets of size $L=16M+8$, with a complete bipartite graph of negative hops between these sets.
Each idle value permits every data variable to take values $0$ or $1$, and we distinguish one idle value $s_0$.
The idle hopping Hamiltonian $H_{\mathrm{idle}}$ has a unique ground state, uniform over its $2L$ values, with energy $-L$.

For each occurrence $e=(u,v)$, introduce five private selector values $c_1,\ldots,c_5$ with the following compatibility constraints:
\[
\begin{array}{c|cc}
\text{Selector value}&x_u&x_v\\\hline
c_1&\{0,2\}&\{1\}\\
c_2&\{2,1\}&\{1\}\\
c_3&\{1\}&\{1\}\\
c_4&\{1\}&\{1,2\}\\
c_5&\{1\}&\{2,0\}
\end{array}
\]
All other data variables are restricted to $0,1$.
Introduce negative selector hops between consecutive $c_j$, a positive hop from $s_0$ to $c_1$, and a negative hop from $s_0$ to $c_5$.
For each fixed assignment of the other data variables, the allowed intermediate configurations form the path
\[
\begin{aligned}
(c_1,01)&\longleftrightarrow(c_1,21)\longleftrightarrow(c_2,21)
\longleftrightarrow(c_2,11)\\
&\longleftrightarrow(c_3,11)\longleftrightarrow(c_4,11)
\longleftrightarrow(c_4,12)\\
&\longleftrightarrow(c_5,12)\longleftrightarrow(c_5,10),
\end{aligned}
\]
with all internal hopping signs negative.
Its endpoints connect to the idle configurations $(s_0,01)$ and $(s_0,10)$ with opposite signs.
The selector cycle through $s_0$ has length six, so it is bipartite.

To make the diagonal energy correction independent of the data assignment, also introduce two private paths of nine selector values for each occurrence, one fixing the data pair to $00$ and one fixing it to $11$.
Each such path has negative internal hops and a positive hop from $s_0$ to its first value.
All other data variables again take values $0,1$.
These paths are attached to the corresponding idle configurations at one endpoint only.

Every occurrence uses fresh selector values, even when two occurrences act on the same source pair.
All compatibility constraints are binary constraints between the selector and individual data variables.
The selector graph remains bipartite, and idle configurations guarantee the existence of satisfying assignments.
There are $2L+23M$ selector values and three values per data variable, so the encoding described above has polynomial size.

\noindent\textbf{Ground-energy map.}
Partition $H_{\mathrm{hop}}$ into the idle and intermediate configurations.
Its idle block is $H_{\mathrm{idle}}\otimes I$, and its intermediate block is a direct sum of copies of the negative adjacency matrix $J$ of the nine-vertex path.
Let $P_0=\Ket{s_0}\Bra{s_0}$.
For $z<-2$, write
\[
G(z)=(J-zI)^{-1},\qquad
d(z)=G_{11}(z)=G_{99}(z),\qquad o(z)=G_{19}(z).
\]
Reflection symmetry gives the equality of the two diagonal entries, and $o(z)>0$ by the Neumann expansion in $-J$.
Each occurrence contributes one diagonal correction $-d(z)$ to every idle data assignment at the distinguished selector value, by the use of the two additional paths.
The opposite endpoint signs on the active path give the positive hopping correction $o(z)$.
The exact Schur complement of $H_{\mathrm{hop}}-zI$ on the idle space is therefore
\[
H_{\mathrm{idle}}\otimes I-zI+P_0\otimes\bigl(-Md(z)I+o(z)B\bigr).
\]

For $x\in[-M,M]$ and $z\in[-2L,-L]$, define
\[
c(z,x)=Md(z)-xo(z),\qquad
F(z,x)=\lambda_{\min}\bigl(H_{\mathrm{idle}}-c(z,x)P_0\bigr)-z.
\]
Since $G(z)$ is positive definite and $\|J\|\leq2$, we have
\[
0\leq c(z,x)\leq\frac{2M}{L-2}.
\]
In particular, $F(-2L,x)>0$ and $F(-L,x)\leq0$.
Moreover, $G'(z)=G(z)^2$, whose reflected diagonal entries coincide, implies $d'(z)\geq|o'(z)|$.
Thus,
\[
0\leq\frac{\partial c(z,x)}{\partial z}
\leq\frac{2M}{(L-2)^2}\leq1.
\]
By the variational principle, $F(\cdot,x)$ is strictly decreasing, with
\[
z'-z\leq F(z,x)-F(z',x)\leq2(z'-z)
\qquad(z\leq z').
\]
It consequently has a unique zero $E(x)\in[-2L,-L]$.

Diagonalizing $B$ in the Schur complement shows that its smallest block eigenvalue at fixed $z$ is $F(z,\lambda_{\min}(B))$, since $o(z)>0$.
At $z=E(\lambda_{\min}(B))$ the intermediate block is positive definite and the Schur complement is positive semidefinite and singular.
The Schur-complement criterion therefore gives
\[
\lambda_{\min}(H_{\mathrm{hop}})=E(\lambda_{\min}(B)).
\]

To bound the mapped promise gap, observe that any normalized ground state $\Ket{\psi}$ of $H_{\mathrm{idle}}-cP_0$, with $c\geq0$, satisfies
\[
\Bra{\psi}P_0\Ket{\psi}\geq\frac{1}{2L}.
\]
For $c>0$ this follows by comparing with the uniform idle ground state and using $H_{\mathrm{idle}}\succeq-LI$, and for $c=0$ it holds by uniqueness of that state.
For $y>x$, let $\Ket{\psi_y}$ be a normalized ground state of $H_{\mathrm{idle}}-c(E(x),y)P_0$.
Since $F(E(x),x)=0$, the variational principle and the lower bound on the port probability give
\[
F(E(x),y)
\geq (y-x)o(E(x))\Bra{\psi_y}P_0\Ket{\psi_y}
\geq \frac{(y-x)o(E(x))}{2L}.
\]
Since $F(\cdot,y)$ is decreasing and $2$-Lipschitz, this implies
\[
E(y)-E(x)\geq\frac{(y-x)o(E(x))}{4L}.
\]
The two endpoints of the intermediate path are at distance eight, so the corresponding term of the nonnegative Neumann expansion gives $o(z)\geq(-z)^{-9}\geq(2L)^{-9}$.
It follows that
\[
E(y)-E(x)\geq\delta(y-x),
\qquad
\delta=\frac{1}{2048L^{10}}.
\]
In particular, the images of the source thresholds $a_K/2,b_K/2$ are separated by at least $\delta$.
For rational $x$, the function $E(x)$ is computable to inverse-polynomial accuracy in polynomial time: its defining zero can be approximated by bisection, using the inverse of a nine-dimensional matrix and the minimum eigenvalue of a $2L$-dimensional matrix.
The lower bound on the decrease of $F$ controls the error even when the approximated function value is close to zero.

\noindent\textbf{Physical ground-energy error.}
Let $m_1$ be the number of directed edges of the constructed graph, and write $v=2m_1|\beta|$, so that $\|\beta D\|\leq v$.
The classical complementary gap is at least $2\alpha$.
If $v\leq\alpha/2$, the minimum of the complementary diagonal block is at least $\alpha$ above that of the projected block.
For a normalized state with norms $u,w$ in the two subspaces, its energy above the projected minimum is therefore at least
\[
\alpha w^2-2vuw\geq-\frac{v^2}{\alpha}.
\]
Together with the variational upper bound from the projected ground state, this yields
\[
\left|\lambda_{\min}(H_1(\beta))-
\left[\alpha E_{\mathrm{cl}}+2|\beta|E(\lambda_{\min}(B))\right]\right|
\leq\frac{4m_1^2\beta^2}{\alpha}.
\]
Under the assumed bound on $|\beta|$, the condition $v\leq\alpha/2$ holds and this error is at most $|\beta|\delta/8$.
We may therefore set
\[
\begin{aligned}
a'&=\alpha E_{\mathrm{cl}}+2|\beta|E(a_K/2)+|\beta|\delta/4,\\
b'&=\alpha E_{\mathrm{cl}}+2|\beta|E(b_K/2)-|\beta|\delta/4.
\end{aligned}
\]
Using certified rational approximations, round $a'$ upwards and $b'$ downwards by at most $|\beta|\delta/8$.
This preserves the YES and NO cases and leaves a promise gap of at least $|\beta|\delta$.
All required precisions are inverse polynomial under the stated assumptions, completing the proof.
\end{proof}

\subsubsection{Proof of the Complexity Theorem}

\begin{proof}[Proof of \cref{cor:sih2-vanishing-exchange}]
\noindent\textbf{QMA-hardness.}
We reduce from the XY occurrence Hamiltonian problem established in \cref{lem:sih2-xy-occurrences}.
As in that proof, we may assume $M\geq1$ and $g_K\geq2$, since the normalization gives $g_K\geq2r$ for $r$ original terms.
Thresholds outside $[-2M,2M]$ can be handled directly using $\|K\|\leq2M$.
Trivial instances may be mapped to fixed promised YES or NO instances with nonempty interaction graphs.

The hypothesis and the lower bound on $\gamma(N)$ imply that $|\beta(N)|$ is eventually bounded below by an inverse polynomial.
Choose a sufficiently large fixed $N_0$ such that $0<|\beta(N)|\leq\alpha$ and $\gamma(N)\leq|\beta(N)|/N^c$ whenever $N\geq N_0$.

We use two constructions for the same source instance.
The first is \cref{lem:sih2-first-order}, with graph size $S_1$ and gap parameter $\delta$.
The second is the construction of \cref{subsec:sih2-positive-region,subsec:sih2-positive-parameters} with $t=1$ and
\[
L_2=\left\lceil\max\left\{6M,\frac{96M^2}{g_K},N_0\right\}\right\rceil,
\qquad S_2=n+2L_2+2M.
\]
Both graphs are independent of $\beta(N)$.
The second construction, after rounding the thresholds, gives an absolute promise gap of at least $\beta(N)^2g_K/(4\alpha L_2)$.

Let $S=\max\{S_1,S_2,N_0\}$, increasing $N_0$ by fixed constants as needed.
Since $m_1\leq S^2$ and $\delta\geq1/(2048S^{10})$, we can choose a fixed integer $q$ sufficiently large that
\[
2S^{-q}\leq\frac{\alpha\delta}{32m_1^2}.
\]
Define $\tau=S^{-q}$ and fix the final system size $N=S^d$, where $d$ is a fixed integer chosen below.
Compute an approximation to $|\beta(N)|$ with additive error at most $\tau/4$.
If the approximation is at most $3\tau/2$, use the first construction; otherwise use the second.
In either case, add isolated vertices to the selected graph until it contains exactly $N$ vertices.

In the first case, $|\beta(N)|\leq2\tau$, and the normalized promise gap satisfies
\[
\frac{g}{m}\geq\frac{|\beta(N)|\delta}{m_1}
\geq\frac{|\beta(N)|}{2048S^{12}}.
\]
In the second case, $|\beta(N)|\geq\tau$.
Since $g_K\geq2$, $L_2\leq S$, and $m\leq S^2$, we obtain
\[
\frac{g}{m}\geq\frac{|\beta(N)|^2}{2\alpha S^3}
\geq\frac{|\beta(N)|}{2\alpha S^{q+3}}.
\]
Thus, there is a fixed integer $r$ such that either construction gives $g/m\geq|\beta(N)|/S^r$ for all sufficiently large $S$.
Choose $d$ so that $dc\geq r$.
It follows that
\[
\frac{g}{m}\geq\frac{|\beta(N)|}{S^r}
\geq\frac{|\beta(N)|}{N^c}\geq\gamma(N).
\]
The final size is fixed before the coefficient is evaluated, and both candidate graphs and the padding have polynomial size.
All threshold approximations require polynomial precision.
The use of both constructions avoids assuming that $|\beta(N)|$ is bounded above by an inverse polynomial.
This establishes QMA-hardness, and membership in QMA follows from \cref{lem:sih2-containment}.

\noindent\textbf{NP containment.}
Let $g=b-a$ be the promise gap of a given instance, and set $\theta=\eta/(2+\eta)$.
For all sufficiently large $N$, the promised resolution gives
\[
2m|\beta(N)|\leq\frac{2g}{2+\eta}=(1-\theta)g.
\]
Using the one-sided ground-energy comparison above, the YES and NO cases imply, respectively,
\[
\lambda_{\min}(H_{\mathrm{Ising}}^{(N)})\leq b-\theta g,
\qquad
\lambda_{\min}(H_{\mathrm{Ising}}^{(N)})\geq b.
\]
A computational-basis assignment serves as a classical witness.
The verifier computes its Ising energy to additive error at most $\theta g/4$ and accepts if the estimate is at most $b-\theta g/2$.
The computation takes polynomial time, since $\alpha$ is polynomial-time computable and $g$ is bounded below by an inverse polynomial.
A smaller fixed rational value of $\theta$ may be used if necessary.
The finitely many exceptional system sizes can be handled by direct ground-energy estimation in constant Hilbert-space dimension.
Thus, the problem belongs to NP.

\noindent\textbf{NP-hardness.}
Suppose additionally that $\gamma(N)\leq N^{-s}$ for all sufficiently large $N$.
For a MaxCut instance on a graph $G$ with $m_G\geq1$ edges, replace each edge by both orientations.
Since the exchange terms cancel, the resulting Hamiltonian satisfies
\[
\lambda_{\min}(H^{(N)})
=2\alpha\bigl(m_G-2\operatorname{MaxCut}(G)\bigr).
\]
The reduction therefore has a promise gap of $4\alpha$ before rounding, and at least $2\alpha$ after rounding.
For a graph on $n_G$ vertices, set $S=\max\{n_G,N_1\}$ for a sufficiently large fixed $N_1$, and pad the graph to $N=S^d$ vertices, choosing a fixed integer $d$ such that $ds>2$.
The cancellation holds independently of $N$, so padding does not alter the ground energy.
Since $m\leq S^2$, the normalized promise gap satisfies
\[
\frac{g}{m}\geq\frac{2\alpha}{S^2}
\geq\frac{1}{S^{ds}}=N^{-s}\geq\gamma(N).
\]
This gives a polynomial-time reduction from MaxCut and establishes NP-completeness under the stated conditions.
\end{proof}

\subsubsection{Consequences of the Classical Limit}

For $\beta(N)=N^{-k}$ with any fixed integer $k>2$, we have
\[
\|H^{(N)}-H_{\mathrm{Ising}}^{(N)}\|
\leq2N(N-1)N^{-k}
=O(N^{2-k})
\longrightarrow0,
\]
uniformly over all permitted interaction graphs.
Thus, the convergence is not restricted to the individual interactions but extends to the full Hamiltonian.

The approach to a classical limit is also reflected in the commutators of the local interaction terms.
Writing $h_e^{(N)}=\alpha A_e+\beta(N)D_e$, where $A_e$ and $D_e$ denote the embedded Ising and antisymmetric exchange components, respectively, we have
\[
[A_e,A_f]=0,\qquad
\|A_e\|=1,\qquad
\|D_e\|=2.
\]
Consequently,
\[
\|[h_e^{(N)},h_f^{(N)}]\|
\leq8\alpha|\beta(N)|+8|\beta(N)|^2
=O(|\beta(N)|).
\]
Together with
\[
\alpha\leq\|h^{(N)}\|\leq\alpha+2|\beta(N)|,
\]
this shows that all pairwise local commutators tend to zero as $\beta(N)\to0$, while the local interaction norms remain bounded above and below by positive constants.

Thus, QMA-completeness can persist at sufficiently fine inverse-polynomial relative energy resolution even when the full Hamiltonian converges in operator norm to its classical counterpart and all pairwise local commutators tend to zero.
In contrast, since $\beta(N)\to0$ and $W(H^{(N)})\geq\alpha m$, the second claim of \cref{cor:sih2-vanishing-exchange} establishes containment in NP whenever the promise gap is at least a fixed positive fraction of the spectral width.

\paragraph{Absolute promise-gap convention.}
These results also imply two regimes under the absolute inverse-polynomial promise-gap convention.
If $|\beta(N)|\geq N^{-k}$ for some fixed $k>0$ and all sufficiently large $N$, the first claim of \cref{cor:sih2-vanishing-exchange}, applied with $\gamma(N)=N^{-p}$ and $c=p-k$, yields QMA-hardness under the stronger promise $g/m\geq N^{-p}$ for every fixed $p>k$.
Since $m\geq1$, this implies QMA-hardness under the absolute promise $g\geq N^{-p}$.
Membership in QMA follows from \cref{lem:sih2-containment}.
Conversely, if $|\beta(N)|$ decays faster than every inverse polynomial, then $2m|\beta(N)|/g\to0$ uniformly over all permitted interaction graphs whenever $g\geq N^{-p}$ for a fixed $p>0$.
The classical verification argument and the constant absolute promise gap of the MaxCut reduction therefore establish NP-completeness for every such $p$.

\subsection{Complexity near the Frustration-Free Boundary}
\label{subsec:sih2-near-ff}

We now consider the approach to the polynomial-time region of \cref{thm:sih2-parameter-family} from the exchange-dominated side.
Fix a positive, polynomial-time computable constant $A$ and a uniformly polynomial-time computable function $\varepsilon(N)>0$ tending to zero, and define the size-dependent interaction
\[
h^{(N)}=-A Z\otimes Z+(A+\varepsilon(N))(X\otimes Y-Y\otimes X).
\]
At $\varepsilon=0$, the fully polarized states minimize every local term, irrespective of the interaction graph.
For positive $\varepsilon$, the local minimum is $-A-2\varepsilon$, while the polarized states have energy $-A$ per interaction.
Thus, for a graph with $m$ directed edges,
\begin{equation}
\label{eq:near-ff-interval}
-Am-2m\varepsilon(N)\leq\lambda_{\min}(H^{(N)})\leq-Am.
\end{equation}

In addition to energy resolution, the stability of the frustration-free boundary depends on the system size.
We define the dimensionless parameter
\[
\rho(N)=N^3\frac{\varepsilon(N)}{A}.
\]
The factor $N^3$ arises from graph-dependent bounds on low-energy excitations and their coupling to the perturbation, as shown below.

\begin{thm}[Complexity near the frustration-free boundary]
\label{thm:sih2-near-ff}
For the size-dependent interaction family above, with normalized promise $g/m\geq\gamma(N)$:
\begin{enumerate}
    \item The problem belongs to P if, for some fixed $c>0$, $\rho(N)\leq N^{-c}$ for all sufficiently large $N$.
    It also belongs to P if $\gamma(N)\geq(2+\eta)\varepsilon(N)$ for some fixed $\eta>0$ and all sufficiently large $N$.
    \item Suppose $\varepsilon(N)=\Theta(AN^{-k})$ and $\gamma(N)=\Theta(AN^{-p})$ for fixed $k,p>0$.
    If $k<3$ and $p>5k/3$, then the problem is QMA-complete.
\end{enumerate}
\end{thm}

For power-law families, the polynomial-time conditions include $k>3$ or $p<k$, whereas the hardness condition is $k<3$ and $p>5k/3$.
These sufficient conditions give the regions illustrated in \cref{fig:sih2-near-ff-regions}.
In particular, at relative energy resolution $\gamma(N)=\Theta(AN^{-5})$, the problem is QMA-complete for $0<k<3$ and belongs to P for $k>3$.
At this resolution there is therefore a sharp transition at the level of polynomial exponents, expressed through polynomial growth or decay of $\rho(N)$.
The critical case $k=3$ at this resolution is not classified.

The polynomial-time proof first separates graphs according to whether their exchange phases can be removed by local rotations.
The hardness proof uses a different encoding from the fixed-interaction construction: a nearly degenerate vacuum and one-particle state in a dense core with an attached path.
The path controls the coupling to the mediators, allowing the encoded XY energy to be resolved despite the small departure from the boundary.

\subsubsection{Polynomial-Time Algorithm}

\begin{proof}[Proof of the polynomial-time claims in \cref{thm:sih2-near-ff}]
\noindent\textbf{Coarse resolution.}
The interval \cref{eq:near-ff-interval} has length $2m\varepsilon(N)\leq2g/(2+\eta)$ under the second P condition.
Its midpoint approximates the ground energy to error at most $g/(2+\eta)<g/2$, leaving a fixed fraction of the promise gap for rational approximation.
Comparing this midpoint with $(a+b)/2$ therefore gives a polynomial-time decision procedure.

\noindent\textbf{Structural stability.}
Write $d=\varepsilon/(A+\varepsilon)$ and suppress dependence on $N$.
After shifting and normalizing the Hamiltonian, we obtain
\[
\frac{H^{(N)}+AmI}{A+\varepsilon}=H_0-dC,
\qquad
H_0=\sum_{(u,v)\in\mathcal E}(I-Z_u Z_v+X_uY_v-Y_uX_v),
\qquad
C=\sum_{(u,v)\in\mathcal E}(I-Z_u Z_v).
\]
At $d=0$, each local term equals $2(I-U_{uv})$, where $U_{uv}$ is a Hermitian unitary fixing the aligned basis states and exchanging the antialigned states with conjugate phases $\pm i$.
Reversing the edge reverses these phases.

Consider a connected component of the underlying undirected graph and choose a spanning tree, selecting one orientation for each tree edge.
Local phase rotations make all selected tree-edge unitaries ordinary swaps.
The residual phases on the other directed edges are fourth roots of unity, which can be computed by propagating the phases along the tree.
We call a component gauge-consistent if all residual phases equal one.
This gauge condition is related to the removal of antisymmetric exchange by local spin rotations in models with hidden isotropic symmetry~\cite{Shekhtman1992}.

For an inconsistent component, choose an edge with a nontrivial residual phase and compose its unitary with the ordinary swap of its endpoints.
This gives a diagonal unitary that fixes aligned configurations and acts by nontrivial conjugate phases on antialigned configurations.
Conjugating by a permutation of the vertices gives such a unitary $W$ detecting antialignment of any selected pair $x,y$.
The ordinary swaps and the required permutation can be implemented by tree-edge transpositions: to swap two endpoints, follow their tree path and then traverse it backwards except for the last edge, as in the standard path comparison for transpositions on graphs~\cite[Sec.~4]{DiaconisSaloffCoste1993}.
At most two endpoint transpositions are needed for the conjugating permutation.
Hence $W$ is a product of $O(D_T)$ edge unitaries, where $D_T$ is the diameter of the spanning tree, and each edge occurs $O(1)$ times in this product.
For $W=U_1\cdots U_l$, telescoping and Cauchy--Schwarz give
\[
\|(W-I)\Ket{\psi}\|^2
\leq l\sum_{j=1}^l\|(U_j-I)\Ket{\psi}\|^2.
\]
Since $\|(W-I)\Ket{\psi}\|^2\geq\Bra{\psi}(I-Z_xZ_y)\Ket{\psi}$ and $2(I-U_e)=(U_e-I)^\dagger(U_e-I)$, summing over the edges of the component yields
\begin{equation}
\label{eq:near-ff-structural-comparison}
C\preceq O(mD_T)H_0,
\end{equation}
where here $m$ counts edges in the component.
Thus, for $dmD_T$ sufficiently small, $H_0-dC\succeq0$, and polarization attains its minimum zero.
Since $m=O(N^2)$ and $D_T=O(N)$, a polynomially small $\rho$ suffices for every inconsistent component.
Its original ground energy is then exactly $-Am$.

\noindent\textbf{Gauge-consistent components.}
We next give an energy-approximation procedure for the remaining components.
After the phase rotations, write $n$ and $m$ for the numbers of vertices and edges of such a component, and define
\[
H_0=\sum_{(u,v)\in\mathcal E}2(I-S_{uv}),
\qquad
A_Z=\sum_{(u,v)\in\mathcal E}Z_uZ_v,
\qquad K=H_0+dA_Z,
\]
where $S_{uv}$ is the ordinary swap.
The required normalized component ground energy is $\lambda_{\min}(K)-dm$.
The product state polarized along $+X$ has expectation zero in $K$, so its ground energy $e$ satisfies $e\leq0$.
Moreover, $K$ preserves total $Z$ magnetization.

Let $\mathbf S=\frac12\sum_v(X_v,Y_v,Z_v)$ denote total spin, and write $J=n/2-j$, where $j$ is the spin deficit.
Let $P_j$ project onto total spin $J$, and $\widehat j=\sum_j jP_j$.
Using tree paths to implement arbitrary swaps and the preceding telescoping bound, we have
\[
\sum_{u<v}2(I-S_{uv})\preceq O(n^3)H_0.
\]
The complete-graph operator on the left equals $n(n+2)I/2-2\mathbf S^2$, with eigenvalue $2j(n-j+1)$ on the spin-$J$ space.
Also, $H_0$ is bounded above by twice this complete-graph operator.
Consequently,
\begin{equation}
\label{eq:near-ff-spin-gap}
H_0\succeq\frac{c_0}{n^2}\widehat j,
\qquad
\|H_0P_j\|=O(nj)
\end{equation}
for an absolute $c_0>0$.

Fix a magnetization $\mu$ and let $s=m\mu^2/n^2$ in this sector.
We establish the following block estimates, with absolute implicit constants:
\begin{align}
P_j A_Z P_j&\succeq\bigl(s-O(n(j+1))\bigr)P_j,\label{eq:near-ff-spin-diag}\\
\|P_{j+1}A_ZP_j\|&=O\bigl(n(j+1)+\sqrt{s n(j+1)}\bigr),\label{eq:near-ff-spin-one}\\
\|P_{j+2}A_ZP_j\|&=O(n(j+2)),\label{eq:near-ff-spin-two}\\
P_{j'}A_ZP_j&=0\qquad\text{if }|j-j'|>2.\label{eq:near-ff-spin-banded}
\end{align}

To see these estimates, split $A_Z$ into a rotation scalar and a rank-two spin tensor,
\[
A_{\mathrm{iso}}=\frac{mI-H_0}{3},\qquad T_0=A_Z-A_{\mathrm{iso}}.
\]
The scalar is block diagonal in total spin.
The symmetric traceless tensor $T_0$ has magnetic component zero and, by the Wigner--Eckart theorem~\cite{Edmonds1996}, satisfies the spin-two selection rule \cref{eq:near-ff-spin-banded}.
In bases obtained by descending from highest-weight vectors of spins $J$ and $J-r$, for $r=0,1,2$, each matrix element of $T_0$ is proportional to the corresponding function of $\mu$:
\[
\begin{array}{c|l}
r&f_r(\mu)\\\hline
0&3\mu^2-J(J+1)\\
1&\mu\sqrt{J^2-\mu^2}\\
2&\sqrt{(J^2-\mu^2)((J-1)^2-\mu^2)}.
\end{array}
\]
These identities follow from the rank-two adjoint Casimir equation $[\mathbf S,[\mathbf S,T_0]]=6T_0$, where the double commutator is summed over the three components.
More explicitly, for $J'=J-r$, the coefficient function satisfies the tridiagonal recurrence
\[
\begin{aligned}
6f(\mu)={}&[J(J+1)+J'(J'+1)-2\mu^2]f(\mu)\\
&-a_-(\mu)f(\mu-1)-a_+(\mu)f(\mu+1),
\end{aligned}
\]
where $a_\pm(\mu)=\sqrt{[J(J+1)-\mu(\mu\pm1)][J'(J'+1)-\mu(\mu\pm1)]}$.
Substituting the displayed functions verifies the recurrence with the endpoint coefficients vanishing.
The interior off-diagonal coefficients are nonzero, so each corresponding eigenspace is one-dimensional.
The identities hold entrywise on spin multiplicity spaces.

For $j<n/4$ and $n\geq8$, we have $J>n/4\geq2$.
At highest weight $\mu=J$, exactly $j$ spins are occupied, and at most $2nj$ directed edges join occupied to unoccupied sites.
Hence $A_Z=mI+O(nj)$ on this subspace, whereas \cref{eq:near-ff-spin-gap} gives $A_{\mathrm{iso}}=mI/3+O(nj)$.
Using the ratio $f_0(\mu)/f_0(J)$, whose magnitude is at most one, the diagonal block has scalar leading term
\[
\frac m3+\frac{2m}{3}\frac{f_0(\mu)}{f_0(J)}
=\frac{m(2\mu^2-J)}{J(2J-1)}\geq s-O(n).
\]
This proves \cref{eq:near-ff-spin-diag} for small spin deficit.
For $j\geq n/4$, the estimate follows directly from $\|A_Z\|\leq m\leq n^2$.

For the off-diagonal blocks, define $S_-=\sum_i\Ket{1}\Bra{0}_i$ and
\[
W_1=[S_-,A_Z]=2\sum_{(u,v)\in\mathcal E}(\Ket{1}\Bra{0}_uZ_v+Z_u\Ket{1}\Bra{0}_v),
\qquad
W_2=[S_-,W_1]=8\sum_{(u,v)\in\mathcal E}\Ket{1}\Bra{0}_u\Ket{1}\Bra{0}_v.
\]
On the $j$-occupation subspace, $W_1$ has maximum absolute column sum $O(m)$ and maximum absolute row sum $O(n(j+1))$ in the $(j+1)$-occupation subspace.
Similarly, $W_2$ has maximum absolute column sum $O(m)$ and maximum absolute row sum $O((j+2)^2)$.
The rectangular operator-norm bound by the geometric mean of these row and column sums gives
\[
\|W_1\|_{j\to j+1}=O(\sqrt{mn(j+1)}),\qquad
\|W_2\|_{j\to j+2}=O(n(j+2)).
\]
Expanding the commutators between highest-weight vectors of spins $J$ and $J-1$, or $J$ and $J-2$, relates their matrices to that of $T_0$ at common magnetization $J-1$ or $J-2$, with factors $-\sqrt{2J}$ and $\sqrt{4J(2J-1)}$, respectively.
Thus the magnitudes of the factors relating general-magnetization blocks of $T_0$ to these commutator matrices are
\[
\left|\frac{f_1(\mu)}{\sqrt{2J}f_1(J-1)}\right|=O(|\mu|/J),
\qquad
\left|\frac{f_2(\mu)}{\sqrt{4J(2J-1)}f_2(J-2)}\right|=O(1).
\]
This proves \cref{eq:near-ff-spin-one,eq:near-ff-spin-two} for $j<n/4$; the other spin deficits again follow from $\|A_Z\|\leq n^2$.
In particular, \cref{eq:near-ff-spin-diag,eq:near-ff-spin-one,eq:near-ff-spin-two,eq:near-ff-spin-banded} imply the quadratic-form bound
\begin{equation}
\label{eq:near-ff-spin-form}
A_Z\succeq\frac{s}{2}I-C_1 n(\widehat j+I).
\end{equation}
Indeed, for $a_j=\|P_j\Ket{\psi}\|$, absorb the terms $O(\sqrt{sn(j+1)})a_ja_{j+1}$ into at most $(s/2)\sum_j a_j^2$ and $O(n)\sum_j(j+1)a_j^2$ by completing squares.
The remaining off-diagonal terms are bounded by $O(n)\sum_j(j+1)a_j^2$ using $2ab\leq a^2+b^2$.

\noindent\textbf{Polynomial-size spin compression.}
Let $\Ket{\psi}$ be a ground state of $K$ in one of its minimizing magnetization sectors, and let $Q_l=\sum_{j\geq l}P_j$.
Since $e\leq0$, \cref{eq:near-ff-spin-gap,eq:near-ff-spin-form} give, when $dn^3$ is sufficiently small,
\[
Q_l(K-eI)Q_l\succeq\left(\frac{c_0l}{2n^2}+\frac{ds}{2}\right)Q_l
\qquad(l\geq1).
\]
By \cref{eq:near-ff-spin-banded}, only spin deficits $l-2,l-1$ couple to $Q_l$ from its complement.
Applying the eigenvalue equation to $Q_l\Ket{\psi}$ and using the two off-diagonal bounds yields, for $l\geq2$,
\[
\begin{aligned}
\|Q_l\Ket{\psi}\|
&\leq\frac{O(d(nl+\sqrt{snl}))}{c_0l/(2n^2)+ds/2}\|Q_{l-2}\Ket{\psi}\|\\
&\leq O(\sqrt{dn^3})\|Q_{l-2}\Ket{\psi}\|.
\end{aligned}
\]
Indeed, writing $x=l/n^2$, $y=ds$, and $w=dn^3$, the ratio in the first line is
\[
O\left(\frac{wx+\sqrt{wxy}}{x+y}\right)
=O(w+\sqrt w)
=O(\sqrt w),
\]
where we used $2\sqrt{xy}\leq x+y$ and $w\leq1$.
The bound holds uniformly in the magnetization and the spin deficit.
If $\rho(N)\leq N^{-c}$, then $dn^3\leq dN^3\leq N^{-c}$.
It follows by iteration that the norm of the ground state above spin deficit $2R$, for fixed integer $R$, is bounded by $(O(N^{-c/2}))^R$.
Since $\|K\|=O(n^2)$, restricting to spin deficits $j<2R$ changes the minimum eigenvalue by at most $O(n^2)(O(N^{-c/2}))^R$, using the normalized projection of the ground state as a trial vector.
By choosing $R$ sufficiently large but fixed, the total truncation error over all components is smaller than any prescribed inverse polynomial in $N$.

For completeness, this compression can be computed without constructing exponentially large magnetization sectors.
For each retained deficit $j$, the highest-weight vectors are the kernel of $S_+=S_-^\dagger$ on the subspace of $j$ occupied qubits, whose dimension is $\binom nj$.
Construct an orthonormal multiplicity basis by linear algebra in these polynomial-dimensional spaces.
The highest-weight matrices of $H_0$ and $A_{\mathrm{iso}}$ suffice for their rotation-scalar blocks.
The highest-weight matrices of $T_0,W_1,W_2$ and the displayed spin-tensor identities reconstruct the other blocks at every allowed magnetization.
Thus the compressed matrices, of total dimension $n^{O(R)}$, can be computed and diagonalized to inverse-polynomial accuracy in polynomial time.
Their entries are obtained by polynomial-size linear algebra on rational sparse spin matrices and computable scalar factors.
Components of bounded size, and finitely many exceptional values of $N$, can be handled directly.

Combining these approximations with the exact energies of inconsistent components proves P containment at any inverse-polynomial promised gap when $\rho$ decays polynomially.
This applies in particular to the normalized promise, since $g\geq\gamma(N)$.
\end{proof}

\subsubsection{Hardness Construction}

\begin{lemma}[Soft-pinned work block]
\label{lem:sih2-soft-pinned-block}
Let $d>0$, $r=1-d$, and let $B,L$ be positive integers with $B$ divisible by four, satisfying
\[
B,L\to\infty,\qquad L/B\to0,\qquad dB^2L=7/3+o(1).
\]
For a terminal field $\kappa\geq1/2$, one can construct a bipartite graph on $B+L$ vertices with a terminal $z$, such that the Hamiltonian
\[
H_b=\sum_{\{i,j\}}\bigl[r(n_i+n_j-2n_i n_j)-T_{ij}\bigr]+\kappa n_z,
\quad
n_i=\Ket{1}\Bra{1}_i,\quad
T_{ij}=a_i^\dagger a_j+a_j^\dagger a_i,\quad a_i=\Ket{0}\Bra{1}_i,
\]
has a two-dimensional invariant subspace $P_b$ spanned by the vacuum $\Ket{0_L}$ and a normalized one-particle state $\Ket{1_L}=\Ket{u}$ with positive amplitudes.
Writing $u_z=\Braket{z|u}$ for its terminal amplitude, the corresponding energies are $0,\lambda$ with
\[
0\leq\lambda=O(d/B),\qquad
u_z=\Theta(1/(\kappa L\sqrt B)).
\]
For $Q_b=I-P_b$ and particle number $\widehat Q=\sum_i n_i$, there are absolute constants $c_2,C_2>0$ and $\nu=\Theta(L/B)$ such that
\begin{equation}
\label{eq:near-ff-port}
Q_bH_bQ_b\succeq c_2d Q_b\widehat Q Q_b,
\qquad
\nu Q_b n_z Q_b\preceq C_2 Q_bH_bQ_b.
\end{equation}
The constants are uniform in $\kappa\geq1/2$, and the graph and the one-particle data are computable in polynomial time to inverse-polynomial precision when the parameters are polynomial-time computable, have polynomial magnitude, and $d$ is bounded below by an inverse polynomial.
\end{lemma}

\begin{proof}
\noindent\textbf{Core construction and one-particle spectrum.}
Take a bipartite core of $B$ vertices, with each side split into two groups $U_1,U_2$ and $V_1,V_2$, of size $B/4$ each.
Begin with all cross-side edges except $U_2$--$V_2$, and allow these remaining edges to be added individually.
Attach a path of length $L$ to a chosen core vertex $x_0$, with fresh vertices $x_1,\ldots,x_L=z$.
All hops are negative.

The core exclusion operator $\sum_{\{i,j\}\in E_{\mathrm{core}}}(I-S_{ij})$ has gap $\Omega(B)$ in every nontrivial occupation sector.
To see this, compare with the complete-graph swap operator, whose gap in each such sector is $B$ by its total-spin spectrum.
Every core pair can be joined by a path of length at most three in the initial graph.
For same-side pairs, average over the common neighboring group of size $B/4$, and for missing opposite-side pairs average over paths through $V_1,U_1$.
Every edge has total expected path use $O(1)$ over all pairs, since an end edge belongs to $O(B)$ choices with probability $O(1/B)$ and an internal edge belongs to $O(B^2)$ choices with probability $O(1/B^2)$.
Expressing each transposition by its path and telescoping as above bounds the complete-graph operator by a constant times the core operator.
This also gives a gap $\Omega(B)$ for the one-particle core Laplacian.

Denote by $m_c$ the number of core edges, by $L_G$ the Laplacian of the block graph, and by $\deg_G$ its diagonal degree matrix.
The restriction of $H_b$ to one particle is
\[
K_1=L_G-d\deg_G+\kappa\Ket{z}\Bra{z}.
\]
It has a unique positive normalized ground vector $u$ by connectivity and Perron--Frobenius.
Its minimum $\lambda$ satisfies $|\lambda|=O(1/(BL))$: the negative potential is bounded by $d(B+1)$, and a vector constant on the core and linearly decreasing to zero at $z$ gives Rayleigh quotient at most $1/(BL)$.

Writing $b=u_{x_0}$ and $u_i=u_{x_i}$, the path equations are
\[
(2-\omega)u_i=u_{i-1}+u_{i+1}\quad(1\leq i<L),\qquad
(1+\kappa')u_L=u_{L-1},
\]
where $\omega=2d+\lambda=O(1/(BL))$ and $\kappa'=\kappa-d-\lambda$.
These estimates also hold uniformly for $\kappa\geq1/4$.
For $\omega=0$ the path profile is $v_i=b[1+\kappa'(L-i)]/(1+\kappa'L)$.
The inverse of the path matrix with the zero-frequency equations and zero boundary value at $x_0$ has entries
\[
G_{ij}=\frac{\min(i,j)[1+\kappa'(L-\max(i,j))]}{1+\kappa'L}.
\]
These follow from the piecewise-linear solutions of the discrete Laplacian equation.
The matrix $G$ is nonnegative and has norm $O(L^2)$ in the weighted supremum norm $\|w\|_v=\max_i|w_i|/v_i$, since $\sum_j G_{ij}v_j=O(L^2)v_i$.
As $|\omega|L^2=O(L/B)=o(1)$, the equation $u=v+\omega GP_{[1,L-1]}u$ and a Neumann expansion give $u_i=v_i(1+O(L/B))$.
Here $P_{[1,L-1]}$ projects onto the internal path vertices.
Also $G_{1j}=v_j/b$, so the first path slope is $b(1+o(1))/L$; the recurrence changes this slope throughout the path by at most $O(|\omega|Lb)=O(b/B)$.
The amplitudes thus decrease monotonically along the path.

Let $\bar u$ be the mean amplitude on the core.
The core equations are
\[
L_{\mathrm{core}}u_{\mathrm{core}}
=(d\deg_{\mathrm{core}}+\lambda I)u_{\mathrm{core}}
-(ru_{x_0}-u_1)\Ket{x_0}.
\]
By the core Laplacian gap, subtracting the mean gives
\[
\|u_{\mathrm{core}}-\bar u\mathbf1\|
=O(1/B)\left[O(1/(BL))\|u_{\mathrm{core}}\|+O(b/L)\right].
\]
Using $b\leq\bar u+\|u_{\mathrm{core}}-\bar u\mathbf1\|$ and absorbing the deviation terms yields $u_i=\bar u(1+O(1/(BL)))$ on every core vertex.
Normalization and $L=o(B)$ give $\bar u=\Theta(B^{-1/2})$, and thus $u_z=\Theta(1/(\kappa L\sqrt B))$.

Summing the core equations and substituting the first path slope now gives
\[
\lambda=\frac{1/L-2dm_c+o(1/L)}{B}.
\]
Since $dB^2L=7/3+o(1)$, the expression $1-2dm_cL$ changes from $1/8+o(1)$ at $m_c=3B^2/16$ to $-1/6+o(1)$ at $m_c=B^2/4$.
Consequently, the one-particle ground energy changes sign as the missing core edges are added.
Adding a single missing core edge changes the one-particle Rayleigh quotient on either its old or new ground vector by $|u_i-u_j|^2-d(u_i^2+u_j^2)=O(d/B)$.
By the variational principle the ground energy therefore changes by at most $O(d/B)$ per edge.
We can stop at an intermediate graph with $0\leq\lambda=O(d/B)$.
For a deterministic implementation, estimate the ground energy at every step to error at most a certified $\xi=\Theta(d/B)$, and stop at the first estimate below $C\xi$ for a fixed constant $C$ larger than the one-step bound in units of $\xi$ plus two.
The initial and final signs and the bounded change guarantee a nonnegative ground energy of order $d/B$ at the chosen step.

On the codimension-one subspace where the core amplitudes sum to zero, the core Laplacian controls their norm with gap $\Omega(B)$.
Furthermore, for any vector $w$,
\[
\sum_{i=1}^L|w_i|^2\leq2L|w_0|^2+2L^2\sum_{i=1}^L|w_i-w_{i-1}|^2.
\]
Together these estimates bound the Laplacian Rayleigh quotient below by $\Omega(L^{-2})$ on that subspace.
The terminal field is nonnegative and $d\deg_G=O(1/(BL))=o(L^{-2})$.
By the min--max principle $\lambda_2(K_1)=\Omega(L^{-2})$.
Since $\lambda=O(d/B)=o(L^{-2})$, the gap above the one-particle ground state is also $\Omega(L^{-2})$.

\noindent\textbf{All-particle-sector bound.}
The positive one-particle ground vector gives the exact operator identity
\[
H_b-\lambda\widehat Q=\mathcal L_u+W_u,
\]
where
\[
\begin{aligned}
\mathcal L_u&=\sum_{\{i,j\}}\left[\frac{u_j}{u_i}n_i(1-n_j)+\frac{u_i}{u_j}n_j(1-n_i)-T_{ij}\right],\\
W_u&=\sum_{\{i,j\}}\left(\frac{u_j}{u_i}+\frac{u_i}{u_j}-2r\right)n_i n_j.
\end{aligned}
\]
The identity follows from the one-particle eigenvalue equations.
Both operators are positive semidefinite, since each hopping block of $\mathcal L_u$ is positive semidefinite and the coefficients of $W_u$ are at least $2d$.
The shifted block has the local structure of a weighted variant of the single-species product-vacua-with-boundary-states (PVBS) models~\cite{BachmannNachtergaele2012,BachmannEtAl2015}, which likewise have vacuum and one-particle ground states on finite connected domains.
Here the relative weights and one-particle profile arise from the fixed-interaction construction rather than from independently specified local projectors.
We show that in every sector with particle number $q\geq2$, the minimum of $\mathcal L_u+W_u$ is $\Omega(dq(q-1))$.

Fix the path occupations, and consider $q_c$ particles in the core.
Its amplitudes may be written as $\psi_X=w_Xf_X$, where $X$ is an occupation set and $w_X$ is the product of the corresponding one-particle amplitudes.
The hopping energy is the sum over allowed configuration swaps $X\leftrightarrow Y$ of $w_Xw_Y|f_X-f_Y|^2$.
On the core we may scale all single-particle amplitudes by $1/\bar u$.
All products over $q_c\leq B$ sites are then bounded above and below by constants because $u_i/\bar u=1+O(1/(BL))$.
Consequently, the weighted hopping form and the variance in its ground-state measure are comparable to their uniform versions.
The core gap of $\mathcal L_u$ is thus $\Omega(B)$ in each nontrivial core occupation sector.
The positive coefficients of $W_u$ on the core are between $2d$ and $O(d)$ by the uniformity estimate.
Its expectation in the weighted symmetric ground vector of the core hopping operator is $\Omega(dq_c(q_c-1))$, since the probability of any pair being occupied is within constant factors of $q_c(q_c-1)/(B(B-1))$.
Its norm is $O(dq_c(q_c-1))$.
The complementary gap $\Omega(B)$ therefore gives a ground-energy lower bound equal to the projected expectation minus $O(d^2q_c^2(q_c-1)^2/B)$ by the two-block variational bound.
The error is of smaller order than the expectation because $dB=o(1)$.
The trivial core occupation sectors obey the same inequality directly.
In operator form,
\begin{equation}
\label{eq:near-ff-core-repulsion}
\mathcal L_{u,\mathrm{core}}+W_{u,\mathrm{core}}\succeq c_3d\widehat Q_c(\widehat Q_c-1),
\end{equation}
where $\widehat Q_c$ is the core particle number.

To extend this bound to the entire block, fix a path site $x$ and a core site $y$.
Implement their transposition by a path along the attached chain followed by at most three core edges.
Starting with $x$ occupied and $y$ unoccupied, the forward pass carries the occupied value towards $y$, and the backward pass carries the unoccupied value towards $x$.
Every nontrivial path swap therefore moves a particle towards the core, where its single-particle amplitude is larger.
The remaining $O(1)$ core swaps change the weight by at most a constant factor.
Thus all intermediate configuration weights are at least a constant times the initial weight.
Telescoping the function $f_X$ along the transposition word of length $O(L)$ and applying Cauchy--Schwarz gives
\[
\langle n_x(1-n_y)\rangle
\leq C_3\langle n_y(1-n_x)\rangle+C_3L\langle\mathcal L_u\rangle.
\]
Here each intermediate permutation is injective on the initial occupation configurations, so summing the squared differences uses each edge form at most a constant number of times.
Writing $\widehat Q_p$ for the number of particles on the path, summing this inequality over all path-core pairs and dividing by $B$ yields
\[
\frac{\langle\widehat Q_p(B-\widehat Q_c)\rangle}{B}
\leq C_3\frac LB\langle\widehat Q_c\rangle+C_3L^2\langle\mathcal L_u\rangle.
\]
If $q\leq B/2$ and $\langle\widehat Q_p\rangle\geq q/8$, then $L/B=o(1)$ implies $\langle\mathcal L_u\rangle=\Omega(q/L^2)=\Omega(dq(q-1))$, using $dBL^2=o(1)$.
If $q\leq B/2$ and $\langle\widehat Q_p\rangle<q/8$, then $\langle\widehat Q_c(\widehat Q_c-1)\rangle\geq q(q-1)-2q\langle\widehat Q_p\rangle\geq q(q-1)/2$, and \cref{eq:near-ff-core-repulsion} suffices.
For $q>B/2$, the deterministic bound $\widehat Q_c\geq q-L$ gives the same conclusion.
This proves the required all-sector bound
\[
E_q(H_b)\geq q\lambda+\Omega(dq(q-1)).
\]
Together with the one-particle complementary gap and $\lambda\geq0$, it gives the first inequality of \cref{eq:near-ff-port}.

\noindent\textbf{Terminal estimate.}
Choose $\nu=c_4L/B$ for a sufficiently small fixed $c_4>0$.
Let $\lambda'$ be the one-particle ground energy of $H_b-\nu n_z$, with positive ground vector $u'$.
Its terminal field remains at least $1/4$, so the one-particle estimates give
\[
\lambda'\geq\lambda-\nu|u'_z|^2\geq-O(\nu/(BL^2))\geq-O(d).
\]
The same ground-state transform applies with this weaker terminal field, implying $H_b-\nu n_z\succeq\lambda'\widehat Q$ on the full block.
Compressing to $Q_b$ and applying the first inequality of \cref{eq:near-ff-port} gives its second inequality.
This completes the proof.
\end{proof}

\begin{proof}[Proof of the hardness claim in \cref{thm:sih2-near-ff}]
\noindent\textbf{Physical implementation.}
We reduce from the XY occurrence Hamiltonian $K=\sum_{e=1}^M K_{u_ev_e}$ with promise gap at least two as in \cref{lem:sih2-xy-occurrences}.
Write $K/2$ for the corresponding unit-hopping Hamiltonian, with source thresholds $a_K/2,b_K/2$ separated by at least one.
Remove isolated source vertices, and assume $M\geq1$, since the empty source Hamiltonian is trivial.
Let $n$ be the remaining number of work qubits and $D\geq1$ their maximum occurrence degree.

For this construction, normalize the shifted Hamiltonian by $2(A+\varepsilon)$, and put $d=\varepsilon/(A+\varepsilon)$ and $r=1-d$.
On a bipartite graph of singly directed edges, local phase rotations on one side transform the normalized interaction into
\[
r(n_i+n_j-2n_i n_j)\pm T_{ij},
\]
whose hopping sign is selected by the orientation of the edge.
A bidirected pair instead generates $2r(n_i+n_j-2n_i n_j)$.

For each work qubit, use an identical block as in \cref{lem:sih2-soft-pinned-block}.
For every source occurrence introduce a fresh mediator, with one singly directed edge to each of the two corresponding block terminals; choose opposite hopping signs.
For a work qubit of occurrence degree less than $D$, add private mediators with only one terminal contact, until each terminal has exactly $D$ mediator contacts.
Let $M'\leq nD$ denote the total number of mediators.
Give each mediator $R$ distinct bidirected contacts to a reference clique of size $2+2M'R$, whose every pair is bidirected.
These reference spins have conserved computational-basis occupations.
Any nonuniform reference configuration costs at least $2r(1+2M'R)$ in the reference clique alone, whereas changing its contacts to a uniform reference changes their energy by at most $2rM'R$.
Thus it suffices to analyze the two uniform reference configurations, whose spectra coincide under particle-hole reversal in the real hopping gauge.
In the reference-zero sector the reference contacts generate a positive energy $\Delta=2rR$ per occupied mediator.

All the singly directed edges are bipartite: color each block so that their terminals are on the same side, and place all mediators on the other side.
The opposite signs of the two terminal contacts are therefore available by choosing edge orientations.
The construction has no repeated directed edges.

The diagonal contribution of the mediator edges to each terminal is $rD n_z$.
We apply the block lemma with the \emph{analytical} terminal field
\[
\kappa=D(r-1/\Delta)
\]
(which is at least $1/2$ for the parameter choices below).
No field is added to the physical graph.
If $H_0=\sum_i H_{b,i}$ denotes the sum of the analytical block Hamiltonians, set
\[
H_{\mathrm{blocks}}=H_0+\frac{D}{\Delta}\sum_i n_{z_i}.
\]
With $B_c=\sum_{i\sim c}s_{ci}a_{z_i}$ for the signed terminal annihilation operator of mediator $c$, and $N_{\mathrm{med}}=\sum_c n_c$, the normalized physical Hamiltonian in the reference-zero sector is
\[
\begin{aligned}
H_{\mathrm{phys}}&=H_{\mathrm{blocks}}+\Delta N_{\mathrm{med}}+V_{\mathrm{diag}}+\sum_c(a_c^\dagger B_c+B_c^\dagger a_c),\\
V_{\mathrm{diag}}&=r\sum_c\sum_{i\sim c}(1-2n_{z_i})n_c.
\end{aligned}
\]
Since each mediator has at most two terminal contacts, $-2r N_{\mathrm{med}}\preceq V_{\mathrm{diag}}\preceq2r N_{\mathrm{med}}$.

\noindent\textbf{Ground-energy approximation.}
Set $\Delta_- =\Delta-2r>0$.
Completing the operator square
\[
\left(\sqrt{\Delta_-}a_c+\frac{B_c}{\sqrt{\Delta_-}}\right)^\dagger
\left(\sqrt{\Delta_-}a_c+\frac{B_c}{\sqrt{\Delta_-}}\right)\succeq0
\]
for every mediator gives the global lower bound
\[
\begin{aligned}
H_{\mathrm{phys}}&\succeq H_{\mathrm{blocks}}-\frac1{\Delta_-}\sum_cB_c^\dagger B_c\\
&=H_0+\frac1\Delta\sum_{e=1}^M T_{z_{u_e},z_{v_e}}-\xi\sum_cB_c^\dagger B_c=:H_{\mathrm{low}},
\end{aligned}
\]
where $\xi=1/\Delta_--1/\Delta=O(\Delta^{-2})$ and the right-hand side acts trivially on mediator qubits.
The leading diagonal contributions cancel exactly because every terminal has $D$ contacts, while real mediators give positive hops between their two terminals and the one-contact mediators give only diagonal contributions.

Let $P=\bigotimes_i P_{b,i}$ and $Q=I-P$ on the work blocks.
Set $t=u_z^2/\Delta$.
Since $a_zP_b=u_z\Ket{0_L}\Bra{1_L}$, the projection of the hopping sum divided by $\Delta$ is $tK/2$.
The projected $H_0$ has norm at most $n\lambda$ and the last term has norm $O(M't/\Delta)$ because each mediator has at most two contacts.
Thus, with $E_P=\lambda_{\min}(PH_{\mathrm{low}}P|_P)$,
\[
\left|E_P-t\lambda_{\min}(K/2)\right|\leq n\lambda+O(M't/\Delta).
\]
The vacuum trial state gives $E_P\leq0$.

To estimate complementary contributions, let $\Ket{q}\in Q$ and $\Ket{p}\in P$.
By \cref{eq:near-ff-port}, $H_0\succeq c_2d I$ on $Q$.
Decomposing with respect to the logical subspace of an individual block gives
\[
\|a_{z_i}\Ket{q}\|^2\leq 2u_z^2\|\Ket{q}\|^2+\frac{O(1)}{\nu}\Bra{q} H_{b,i}\Ket{q}
\leq\frac{O(1)}{\nu}\Bra{q} H_0\Ket{q},
\]
where we used $u_z^2/d=O(B/L)=O(1/\nu)$.
On $P$ we have $\|a_{z_i}\Ket{p}\|\leq u_z\|\Ket{p}\|$.
Both the effective hopping and the residual interaction are sums of $O(M')$ products of a terminal creation and annihilation operator with coefficients $O(1/\Delta)$.
Writing $V=H_{\mathrm{low}}-H_0$, Cauchy--Schwarz gives
\[
\begin{aligned}
|\Bra{q} V\Ket{q}|&\leq O(M'/(\Delta\nu))\Bra{q} H_0\Ket{q},\\
|\Bra{q} V\Ket{p}|&\leq O(M'u_z/(\Delta\sqrt\nu))\|\Ket{p}\|\sqrt{\Bra{q} H_0\Ket{q}}.
\end{aligned}
\]
For $M'/(\Delta\nu)$ sufficiently small, completing a scalar square and using $E_P\leq0$ gives
\[
\lambda_{\min}(H_{\mathrm{phys}})\geq t\lambda_{\min}(K/2)-n\lambda-O(M't/\Delta)-O(M'^2t/(\Delta\nu)).
\]

For the upper bound take an encoded normalized ground vector $\Ket{\psi}$ of $K$ in the logical subspace and use the variational state
\[
\Ket{\Psi}=\Ket{\psi}\otimes\Ket{\mathrm{vac}}
-\frac1\Delta\sum_c B_c\Ket{\psi}\otimes\Ket{c},
\]
where $\Ket{c}$ denotes occupation of mediator $c$ alone.
The norm squared of this vector is $1+O(M't/\Delta)$.
Its unnormalized energy is
\[
\begin{aligned}
\Bra{\psi} H_{\mathrm{blocks}}\Ket{\psi}
&-\frac1\Delta\sum_c\|B_c\Ket{\psi}\|^2\\
&+\frac1{\Delta^2}\sum_c\Bra{\psi} B_c^\dagger(H_{\mathrm{blocks}}+V_{\mathrm{diag}}(c))B_c\Ket{\psi},
\end{aligned}
\]
where $V_{\mathrm{diag}}(c)$ is the diagonal term with only mediator $c$ occupied, of norm at most $2r$.
The first line equals $t\lambda_{\min}(K/2)$ plus a nonnegative energy at most $n\lambda$.
Since each $B_c\Ket{\psi}$ remains in $P$ and $\|PH_{\mathrm{blocks}}P\|\leq n(\lambda+Dt)$, the last line and the normalization correction are $O(M't/\Delta)$ whenever $n(\lambda+Dt)$ and $Mt$ are bounded.
Combining the two variational bounds, we obtain
\begin{equation}
\label{eq:near-ff-hardness-error}
\frac{\left|\lambda_{\min}(H_{\mathrm{phys}})-t\lambda_{\min}(K/2)\right|}{t}
=O\left(\frac{nD^2\Delta L}{B^2}+\frac{M'}{\Delta}+\frac{M'^2}{\Delta\nu}\right).
\end{equation}
Here we used $\lambda=O(d/B)$, $t=\Theta(1/(D^2\Delta BL^2))$, and $dB^2L=\Theta(1)$.
This argument controls the full ground energy, without imposing a particle-number restriction.

\noindent\textbf{Polynomial parameters and relative promise gap.}
Fix $0<k<3$ and $p>5k/3$.
Choose rational exponents $\theta,a$ and write $\ell=k-2\theta$ and $\zeta=a-\theta+\ell$ such that
\[
\frac{k}{3}<\theta<\min\{k/2,1\},\qquad
0<\zeta<\min\{\ell,\theta\},\qquad k+\zeta+2\theta<p.
\]
Such choices exist by taking $\theta$ sufficiently close to $k/3$ and $\zeta$ sufficiently small, and imply $0<\ell<\theta$ and $0<a<\theta$.

Let $S$ bound the source size and all occurrence counts polynomially, and set the final system size to $N=S^b$ for a sufficiently large fixed integer $b$.
Evaluate $d=d(N)$ to relative error $o(1)$ and choose
\[
B=\Theta(N^\theta),\qquad
L=\left\lfloor\frac{7}{3\widetilde d B^2}\right\rfloor=\Theta(N^\ell),\qquad
R=\lceil N^a\rceil,
\]
where $B$ is rounded to a multiple of four and $\widetilde d$ is the computed approximation.
Thus $dB^2L=7/3+o(1)$ as required.
In particular,
\[
\Delta=\Theta(N^a),\qquad \nu=\Theta(L/B),\qquad
t=\Theta(D^{-2}N^{-(k+\zeta)}).
\]
The three scale factors in \cref{eq:near-ff-hardness-error} satisfy
\[
\frac{\Delta L}{B^2}=\Theta(N^{\zeta-\theta}),\qquad
\frac1\Delta=\Theta(N^{-a}),\qquad
\frac1{\Delta\nu}=\Theta(N^{-\zeta}).
\]
Each decreases as a fixed inverse power of $N$.
Hence, by choosing $b$ sufficiently large relative to the polynomial source-size factors, the error in \cref{eq:near-ff-hardness-error} is at most $t/8$, and the auxiliary bounds used in its derivation hold.
The normalized promise thresholds $t(a_K/2+1/4)$ and $t(b_K/2-1/4)$ preserve the two source cases, with separation at least $t/2$.
The one-particle spectral gap and inverse-polynomial size of $t$ ensure polynomial-time approximation of these thresholds.

The number of vertices of the constructed graph is
\[
N_1=n(B+L)+M'+2+2M'R\leq\operatorname{poly}(S)B,
\]
because $a,\ell<\theta$.
In particular $N_1\leq N$ for sufficiently large fixed $b$.
The number of directed edges is at most $N_1^2\leq\operatorname{poly}(S)B^2$.
Pad with isolated vertices to exactly $N$ qubits and restore the shift $-Am$ and the energy scale $2(A+\varepsilon)$.
Outward rational rounding of the thresholds leaves an absolute gap of at least a constant times $t$.
Consequently,
\[
\frac{g}{m}\geq\frac{\Omega(t)}{\operatorname{poly}(S)B^2}
\geq\frac{N^{-(k+\zeta+2\theta)}}{\operatorname{poly}(S)}.
\]
Since $k+\zeta+2\theta<p$, increasing the fixed $b$ and the constant lower bound on $S$ ensures $g/m\geq\gamma(N)$.
The coefficient is evaluated at the final size before the graph is constructed, and all padding and approximations take polynomial time.
Membership in QMA follows from \cref{lem:sih2-containment}.
\end{proof}

\subsubsection{Vanishing Total Frustration}

\begin{cor}[Vanishing total frustration]
\label{cor:sih2-vanishing-frustration}
For any fixed $0<\eta<1$, let $\varepsilon(N)=\Theta(AN^{-(3-\eta)})$ and $\gamma(N)=\Theta(AN^{-5})$.
After shifting each local interaction by its minimum eigenvalue, the resulting positive semidefinite Hamiltonian family is QMA-complete under the normalized promise $g/m\geq\gamma(N)$, while its ground energy tends to zero uniformly over all permitted interaction graphs.
\end{cor}
\begin{proof}
The shifted local interaction is $\widetilde h^{(N)}=h^{(N)}+(A+2\varepsilon(N))I$, with spectrum
\[
\{0,2\varepsilon(N),2\varepsilon(N),4A+4\varepsilon(N)\}.
\]
Its ground-state energy on any permitted graph satisfies
\[
0\leq\lambda_{\min}(\widetilde H^{(N)})\leq2m\varepsilon(N)
\leq2N(N-1)\varepsilon(N)=O(N^{-1+\eta}).
\]
The shift changes neither the promise gap nor the required energy resolution; computable shifts of the thresholds can be rationally rounded using a fixed fraction of the available gap.
For the stated power laws, \cref{thm:sih2-near-ff} gives QMA-hardness with a strict polynomial margin in the relative-gap exponent, which absorbs this rounding.
Membership in QMA is unchanged.
\end{proof}

In particular, the total frustration can vanish while the microscopic interaction scale remains bounded above and below by positive constants.
This is an energetic statement about approximation to frustration-freeness; it does not assert hardness of deciding exact frustration-freeness or a constant local spectral gap, since the smallest positive local eigenvalue is $2\varepsilon(N)$.
The distinction between $\rho$ and $\gamma$ captures two different scales: the structural stability of the limiting frustration-free Hamiltonian and the accuracy required to estimate its ground energy.
Our bounds do not give a complete two-parameter classification for arbitrary relative energy resolution.

\paragraph{Absolute promise-gap convention.}
The same reduction yields QMA-completeness under an absolute promise $g\geq N^{-p_0}$ whenever $0<k<3$ and $p_0>4k/3-1$.
Indeed, choose $\theta$ and $\zeta$ as above with $k+\zeta+\theta-1<p_0$ in place of the relative-gap inequality.
Instead of padding the single constructed graph immediately, take $\lfloor N/N_1\rfloor$ disjoint copies, all using the coefficient evaluated at size $N$, and add isolated vertices to reach exactly $N$.
Since the ground energy of a disjoint union is the sum of the component ground energies, multiplying the single-copy promise thresholds by the number of copies preserves both promised cases.
The absolute gap is amplified to at least $\Omega(Nt/N_1)\geq N^{1-k-\zeta-\theta}/\operatorname{poly}(S)$, which is at least $N^{-p_0}$ for sufficiently large fixed $b$.
The problem belongs to P under this absolute promise if $k>3$ by the first claim of the theorem, or if $k>p_0+2$ by \cref{eq:near-ff-interval}.
Thus the sharp exponent transition at $k=3$ also occurs at absolute promise gap $N^{-3}$.

\section{Discussion and Open Questions}
\label{sec:discussion}

Our results establish that the interaction graph alone can encode QMA-hard ground-energy problems at locality two, without tunable coupling strengths or restrictions on the state space.
The complete classification of the family $h^{\alpha,\beta}$ demonstrates the sensitivity of complexity to the algebraic structure of the interaction.
For a positive Ising coefficient, the purely Ising problem is NP-complete, whereas adding an arbitrarily weak but fixed nonzero antisymmetric exchange component yields a QMA-complete problem.
For a non-positive Ising coefficient, the fully polarized states minimize every local term when $|\beta|\leq|\alpha|$, whereas the problem is QMA-complete when $|\beta|>|\alpha|$.

The size-dependent setting reveals the importance of relative energy resolution in determining computational complexity.
Even when the local interaction norms remain bounded above and below by positive constants and the spectral width grows linearly with the number of interactions, QMA-completeness can persist at sufficiently fine inverse-polynomial relative energy resolution as the Hamiltonian converges in operator norm to its classical counterpart and all pairwise local commutators tend to zero.
For the same interaction family, however, ground-energy estimation belongs to NP whenever the promise gap is at least a fixed positive fraction of the spectral width.

For the approach to the classical limit, \cref{cor:sih2-vanishing-exchange} identifies the ratio $|\beta(N)|/\gamma(N)$ as the relevant quantity at the level of polynomial exponents.
For power-law exchange coefficients and relative promise-gap bounds, the problem is QMA-complete when this ratio grows polynomially and NP-complete when it decays polynomially.
The remaining regimes include comparable exchange and resolution scales not covered by the NP bound, and ratios $|\beta(N)|/\gamma(N)$ that diverge subpolynomially.
More generally, the DSIH framework provides a setting for studying how the complexity of ground-energy estimation behaves as interactions approach limiting values.

The approach to the frustration-free boundary reveals an additional dependence on system size, captured by the parameter $\rho(N)=N^3\varepsilon(N)/A$.
For power-law approaches to this boundary, at relative energy resolution $\gamma(N)=\Theta(AN^{-5})$, polynomial growth of $\rho(N)$ yields QMA-completeness, whereas polynomial decay yields polynomial-time solvability.
The critical case at this resolution remains open, as does the full classification for other relative energy resolutions.
In particular, \cref{cor:sih2-vanishing-frustration} shows that QMA-completeness can persist even when the ground energy of the positive semidefinite Hamiltonian, obtained by shifting each interaction by its minimum eigenvalue, tends uniformly to zero.
Together, the two limiting regimes demonstrate that proximity to a classical or frustration-free interaction does not, by itself, preclude QMA-completeness of ground-energy estimation.

The positive-Ising construction exploits swap asymmetry to separate the roles of the Ising and exchange components.
Pairs of opposite orientations generate pure Ising penalties by canceling the exchange component.
While this mechanism is unavailable for swap-symmetric interactions, recent results on Quantum Max-Cut establish QMA-completeness for such interactions using different constructions~\cite{Grinko2026QMC,GharibianEtAl2026QMC}.
The exchange-dominated construction uses swap asymmetry differently, controlling the sign of the hopping term through edge orientation on a bipartite graph.
Its collective-spin core and path encoding complete the classification of the family without requiring the positive Ising penalty.
More generally, a complete complexity classification of fixed two-qubit interactions remains a natural objective within the SIH framework.

A further direction is to understand how restrictions on the interaction graph affect the complexity classification.
The hardness constructions rely on dense auxiliary cores and therefore do not establish hardness under bounded-degree or geometric locality restrictions.
Although recent work establishes QMA-completeness of unit-weight Quantum Max-Cut on bounded-degree subgraphs of the triangular lattice~\cite{GharibianEtAl2026QMC}, the corresponding question for the interaction family studied here remains unresolved by our construction.

\section*{Acknowledgements}
\addcontentsline{toc}{section}{Acknowledgements}

The author thanks Prof.~Dorit Aharonov for suggesting some of the questions studied here, as well as for her guidance, valuable discussions, and feedback throughout the development of this work.

The author is deeply grateful for the generous support provided by the European Research Council (ERC) through Advanced Grant No.~101201649.

\section*{Use of AI Tools}
\addcontentsline{toc}{section}{Use of AI Tools}

The original fixed-interaction construction, its extension to positive Ising coefficients, and the original partial classification of the size-dependent classical limit were developed by the author.
OpenAI's ChatGPT and Google's Gemini were used as assistive tools for checking mathematical arguments, identifying possible gaps, reviewing the relation to previous work, and improving the clarity, organization, and presentation of these results.

Several subsequent results were obtained through AI-led mathematical exploration using OpenAI's ChatGPT research assistant.
These contributions went substantially beyond proof checking, language editing, or the refinement of existing mathematical arguments.

In the fixed-interaction setting, the AI discovered the remaining classification for non-positive Ising coefficients and developed the collective-spin hardness construction in \cref{subsec:sih2-exchange-dominated}, incorporating a three-qubit ground-space encoding with precedents in real-space renormalization of XXZ spin chains~\cite{Langari1998,KargarianJafariLangari2008}.

In the size-dependent setting, the AI generalized the author's original partial classification of the classical limit, developing the first-order simulation and the stronger classification presented in \cref{cor:sih2-vanishing-exchange}.
Furthermore, building upon the fixed-interaction classification, the AI discovered the complexity regimes near the frustration-free boundary presented in \cref{thm:sih2-near-ff}, developing both the polynomial-time algorithm and the QMA-hardness construction.

The mathematical exploration leading to these additional results was conducted predominantly by the AI, with limited direct mathematical contribution from the author during their discovery.
The author's subsequent involvement focused on examining the results and their significance, reviewing the arguments, and integrating them into the broader research framework and manuscript.

The author is responsible for independently verifying the mathematical arguments, the accuracy of all citations, and the final content of the manuscript.

\begingroup
\setlength{\emergencystretch}{2em}
\printbibliography
\endgroup
\end{document}